\documentclass[a4paper,11pt]{article}
\usepackage{jheppub} 
\usepackage{lineno}
\usepackage{amsmath}
\usepackage{xspace}%

\usepackage{booktabs}
\makeatletter
\g@addto@macro\bfseries{\boldmath}
\makeatother

\usepackage{array}
\newcolumntype{C}[1]{>{\centering\arraybackslash}p{#1}}

\title{\boldmath Description of transverse-spin effects in semi-inclusive DIS and $e^+e^-$ annihilation by \textsc{StringSpinner}}

\author[a]{A. Buckley,}
\author[b,c]{C. Gutschow,}
\author[d,e,1]{A. Kerbizi\note{Corresponding author.},}
\author[d,f]{and L. Lönnblad}
\affiliation[a]{School of Physics \& Astronomy, University of Glasgow,\\
University Place, G12 8QQ, Glasgow, UK}
\affiliation[b]{Centre for Advanced Research Computing, University College London,\\
Gower Street, London, WC1E 6BT, UK}
\affiliation[c]{Department of Physics \& Astronomy, University College London,\\
Gower Street, WC1E 6BT, London, UK}
\affiliation[d]{Department of Physics, Box 118, 221 00 Lund, Sweden}
\affiliation[e]{INFN Sezione di Trieste, Via Valerio 2, 34127 Trieste, Italy}
\affiliation[f]{CERN,Theoretical Physics Department, CH-1211 Geneva 23, Switzerland }

\newcommand\blue[1]{{\color{blue}#1}}

\def\StringSpinner{\textsc{StringSpinner}\xspace}
\def\Pythia{\textsc{Pythia}\xspace}
\def\Pythiav{\textsc{Pythia 8.3}\xspace}
\def\x{x}
\def\T{\rm T}
\def\PT{P_{\T}}
\def\PTv{\textbf{P}_{\T}}
\def\z{z}
\def\phiC{\phi_C}
\def\phih{\phi_h}
\def\phiS{\phi_S}
\def\Dnn{D_{\rm NN}}
\def\S{\textbf{S}}
\def\ST{\S_{\T}}
\def\AUT{A_{\rm{UT}}^{\sin\phiC}}
\def\l{\textit{l}}

\def\q{\textbf{q}}

\def\xu{\hat{\textbf{x}}}
\def\yu{\hat{\textbf{y}}}
\def\zu{\hat{\textbf{z}}}
\def\C{\mathcal{C}}

\def\kperp{\textbf{k}_{\perp}}
\def\p{\textbf{p}}
\def\pperp{\p_{\perp}}
\def\kperpsq{\textbf{k}_{\perp}^2}
\def\pperpsq{\pperp^2}
\def\hq{h_1^q}
\def\Hq{H_{1q}^{\perp\,h}}
\def\fq{f_{1}^q}
\def\Dq{D_{1q}^h}
\def\Mh{M_h}
\def\Mhh{M_{\rm{hh}}}
\def\phiRS{\phi_{R,S}}
\def\AUThh{A_{\rm{UT}}^{\sin\phiRS}}
\def\Pone{P_{h_1}}
\def\Ptwo{P_{h_2}}
\def\phiR{\phi_{\rm R}}
\def\RT{\textbf{R}_{\T}}
\def\rT{\textbf{r}_{\T}}
\def\pTone{\textbf{p}_{1\T}}
\def\pTtwo{\textbf{p}_{2\T}}
\def\zone{z_1}
\def\ztwo{z_2}

\def\Hangleq{H_{1q}^{\sphericalangle,h_1h_2}}
\def\Dhhq{D_{1q}^{h_1h_2}}
\def\PN{P_N}

\def\GeV{\rm GeV}
\def\q{q}
\def\qp{\q'}
\def\qbar{\bar{q}}
\def\qbarp{\bar{q}'}
\def\fL{f_{\rm L}}
\def\thetaLT{\theta_{\rm LT}}
\def\P{\textbf{P}}

\def\PTa{P_{1\rm T}}
\def\PTb{P_{2\rm T}}
\def\PTav{\textbf{P}_{1\rm T}}
\def\PTbv{\textbf{P}_{2\rm T}}
\def\PTzero{P_{0 \rm T}}

\def\phiH{\phi_{12}}
\def\n{\hat{\textbf{n}}}
\def\Tval{\rm T}

\def\X{X}

\def\Xi{\X_i}

\def\pmin{\textbf{p}_-}

\def\kVec{\textbf{k}}
\def\kbarVec{\bar{\textbf{k}}}
\def\xq{\hat{\textbf{x}}_q}
\def\yq{\hat{\textbf{y}}_q}
\def\zq{\hat{\textbf{z}}_q}
\def\xqbar{\hat{\textbf{x}}_{\qbar}}
\def\yqbar{\hat{\textbf{y}}_{\qbar}}
\def\zqbar{\hat{\textbf{z}}_{\qbar}}

\def\sigmaq{\boldsymbol{\sigma}^q}
\def\sigmaqbar{\boldsymbol{\sigma}^{\qbar}}

\def\sigmaXq{\sigma_x^q}
\def\sigmaYq{\sigma_y^q}
\def\sigmaZq{\sigma_z^q}

\def\sigmaXqbar{\sigma_x^{\qbar}}
\def\sigmaYqbar{\sigma_y^{\qbar}}
\def\sigmaZqbar{\sigma_z^{\qbar}}
\def\Iden{1}

\def\AOneTwo{A_{12}}
\def\AOneTwoUL{A_{12}^{\rm{UL}}}
\def\AOneTwoUC{A_{12}^{\rm{UC}}}
\def\AOneTwoULC{A_{12}^{\rm{UL(UC)}}}
\def\Azero{A_0}
\def\AzeroU{A_0^{\rm{U}}}

\def\AzeroUL{A_0^{\rm{UL}}}
\def\AzeroUC{A_0^{\rm{UC}}}
\def\AzeroULC{A_0^{\rm{UL(UC)}}}
\def\HOne{H_{1\q}^{\perp\,h_1}}
\def\HTwo{H_{1\qbar}^{\perp\,h_2}}
\def\DOne{D_{1\q}^{h_1}}
\def\DTwo{D_{1\qbar}^{h_2}}
\def\MOne{m_{h_1}}
\def\MTwo{m_{h_2}}

\def\QT{Q_{\rm T}}

\def\Hq{H_{1\q}^{\perp\,h}}

\def\Dq{D_{1\q}^{h}}

\def\phiC{\phi_C}
\def\phiSq{\phi_{S_q}}

\def\fc{f_c}

\def\MhhOne{M_1}
\def\MhhTwo{M_2}
\def\phiROneTwo{\phi_{R,12}}
\def\Ahhee{A_{2h}^{e^+e^-}}

\def\phiROne{\phi_{R_1}}
\def\phiRTwo{\phi_{R_2}}
\def\HhhOne{H_{1q}^{\sphericalangle\,(hh)_1}}
\def\HhhTwo{H_{1\qbar}^{\sphericalangle\,(hh)_2}}
\def\DhhOne{D_{1q}^{\sphericalangle\,(hh)_1}}
\def\DhhTwo{D_{1\qbar}^{\sphericalangle\,(hh)_2}}

\def\qbarR{\qbar_{\rm R}}
\def\SqT{\S_{q\T}}
\def\SqL{\S_{q\rm L}}
\def\kt{\textbf{k}_{\T}}
\def\kpt{\textbf{k}'_{\T}}
\def\pt{\textbf{p}_{\T}}

\def\ktkt{\textbf{k}^2_{\T}}
\def\kptkpt{\textbf{k}^{'2}_{\T}}
\def\ptpt{\textbf{p}^2_{\T}}
\def\bT{b_{\T}}
\def\d{\textbf{d}}
\def\L{\textbf{L}}
\def\S{\textbf{S}}
\def\Sq{\S_{q}}
\def\Sqbar{\S_{\qbar}}
\def\J{\textbf{J}}
\def\ubar{\bar{u}}
\def\dbar{\bar{d}}

\def\V{\textbf{V}}
\def\fVM{f_{\rm VM}}
\def\PM{\rm PM}
\def\VM{\rm VM}
\def\bL{b_{\rm L}}
\def\sigmaT{\boldsymbol{\sigma}_{\T}}
\def\GL{G_{\rm L}}
\def\GT{G_{\T}}
\def\VL{V_{\rm L}}
\def\VT{\textbf{V}_{\T}}

\def\eps{\varepsilon_h}
\def\Re{\rm{Re}}
\def\Im{\rm{Im}}
\def\muq{\mu_{q'}}
\def\sigmabf{\boldsymbol{\sigma}}
\def\SuT{\S_{u\T}}

\def\Xu{\hat{\textbf{X}}}
\def\Yu{\hat{\textbf{Y}}}
\def\Zu{\hat{\textbf{Z}}}
\def\qbf{\textbf{q}}

\def\lbf{\textbf{l}}
\def\lpbf{\textbf{l}'}
\def\GeV{\rm GeV}
\def\fm{\rm fm}
\def\i{\rm i}

\def\pVec{\vec{p}}
\def\pVecTune{\vec{p}_\mathrm{base}}
\def\pVecTuneRep{\vec{p}_\mathrm{base, r}}

\def\pVecB{\vec{p}_{\rm loc}}
\def\pVecC{\vec{p}_{\rm ext}}
\def\chiTune{\chi^2_\mathrm{base}} 
\def\chiC{\chi^2_\mathrm{ext}}
\def\O{\mathcal{O}}
\def\OD{\O^{\rm D}}
\def\OMC{\O^{\rm MC}}
\def\Orep{\tilde{\mathcal{O}}}
\def\ODrep{\tilde{\O}^{\rm D}}
\def\Ngen{N}
\def\Professor{\textsc{Professor}\xspace}
\def\Yoda{\textsc{YODA}\xspace}
\def\ndf{\ensuremath{N_\mathrm{df}}}
\def\NDF{\ndf}
\def\CMS{CMS}

\abstract{
We use the \StringSpinner package implementing the string+${}^3P_0$ model of polarized hadronization in the \Pythiav generator to perform a Monte Carlo description of transverse-spin effects in $e^+e^-$ annihilation to hadrons ($e^+e^-$) and semi-inclusive deep inelastic scattering (SIDIS). Using the \Professor package, the four free parameters of the string+${}^3P_0$ model are tuned to the measured Collins asymmetries by exploring two options: a baseline tune considering only asymmetries from $e^+e^-$ data and an extended tune using asymmetries from both $e^+e^-$ and SIDIS data. A detailed study of the resulting parameter uncertainties as well as their correlations is performed using the replica method. With only four parameters responsible for the spin effects, we find a satisfactory description of the Collins asymmetries measured in $e^+e^-$ and SIDIS as well as of the dihadron asymmetries measured in SIDIS. Also, for the first time, we study the Artru--Collins asymmetries predicted by the string+${}^3P_0$ model, compare them with the available $e^+e^-$ data and show to what extent the ${}^3P_0$ mechanism is responsible for the bulk of the so-called interference fragmentation function.}

\begin{document}
\maketitle
\flushbottom

\section{Introduction}
\label{sec:intro}
The quark-spin degree of freedom has been shown to give rise to fascinating effects in hadronization, such as the fragmentation of a transversely polarized quark to an unpolarized hadron (the Collins effect~\cite{Collins:1992kk}) or to a pair of unpolarized hadrons (dihadron production asymmetry~\cite{Collins:1993kq,Jaffe:1997hf,Bianconi:1999cd}), where modulations on the distribution of the azimuthal angles of the produced hadrons show up. In quantum chromodynamics (QCD) calculations, these effects are normally studied in terms of fragmentation functions (FFs), specifically by the Collins FF $H_1^{\perp}$ and the polarized dihadron FF $H_1^{\sphericalangle}$, also referred to as the interference fragmentation function (IFF).

In addition to being interesting \emph{per se}, these effects have been applied to the study of the spin structure of nucleons by exploiting the QCD factorization theorems -- for a review see Ref.~\cite{Anselmino:2020vlp}. Remarkable examples are the extraction of transversity $h_1$, the parton distribution function (PDF) that gives the distribution of the transverse spin of a quark in a transversely polarized, fast-moving nucleon, and the extraction of the Collins FF from the so-called Collins asymmetries in semi-inclusive deep inelastic scattering (SIDIS) and $e^+e^-$ annihilation to hadrons ($e^+e^-$)~\cite{Anselmino:2015sxa,Martin:2014wua,Kang_transv_evolution,Cammarota:2020qcw,Boglione:2024dal}. Another example is the complementary extraction~\cite{Radici:2015mwa,Martin:2014wua,Cocuzza:2023oam} of transversity and the polarized dihadron FF from dihadron asymmetries in SIDIS and the Artru--Collins asymmetries~\cite{Artru:1995zu,Boer:2003ya,Matevosyan:2018icf} in $e^+e^-$ annihilation.

While the experimental and theoretical study of these effects is advanced, quark spin effects in hadronization are commonly neglected in Monte Carlo (MC) generators. 
This is a critical shortcoming given the importance of MC generators in particle physics, and particularly in view of planned facilities, such as the Electron Ion Collider (EIC)~\cite{Accardi:2012qut} or the proposed upgrade of CEBAF at Jefferson Lab to $22\,\GeV$~\cite{Accardi:2023chb}, where spin will play a central role.

This shortcoming is being filled by the development of the \StringSpinner package and of the string+${}^3P_0$ model. \StringSpinner implements effects related to the quark-spin degree of freedom in the hadronization procedure of the MC generator \Pythiav~\cite{Bierlich:2022pfr} for the simulation of deep inelastic scattering (DIS)~\cite{Kerbizi:2021StringSpinner,Kerbizi:2023cde} and $e^+e^-$~\cite{Kerbizi:2024vpd}. It uses the string+${}^3P_0$ model of spin-dependent hadronization to reproduce transverse-spin effects such as the Collins effect and the dihadron production asymmetry, as well as longitudinal spin effects~\cite{Kerbizi:2018qpp,Kerbizi:2019ubp,Kerbizi:2021M20}.

The string+${}^3P_0$ model is an extension of the Lund Model (LM) of string fragmentation~\cite{Andersson:1983ia} that accounts for the quark spin as well as for the spin of the produced mesons. The quark spin is accounted for by assuming that quark-antiquark pairs are produced in the string breakups in the relative ${}^3P_0$ state, namely with total spin $S=1$ and orbital angular momentum $L=1$ such that the total angular momentum $\textbf{J}=\textbf{L}+\textbf{S}=\textbf{0}$. Being formulated at the amplitude level, the model preserves positivity and quantum-mechanical effects such as entanglement. It allows for the systematic propagation of the spin correlations in the fragmentation of a string stretched between a quark and an antiquark (or diquark), where the spin states of the endpoint quarks can be either factorized~\cite{Kerbizi:2021M20} or entangled~\cite{Kerbizi:2023luv}.  Currently, the model is restricted to the production of pseudoscalar mesons (PMs) and vector mesons (VMs). A recent extension to the production of spin-1/2 baryons in the final state has been put forward in Ref.~\cite{Kerbizi:2025keh}. The implementation of the baryon production is a major upgrade of \StringSpinner and will be tackled in a separate work. Note that the fraction of baryons relative to mesons produced in string fragmentation is roughly 10\% according to \Pythia; the inclusion of spin modelling for PMs and VMs only is hence sufficient to describe the bulk of spin effects for the final-state mesons.

The string+${}^3P_0$ model depends on four phenomenological parameters governing the spin effects. Suitable values of these parameters have been found separately for the description of SIDIS data~\cite{Kerbizi:2023cde} and for the description of $e^+e^-$ data~\cite{Kerbizi:2024vpd}. In both cases a ``by-eye'' tuning procedure was performed. These parameters should, however, be the same for both processes and they must be determined by a systematic tuning of the generator to the relevant measured spin-dependent observables. 

In this study we perform a systematic tuning of the free parameters of the string+${}^3P_0$ model by comparing simulation results obtained with the \StringSpinner package and \Pythiav with $e^+e^-$ and SIDIS data on the Collins effect. In particular, we consider two tuning options: a baseline option that includes only $e^+e^-$ data and an extended option that includes both $e^+e^-$ and SIDIS data. The $e^+e^-$ data included in the tuning are the $\Azero$ Collins asymmetries measured for nearly back-to-back pions by BELLE~\cite{Belle:2008fdv} and by BABAR~\cite{BaBar:2013jdt}, and for pions and kaons measured by BABAR~\cite{BaBar:2015mcn}. The considered SIDIS data are a selection of the Collins asymmetries for pions and kaons measured with a transversely polarized proton target by HERMES~\cite{HERMES:2010mmo} and COMPASS~\cite{COMPASS:2014bze}.
For each tuning option, the free parameters of the model are obtained by a $\chi^2$-minimization procedure using the data and the generator output, whose continuous dependence on the free parameters is parametrized by the \Professor package~\cite{Buckley:2009bj}. To study in detail the stability of the tuning procedure as well as the parameter uncertainties and correlations among them we employ the replica method. We find this method to be a powerful tool for the study of the local minima arising in the $\chi^2$-minimization procedure and of tensions in the description of different SIDIS data by the current \StringSpinner package. Note that for the simulation of the DIS process we employ existing parametrizations of the transversity PDFs. In principle, a tuning procedure aimed at determining both the free parameters of the string+${}^3P_0$ model as well as the free parameters of a chosen parametrization of the transversity PDFs can be done. We leave this option for consideration for future work.

Adopting the baseline tune, we use the \StringSpinner package to compare the simulation results with the Collins asymmetries measured in $e^+e^-$ and SIDIS, as well as with the dihadron asymmetries measured in SIDIS with a transversely polarized proton target by HERMES~\cite{HERMES:2010mmo} and COMPASS~\cite{COMPASS:2023cgk}. We find that a satisfactory description of these transverse-spin dependent observables is achieved by a common setting of the free parameters of the string+${}^3P_0$ model. Furthermore, for the first time, we study the \StringSpinner prediction of the Artru--Collins asymmetries for the inclusive production of back-to-back pairs of oppositely charged pions in $e^+e^-$ and compare the results with the only available measurement performed by BELLE~\cite{Belle:2011cur}. We use this comparison to study to what extent the ${}^3P_0$ mechanism is responsible for the IFF and infer an approximate estimate of the possible interference effects neglected in the current string+${}^3P_0$ model.

The paper is organized as follows. In Sec.~\ref{sec:StringSpinner} we summarise the string+${}^3P_0$ model and describe its implementation in \Pythia via the \StringSpinner package as well as the meaning of the free parameters. To make the paper self consistent, in Sec.~\ref{sec:observables} we describe from the theoretical point of view the Collins and dihadron asymmetries in SIDIS and the Collins and the Artru--Collins asymmetries in $e^+e^-$, which are subsequently considered for the tuning of \StringSpinner and for the comparison with experimental data. The tuning procedure, the tune results as well as the implementation of the replica method are given in Sec.~\ref{sec:tuning}. The comparison between the MC simulations and the data is shown in Sec.~\ref{sec:comparison-data}. Here only the comparison with $\Azero$ asymmetries in $e^+e^-$ is shown, while the description of the $\AOneTwo$ asymmetries is discussed in Appendix \ref{app:e+e-}. In Sec.~\ref{sec:conclusions} we draw the conclusions.

\section{The \StringSpinner package}\label{sec:StringSpinner}
To implement quark-spin effects in the hadronization part of \Pythia, the \StringSpinner package uses the string+${}^3P_0$ model of hadronization. This model describes the spin-dependent fragmentation of a string stretched between a $q\qbarR$ pair. In $e^+e^-$, $\qbarR=\qbar$ is an antiquark produced together with $q$ in the annihilation reaction. In DIS, $q$ is the struck quark while $\qbarR$ comes from the target remnants and it can be either a diquark $qq$ or an antiquark. It was proposed as a mechanism for the generation of the Collins effect~\cite{Collins:1992kk}, first in Ref.~\cite{Artru:1995bh} as a semiclassical model, and later in Ref.~\cite{Artru:2010st} as a quantum-mechanical toy model. 

The final quantum-mechanical string+${}^3P_0$ model with PM production~\cite{Kerbizi:2018qpp,Kerbizi:2019ubp} was interfaced for the first time to the \Pythia generator for the simulation of DIS by the \StringSpinner package in Ref.~\cite{Kerbizi:2021StringSpinner}. It was followed by different extensions: (a) the inclusion of VM production ~\cite{Kerbizi:2021M20}, (b) the application to the fragmentation of a string stretched between a $q\qbarR$ pair with entangled spin states~\cite{Kerbizi:2023luv}, and (c) the inclusion of baryon production~\cite{Kerbizi:2025keh}. The extension (a) was interfaced to \Pythia for DIS in Ref.~\cite{Kerbizi:2023cde}, while the first interface of the extension (b) to \Pythia for $e^+e^-$ was done in Ref.~\cite{Kerbizi:2024vpd}. For the present work, we use the version 2.0 of the \StringSpinner package described in Ref.~\cite{Kerbizi:2026iws}. It builds upon the developments in (a) and (b), and handles the spin effects for both DIS and $e^+e^-$ annihilation within the same framework.

In the following sections we summarise the key elements of the string+${}^3P_0$ model, and the ingredients of the implementation in \StringSpinner relevant for this study. The full details of the \StringSpinner package can be found in Refs.~\cite{Kerbizi:2023cde,Kerbizi:2026iws}.

\subsection[The classical string+${}^3P_0$ model]{The classical string+$\boldsymbol{{}^3P_0}$ model}\label{sec:string+3P0 classical}

\begin{figure}[htbp]
\centering
\includegraphics[width=.6\textwidth]{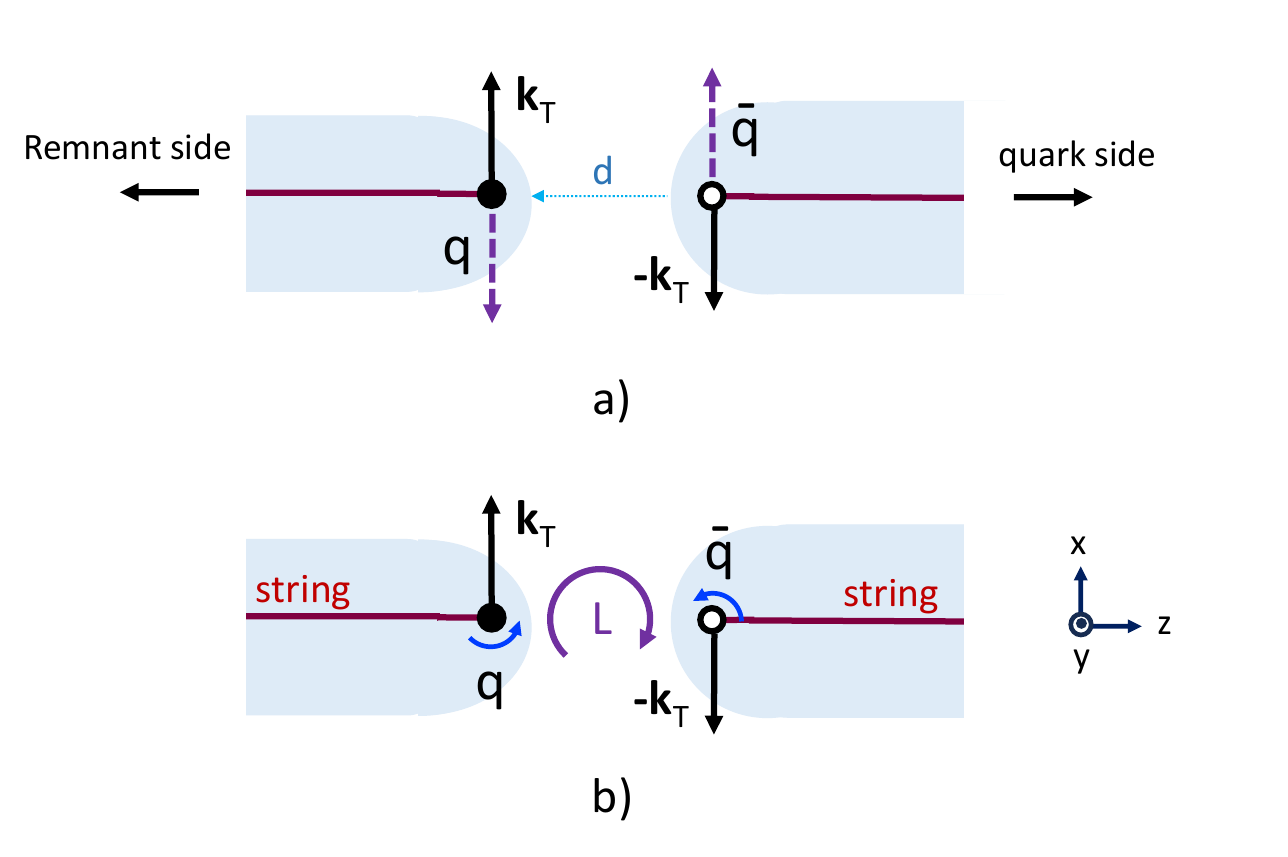}
\qquad
\caption{The Schwinger mechanism (a) and the ${}^3P_0$ mechanism (b) for string breaking. Straight arrows transverse to the string represent transverse momenta. Small curved arrows represent the quark spins $\Sq$ or $\Sqbar$, whereas the bigger curved arrow represents the orbital angular momentum $\L$.\label{fig:3P0}}
\end{figure}

We model the strong interaction between a quark $q$ and an antiquark $\qbarR$ by a string, as in the LM. Such model implements confinement and is the basis of the MC generator \Pythia\cite{Bierlich:2022pfr}. The hadronization of the $q\qbarR$ pair is the breaking (or fragmentation) of the string to smaller pieces representing stable hadrons or resonances that might further decay, such as the VMs.

The string is assumed to be stretched along the $\zu$ axis. It breaks by the tunneling of $\q\qbar$ pairs as shown in Fig.~\ref{fig:3P0}a. The quark has transverse momentum $\kt$ with respect to the string axis whereas the antiquark has transverse momentum $-\kt$ as required by the local conservation of transverse momentum. The probability for the $\q\qbar$ tunneling in the LM is provided by the Schwinger mechanism~\cite{Schwinger:1951nm,Casher:1978wy} and given by $P_{\rm Tun.}=\exp(-\pi\,m_q^2/\kappa)\times \exp(-\pi\,\ktkt/\kappa)$, where $m_q$ is the quark mass and $\kappa\simeq 1\,\GeV/\fm$ is the string tension. Owing to the quark mass dependence, the Schwinger mechanism suppresses the tunneling of heavy quarks, making essentially possible the tunneling of light ($u$ or $d$) quarks and strange ($s$) quarks. The latter are suppressed according to the probability ratios $P_{u\bar{u}}:P_{d\bar{d}}:P_{s\bar{s}}=1:1:\gamma_s$, with $\gamma_s\approx 0.2$ being the strange-quark suppression factor according to \Pythia. The Schwinger mechanism also suggests an exponential distribution for the quark transverse momentum with $\langle \ktkt\rangle =\kappa/\pi$. In the string+${}^3P_0$ model however, the factor $\kappa/\pi$ is replaced by a phenomenological parameter $\bT^{-1}$ whose value is determined by comparisons with data. Note that the Schwinger mechanism predicts a flat angular distribution for $\kt$, as shown by the dashed arrows in Fig.~\ref{fig:3P0}a representing equally probable configurations for the transverse momenta.

\paragraph{The $\boldsymbol{{}^3P_0}$ mechanism.} The $\q\qbar$ pair is created at a distance $\d=2\sqrt{m_q^2+\ktkt}/\kappa\,\zu$ apart and hence the string-breaking contributes a non-vanishing relative orbital angular momentum $\L=\d\times \kt$. The string+${}^3P_0$ model imposes local conservation of angular momentum by assuming the spin $\S=\Sq+\Sqbar$ of the $q\qbar$ pair to be also non-vanishing and opposite to $\L$ such that the total angular momentum $\J=\L+\S=\textbf{0}$. The model assigns to the pair the vacuum quantum numbers $J^{PC}=0^{++}$, with $P$ ($C$) indicating the parity (charge conjugation) quantum number. Using $P=-(-1)^{\rm L}$ and $C=(-)^{\rm{L}+\rm{S}}$ leads to $L=1$ and $S=1$. The $\q\qbar$ pair is thus produced in the relative ${}^{2S+1}L_J={}^3P_0$ state, which is represented in Fig.~\ref{fig:3P0}b. In the figure, the spins of the quarks are both directed along the $\yu$ axis, whereas the orbital angular momentum $\L$ is in the opposite direction. The ${}^3P_0$ mechanism thus correlates the quark spin with the quark transverse momentum, i.e.~$\langle \Sq\cdot (\zu\times \kt)\rangle>0$ and $\langle \Sqbar\cdot [\zu\times (-\kt)]\rangle<0$. This correlation is the origin of the Collins effect in the model.

\begin{figure}[htbp]
\centering
\includegraphics[width=.8\textwidth]{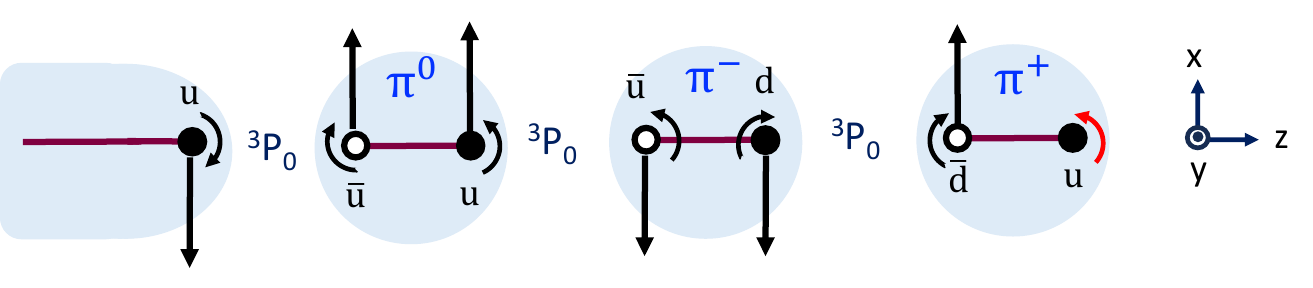}
\qquad
\caption{Application of the ${}^3P_0$ mechanism to the fragmentation in pseudoscalar mesons of a string stretched by a transversely polarized $u$ quark. Straight arrows indicate the quark transverse momenta whereas the curved arrows indicate the quark spins.}\label{fig:string+3P0}
\end{figure}

\paragraph{The Collins effect.} The correlation between spin and transverse momentum implied by the ${}^3P_0$ mechanism can be used to understand qualitatively the predictions of the string-fragmentation model when the quark-spin degree of freedom is included. Let us consider the $\q\qbarR$ string in its rest frame. We take the string axis to be along the $\zu=\kVec_q/|\kVec_q|$ axis, where $\kVec_q$ is the momentum of the initial quark as in Fig.~\ref{fig:string+3P0}. In this frame we introduce the reference system of axes $\lbrace \xu,\yu,\zu\rbrace$ with $\yu=\textbf{u}\times \zu/|\textbf{u}\times \zu|$ and $\xu=\yu\times \zu$, where $\textbf{u}$ is a reference vector (e.g.~the scattered lepton transverse momentum in DIS or the beam electron momentum in $e^+e^-$).
The string axis defines the longitudinal direction and transverse vectors are taken with respect to this axis. Assuming the initial quark to be a $u$ quark and to have transverse polarization $\SuT$ along the $\yu$ axis, the application of the ${}^3P_0$ mechanism to the production of PMs leads to the example in Fig.~\ref{fig:string+3P0}.

In the first breaking a $d^{\downarrow}\dbar^{\downarrow}$ pair is produced and the first rank $\pi^+=u^{\uparrow}\dbar^{\downarrow}$ is formed~\footnote{The rank is defined here starting from the hadron that contains the initial quark.}. Being the $\pi^+$ pseudoscalar, the spin of $\dbar$ is oriented along $-\yu$ and by the ${}^3P_0$ mechanism so is also the spin of the $d$ quark. The total spin of the $d\dbar$ pair is compensated by their relative orbital angular momentum $\L_{d\dbar}$, which points along $\yu$. The ${}^3P_0$ mechanism thus implies for the first rank pion the correlation $\langle \SuT\cdot(\zu\times\pt(\pi^+)\rangle > 0$, namely a Collins effect of negative sign [cf.~with Eq.(\ref{eq:dNh-sidis})]. In the successive string breaking a $u^{\uparrow}\ubar^{\uparrow}$ pair is produced leading to the emission of the second rank $\pi^-=d^{\downarrow}\ubar^{\uparrow}$. The application of the ${}^3P_0$ mechanism leads to the correlation $\langle \SuT\cdot(\zu\times \pt(\pi^-)\rangle<0$, namely a Collins effect for the rank two $\pi^-$ of opposite sign with respect to the rank one $\pi^+$. The rank three hadron ($\pi^0$ in the example in Fig.~\ref{fig:string+3P0}) is emitted along the $+\xu$ axis etc. In general even and odd rank mesons are emitted in opposite directions. When summing over rank, the string+${}^3P_0$ model predicts a Collins effects of opposite sign for the favored fragmentation $u^{\uparrow}\rightarrow \pi^++X$ and unfavored fragmentation $u^{\uparrow}\rightarrow \pi^-+X$ in agreement with data (see, e.g., Ref.~\cite{COMPASS:2014bze}). Similar conclusions can be drawn for the production of kaons or of other PMs.

\paragraph{The dihadron effect.} Considering the $\pi^+$ and $\pi^-$ in Fig.~\ref{fig:string+3P0}, we note also that the relative transverse momentum $\rT=\pt(\pi^+)-\pt(\pi^-)$ of the $\pi^+\pi^-$ pair is directed along the $\xu$ axis. The string+${}^3P_0$ mechanism thus leads to the two-particle correlation $\langle \SuT\cdot(\zu\times\rT)\rangle>0$, namely to a non-vanishing dihadron production asymmetry [cf.\ with Eq.(\ref{eq:dNhh-sidis})]. The asymmetry is predicted to have the same sign as the Collins effect for the $\pi^+$, in agreement with the data~\cite{COMPASS:2014ysd}. In the string+${}^3P_0$ model the Collins effect and the dihadron production asymmetry are therefore driven by the same mechanism, the ${}^3P_0$ mechanism. This agrees with the study in Ref.~\cite{COMPASS:2015drt}.

\begin{figure}[htbp]
\centering
\includegraphics[width=.65\textwidth]{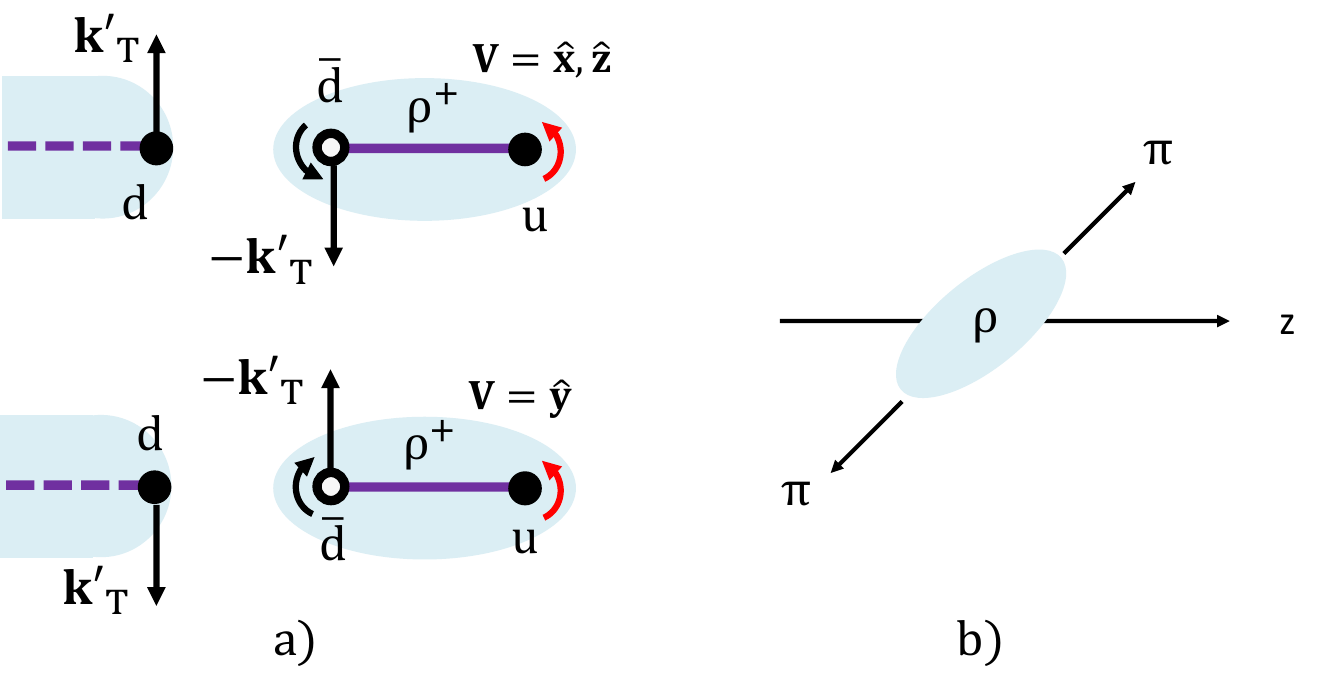}
\qquad
\caption{The Collins effect for a first rank VM with linear polarization $\V=\xu,\zu$ or $\V=\yu$ (a) and decay of a $\rho$ meson with oblique polarization (b).\label{fig:VM}}
\end{figure}

\paragraph{Production of vector mesons.} Each $q\qbar'$ pair in Fig.~\ref{fig:string+3P0} can be either a PM or a VM. In the LM this is taken care by a phenomenological parameter, here called $\fVM$, describing the relative probability for a $q\qbar'$ pair to be a VM and a PM~\footnote{Such parameter in \Pythia is more generally taken to be different for light mesons, strange mesons, charmed mesons etc.}. To describe qualitatively the spin effects for the production of VMs, we apply in Fig.~\ref{fig:VM}a the ${}^3P_0$ mechanism to a rank-one $\rho^+$ meson with linear polarization vector $\V$. For a VM with polarization $\V=\xu$ or $\V=\zu$, both $\SuT$ and $\S_{\dbar}$ point along the $\yu$ axis and the VMs transverse momentum is directed along $-\xu$. If the polarization of the meson is $\V=\yu$, the spins of the $u$ quark and of the $\dbar$ quark have opposite sign making the first rank VM behave as a \PM\ meson (cf.~Fig.~\ref{fig:string+3P0}a with Fig.~\ref{fig:VM}a). Rotational invariance around the string axis requires the states $\V=\xu$ and $\V=\yu$ to be equally probable leading to the prediction $\fL\,\langle\SuT\cdot[\zu\times\pt(\rho^+)]\rangle<0$ when summing over the possible spin states of the meson. The strength of the Collins effect for VMs is thus governed by the probability $\fL$ that the meson is longitudinally polarized. $\fL$ is a phenomenological parameter and it is taken to be the same for all VMs. Moreover, the leading $\rho$ mesons are predicted to have an opposite Collins effect as compared to the leading pions. This prediction was first made in Ref.~\cite{Czyzewski:1996ih}, it was studied in the context of the string+${}^3P_0$ in Ref.~\cite{Kerbizi:2021M20} and investigated by the COMPASS experiment in Ref.~\cite{Alexeev:2022wgr}.

Vector mesons can also have oblique polarization given by the interference between longitudinal and transverse polarization states. Figure~\ref{fig:VM}b shows a $\rho$ meson with oblique polarization in the $(\xu,
\zu)$ plane (represented by the ellipse) decaying in its rest frame to a pion pair. When viewed in the string rest frame, the fastest pion is emitted with transverse momentum along $\xu$ axis whereas the slowest pion is emitted with opposite transverse momentum. Vector mesons with oblique polarization contribute therefore to the Collins effect of the final state hadrons. The oblique polarization is also a source of dihadron asymmetry if the hadrons of the pair are ordered according to their fractions of the quark energy rather than to their charges (as commonly done in the experimental analyses)~\cite{Kerbizi:2021M20}. In the quantum mechanical string+${}^3P_0$ model the oblique polarization of VMs is related to $\sin\thetaLT$, where $\thetaLT$ is a phenomenological parameter taken to be the same for all VMs~\cite{Kerbizi:2021M20}.

\subsection[The quantum mechanical string+${}^3P_0$ model]{The quantum mechanical string+$\boldsymbol{{}^3P_0}$ model}
The string fragmentation in Fig.~\ref{fig:string+3P0} can be viewed as a recursive repetition of elementary splittings $q(k)\rightarrow h(p)+q'(k')$, where $q$ is the fragmenting quark, $h=\PM,\VM$ is the emitted hadron and $\qp$ is the leftover quark to be fragmented in the next splitting. In parentheses we have indicated the corresponding four-momenta of each particle. They are related by four-momentum conservation $k=p+k'$. The four-momentum of $h$ is parametrized by the lightcone momentum fraction $Z=p^+/k^+$, by the transverse momentum $\pt=\kt-\kpt$ and by the hadron mass $\Mh$. We define the lightcone components of a generic four-vector $v$ as $v^{\pm} = v^0\pm v^z$.

In the quantum-mechanical string+${}^3P_0$ model, the elementary splitting is described by the $2\times 2$ splitting matrix~\cite{Kerbizi:2021M20}
\begin{align}\label{eq:T}
\nonumber    T_{\qp,h,q}&=N\,C_{q',h,q}\,D_h(\Mh^2)\,\bigg\lbrace\left(1-Z\right)^a\,\exp[-\bL\,\eps^2/Z]\,\exp(-\bT\kptkpt)\bigg\rbrace^{1/2}\\
    &\times (\muq+\sigma_z\sigmaT\cdot \kpt)\times
    \begin{cases}
        \sigma_z, & h=\PM\\
        \GL\,\VL^*+\GT\,\VT^*\cdot\sigmaT\cdot\sigma_z, &h=\VM,
    \end{cases}
\end{align}
where $N$ is a normalization factor and $\eps^2=\Mh^2+\ptpt$ is the squared transverse energy of the hadron. The coefficient $C_{q',h,q}$ describes the elementary splitting in flavor space. It accounts for the strangeness suppression, the isospin wave function of $h$ and other suppression factors (e.g.~those for the production of $\eta$ and $\eta'$ mesons) and it is the same as in the implementation of the LM in \Pythia. The function $D_h(\Mh^2)$ is a spectral function whose modulus square gives the distribution of the hadron mass. It is a Breit--Wigner function for resonances and a Dirac's delta function for the stable mesons~\cite{Kerbizi:2021M20}. The quantity in the brackets is the square-root of the splitting function of the LM. It depends on the free parameters $a$, $\bL$ and $\bT$. $a$ and $\bL$ are the same as the \Pythia parameters \texttt{StringZ:aLund} and \texttt{StringZ:bLund}, respectively, whereas $(2\bT)^{-1/2}$ is the same as the \Pythia parameter \texttt{StringPT:sigma}. 

The quantity $\muq+\sigma_z\sigmaT\cdot\kpt$ appearing in the second line of Eq.~(\ref{eq:T}) is a $2\times 2$ matrix that implements the ${}^3P_0$ mechanism of quark pair production in Fig.~(\ref{fig:3P0}), and it is referred to as the ${}^3P_0$ propagator~\footnote{We have defined the vector of Pauli matrices $\sigmabf=(\sigmaT,\sigma_z)=(\sigma_x,\sigma_y,\sigma_z)$.}. It depends on the so-called complex mass $\muq=\Re(\mu_{q'})+\i\,\Im(\mu_{q'})$, whose real and imaginary parts are phenomenological parameters. In particular, $\Im(\muq)$ is responsible for the transverse spin effects such as the Collins effect and the dihadron production asymmetry while $\Im(\muq^2)=2\,\Re(\muq)\,\Im(\muq)$ is responsible for longitudinal spin effects such as the jet-handedness~\cite{Kerbizi:2018qpp} (or the function $G_1^{\perp}$ describing the fragmentation of a longitudinally polarized quark to a pair of unpolarized hadrons~\cite{Bianconi:1999cd,Hayward:2021psm}). In the string+${}^3P_0$ model the complex mass $\muq\equiv \mu$ is taken to be the same for all quark flavors. We thus consider the free parameters of the ${}^3P_0$ propagator to be $\Re(\mu)$ and $\Im(\mu)$.

The other term in the second line in Eq.~(\ref{eq:T}) indicates the coupling of the quarks to the emitted meson in the rest frame of the latter~\footnote{The rest frame of the VM is reached from the string rest frame by the composition of boosts described in Ref.~\cite{Kerbizi:2021M20}.}. For VMs it depends on the linear polarization vector $\V=(\VT,\VL)$. The complex parameters $\GT$ and $\GL$ are the coupling constants of the quarks to the transverse ($\VT$) and longitudinal ($\VL$) polarization vectors of the meson. The relevant free parameters are the vector meson suppression factor $\fVM=2|\GT|^2+|\GL|^2$, the fraction $\fL=|\GL|^2/(2|\GT|^2+|\GL|^2)$ of longitudinally polarized VMs and the parameter $\thetaLT=\rm{arg}(\GL/\GT)$ responsible for the oblique polarization of the meson.

 The splitting matrix in Eq.~(\ref{eq:T}) is the basic ingredient of the string+${}^3P_0$ model used i) for the evaluation of the probability emission for $h$ in the splitting $q\rightarrow h+q'$, ii) the calculation of the spin-density matrix of $h$ if it is a VM and iii) the propagation of the spin information to the leftover quark $q'$ by using the Collins--Knowles recipe~\cite{Collins:1987cp,Knowles:1988vs}. 
 The detailed recursive algorithm of the string+${}^3P_0$ model with PM and VM production can be found in Ref.~\cite{Kerbizi:2021M20}.

The string fragmentation in Fig.~\ref{fig:string+3P0} can be equivalently viewed as the recursive repetition of elementary antiquark splittings $\qbar\rightarrow h+\qbarp$, owing to the so-called left--right asymmetry~\cite{Andersson:1983jt}. Such splitting is described by a $2\times 2$ matrix $T_{\qbarp,h,\qbar}$ of the same form as in Eq.~(\ref{eq:T}) and with the same free parameters. The expression of $T_{\qbarp,h,\qbar}$ can be found in Ref.~\cite{Kerbizi:2023luv}.

\begin{figure}[htbp]
\centering
\includegraphics[width=.47\textwidth]{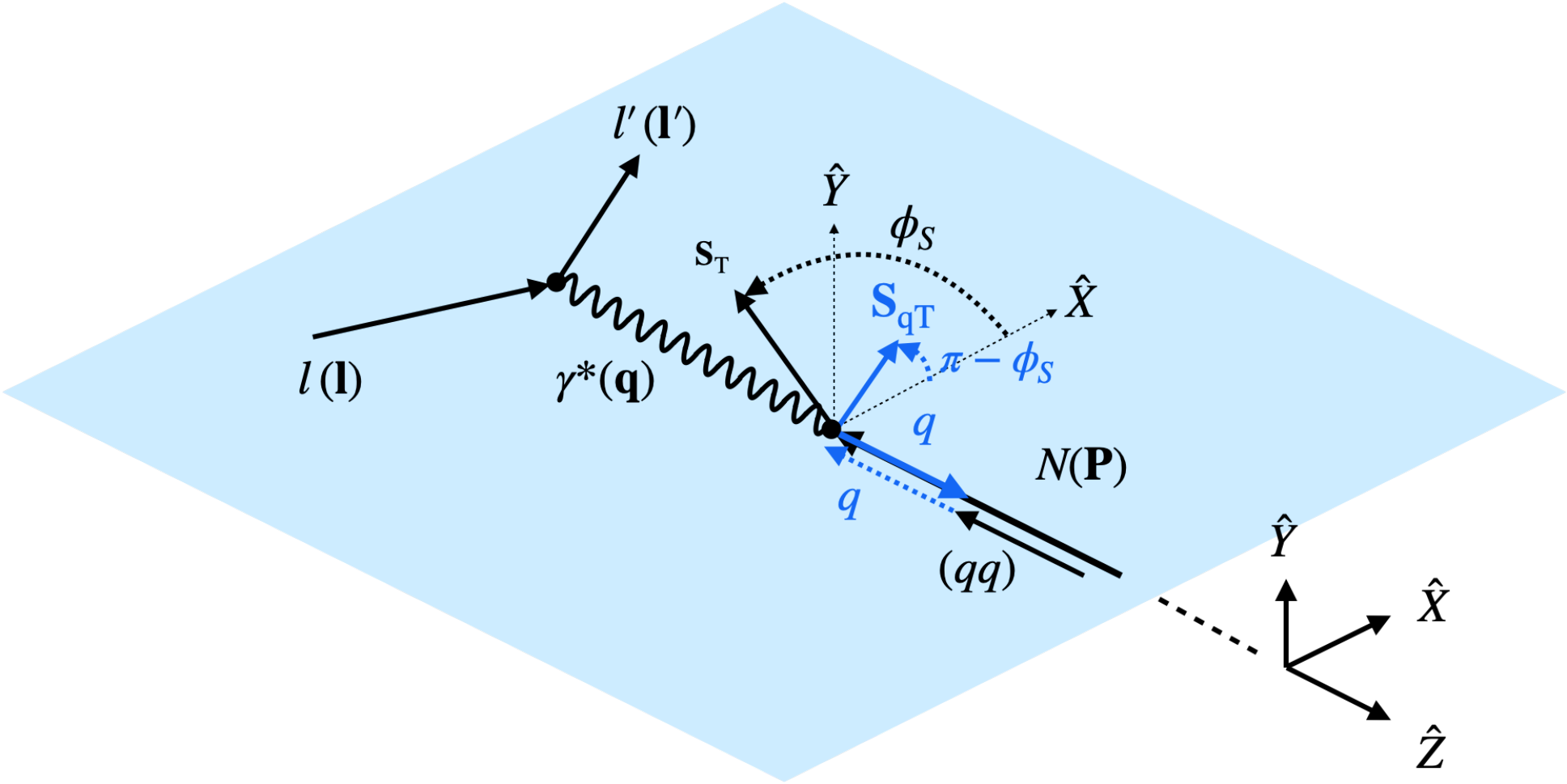}
\qquad
\includegraphics[width=.47\textwidth]{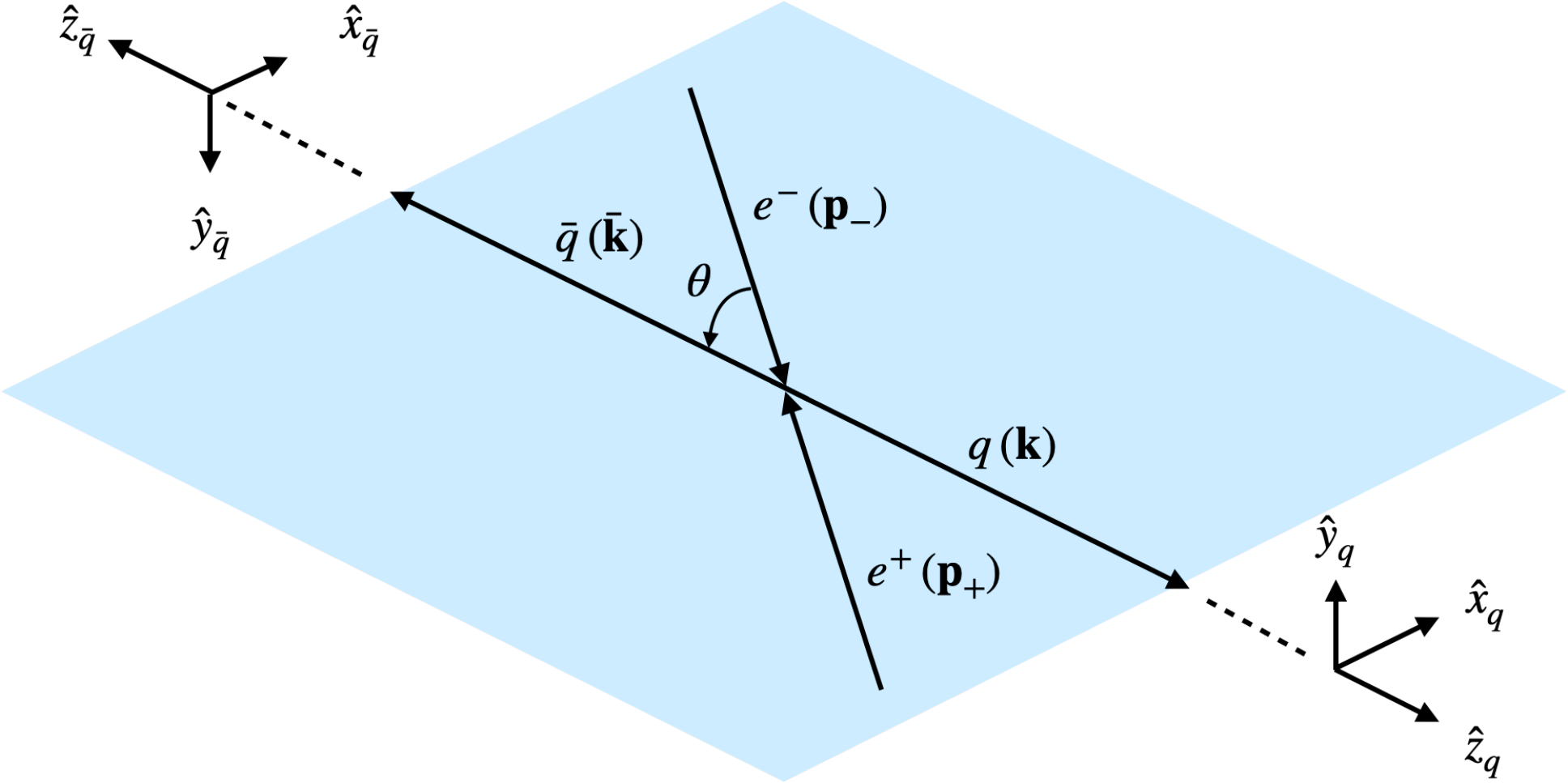}
\caption{Reference axes used for the hard scattering kinematics in the GNS for DIS (a) and in the \CMS{} for $e^+e^-$ annihilation (b). Also shown are the nucleon transverse polarization $\ST$ and the scattered quark transverse polarization $\SqT$ in the GNS.
\label{fig:DIS_e+e-}}
\end{figure}

\subsection{Interface of the model to \Pythia}
\paragraph{Deep inelastic scattering.} In this work we consider the DIS process with a transversely polarized nucleon target $N$, which is best described in the so-called gamma-nucleon system (GNS). The GNS is defined by the set of axes $\lbrace \Xu, \Yu, \Zu\rbrace$ and is represented in Fig.~\ref{fig:DIS_e+e-} (left). We indicate the initial and final lepton momenta by $\lbf$ and $\lpbf$ respectively, and the exchanged virtual-photon momentum by $\qbf=\lbf-\lpbf$~\footnote{The corresponding four-momenta are indicated in italics.}. The axis $\Zu=\qbf/|\qbf|$ defines the longitudinal direction, whereas $\Yu=\lbf\times\lpbf/|\lbf\times\lpbf|$ is the normal vector to the lepton scattering plane and $\Xu=\Yu\times \Zu=\lbf_{\perp}/|\lbf_{\perp}|$ is given by the transverse momentum $\lbf_{\perp}$ of the beam lepton with respect to $\qbf$.

In DIS a string is stretched between the scattered quark $q$ and the remnant $\qbarR$. To handle the spin-dependent fragmentation of the string in \StringSpinner, the transverse ($\SqT$) and longitudinal ($\SqL$) components of the polarization vector of the scattered quark in the GNS are required. They are calculated as
\begin{eqnarray}\label{eq:SqT}
    \SqT = \Dnn(y)\,\frac{\hq(x)}{\fq(x,Q^2)}\,\left[\S_{\T}-2\,\left(\S_{\T}\cdot\Xu\right)\,\Xu\right], && \quad \SqL = \textbf{0}
\end{eqnarray}
where $\S_{\T}$ is the transverse polarization vector of the target, $\Dnn(y)=2(1-y)/[1+(1-y)^2]$ is the transverse depolarization factor of the struck quark due to the hard scattering and $x=Q^2/(2\PN\cdot q)$ is the Bjorken-$x$ variable. In the rest frame of the nucleon target, whose four-momentum is indicated by $\PN$, the variable $y=\PN\cdot q/\PN\cdot \l$ is the fraction of the initial lepton energy carried by the virtual photon. The quark transverse polarization is therefore proportional to the ratio between the transversity $\hq$ and the unpolarized quark PDF $\fq$. \StringSpinner implements parametrisations of transversity for valence $u$ and $d$ quarks, which are obtained from fits to the extractions in Ref.~\cite{Martin:2014wua}. The transversity functions for other quarks are taken to be vanishing in agreement with the extractions. Note also that, in the current implementation in \StringSpinner, the transversity PDFs depend only on $x$ [see Eq.~(\ref{eq:SqT})].

The quark polarization $\Sq=\SqT+\SqL$ obtained from Eq.~(\ref{eq:SqT}) is encoded in the fragmenting quark spin density matrix $\rho(q)=(1+\sigmabf\cdot\Sq)/2$. This quantity is used as initial condition for the simulation of spin-dependent fragmentation of the string stretched between the scattered quark and the target remnant $\qbarR$. Note that the remnant is considered to be unpolarized in the current \StringSpinner package.

\paragraph{$\boldsymbol{e^+e^-}$ annihilation.}
We describe the $e^+e^-$ annihilation in the \CMS, where we introduce the quark helicity frame (QHF) of $q$ and the antiquark helicity frame (AHF) of $\qbar$, as shown in Fig.~\ref{fig:DIS_e+e-} (right). The former is defined by the set of axes $\lbrace \xq, \yq, \zq\rbrace$ while the latter is defined by the set of axes $\lbrace \xqbar, \yqbar, \zqbar\rbrace$. Indicating by $\kVec$ the quark momentum in the \CMS, the axes of the QHF are obtained by $\zq=\kVec/|\kVec|$, $\yq=\pmin\times \kVec|/|\pmin\times\kVec|$ and $\xq=\yq\times \zq$. The axes of the AHF are obtained analogously by the substitution $\kVec\rightarrow \kbarVec$, where $\kbarVec$ is the antiquark momentum.

In $e^+e^-$ annihilation a string is stretched between $q$ and $\qbar$, whose spin states are correlated. The correlations are implemented by the joint spin density matrix $\rho(\q,\qbar)$ of the $\q\qbar$ pair in the \CMS. Assuming the annihilation process to be mediated by a virtual photon $\gamma^*$, the matrix $\rho(\q,\qbar)$ reads~\cite{Kerbizi:2024vpd}
\begin{eqnarray}\label{eq:rho qqbar}
    \rho(\q,\qbar)=\Iden_q\otimes \Iden_{\qbar} -\sigmaZq\otimes\sigmaZqbar +\frac{\sin^2\theta}{1+\cos^2\theta}\,\left(\sigmaXq\otimes \sigmaXqbar+\sigmaYq\otimes\sigmaYqbar\right),
\end{eqnarray}
where $\theta$ is the angle between the beam $e^-$ momentum $\pmin$ and the quark momentum $\kVec$. The spin density matrix is given in terms of tensor products of the Pauli matrices of $\sigmaq$ of $\q$ and $\sigmaqbar$ of $\qbar$ projected on to the respective helicity frames of $q$ and $\qbar$.
It sets the initial condition for the spin-dependent string fragmentation in \StringSpinner for the simulation of $e^+e^-$ annihilation.

\paragraph{Reweighting of hadrons.}
The implementation of the spin effects for the emitted hadrons in the string fragmentation part of \Pythia is performed by a reweighting procedure. Considering for simplicity the splitting $q\rightarrow h +q'$, the procedure is as follows. If the hadron $h$ is not a PM or a VM it is rejected and a new one is tried by \Pythia. If this selection is passed, the hadron is further rejected with a probability $1/2$ to keep the composition of the
produced hadrons as in \Pythia. Otherwise $h$ is accepted with probability~\cite{Kerbizi:2026iws}
\begin{equation}\label{eq:wh}
    w_h(\kpt;\SqT)=\frac{1}{2}\,\left[1+c_h\,\frac{2\,\Im(\mu)}{|\mu|^2+\kptkpt}\,\SqT\cdot \left(\zu\times\kpt\right)\right],
\end{equation}
which can be interpreted as the ratio of the probabilities for emitting $h$ with and without spin effects in the string+${}^3P_0$ model, and it is calculated using the splitting matrix in Eq.~(\ref{eq:T}). The probability $w_h$ involves the mixed product $\SqT\cdot(\zu\times \kpt)$, which correlates the transverse polarization of the fragmenting quark and the transverse momentum $\kpt$ of the leftover quark $q'$ with respect to the string axis. Such correlation is the origin of the Collins effect in the model, for a non-vanishing $\SqT$ (see Sec.~\ref{sec:string+3P0 classical}). The factor $c_h$ takes the value $-1$ for $h=\PM$ and the value $\fL$ for $h=\VM$. It thus governs the relative sign and strength of the Collins effect for PMs and VMs.

A similar procedure is applied if $h$ is emitted in the antiquark splitting $\qbar\rightarrow h +\qbarp$. The complete description of the implementation of the string+${}^3P_0$ model in \StringSpinner can be found in Ref.~\cite{Kerbizi:2026iws}.

\paragraph{Propagation of spin correlations.}
The polarized fragmentation of the $q\qbarR$ string is performed by recursively emitting hadrons from the quark end towards the remnant in DIS~\cite{Kerbizi:2023cde} and from both string ends (with equal probability) in $e^+e^-$~\cite{Kerbizi:2026iws}. The spin effects are implemented for the production of mesons and the decays of VMs, and they are propagated systematically along the fragmentation chain by using the Collins--Knowles recipe~\cite{Collins:1987cp,Knowles:1988vs}.

\paragraph{Summary of the relevant free parameters.} The free parameters of the string+${}^3P_0$ model are four: $\Re(\mu)$, $\Im(\mu)$, $|\GL/\GT|$ and $\thetaLT$. They are summarized in Tab.~\ref{tab:parameters}, where the corresponding names in \StringSpinner are also shown. The parameters $\Re(\mu)$, $\Im(\mu)$ implement the ${}^3P_0$ mechanism at the string breaking, while the parameters $\fL$ and $\thetaLT$ describe the spin states of the produced VMs. Suitable values of these parameters have been used for the description of SIDIS data~\cite{Kerbizi:2023cde} and of $e^+e^-$ data~\cite{Kerbizi:2024vpd}, which were found by a ``by-eye" tuning procedure. In this work we perform the first systematic tuning of the four parameters of the string+${}^3P_0$ model. After introducing the transverse-spin dependent observables relevant for this work in Sec.~\ref{sec:observables}, we describe the strategy for the tuning of \StringSpinner as well as the results in Sec.~\ref{sec:tuning}.

\section{The spin-dependent observables}\label{sec:observables}
\subsection{The Collins asymmetry in SIDIS}\label{sec:collins-sidis}
The Collins asymmetry can be measured in SIDIS, namely the process $l\,N^{\uparrow}\rightarrow l'\, h\, X$, with a transversely polarized nucleon target $N^{\uparrow}$. The distribution of the observed hadron $h$ in the GNS is expected to be~\cite{Anselmino:2011ch}
\begin{equation}
\label{eq:dNh-sidis}
    \frac{dN_h}{d\x\,d\z\,d\PT\,d\phiC} \propto 1+\Dnn(y)\,|\ST|\,\AUT(\x,\z,\PT)\,\sin\phiC,
\end{equation}
where $\z=\PN\cdot\,P_h/\PN\cdot q$ is the fraction of the virtual photon energy (in the target rest frame) taken by $h$, and $\PT$ is the magnitude of transverse momentum $\PTv$ of $h$. 
The azimuthal angle $\phiC=\phih-\phiSq=\phih+\phiS-\pi$ is referred to as the Collins angle, where $\phih$ and $\phiSq$ are the azimuthal angles of $\PTv$ and of the scattered quark transverse polarization $\SqT$, respectively. The latter is related to the azimuthal angle $\phiS$ of the nucleon transverse polarization $\ST$ by $\phiSq=\pi-\phiS$ (see Fig.~\ref{fig:DIS_e+e-}).

The amplitude $\AUT$ of the $\sin\phiC$ modulation is the Collins asymmetry in SIDIS. The partonic expression of the asymmetry in QCD is~\cite{Anselmino:2011ch}
\begin{eqnarray}
\label{eq:AUT-coll}
\nonumber \AUT(\x,\z,\PT)&=&\frac{\sum_q\,e_q^2\,\C[\frac{\pperp\cdot\PTv}{\z\,\Mh\,\PT}\,\hq(\x,\kperpsq)\,\Hq(\z,\pperpsq)]}{\sum_q\,e_q^2\,\C[\fq(\x,\kperpsq)\,\Dq(\z,\pperpsq)]}\\
&\approx&\frac{\sum_q\,e_q^2\,\hq(\x)\,\PT\,\Hq(\z,\PT^2)/(\z\,\Mh)}{\sum_q\,e_q^2\,\fq(\x)\,\Dq(\z,\PT^2)}
\end{eqnarray}
where $e_q$ is the charge of the quark $q$ in units of the elementary charge, $\kperp$ is the intrinsic transverse momentum of $q$ in the nucleon, $\pperp$ is the transverse momentum of $h$ with respect to the direction of the fragmenting quark and $\Mh$ is the hadron mass.
The Collins asymmetry in Eq.~(\ref{eq:AUT-coll}) is thus given by the convolution between the transversity transverse-momentum-dependent (TMD) PDF $\hq(\x,\kperpsq)$ with the Collins TMD FF $\Hq(\z,\pperpsq)$.
The functions $\fq(\x,\kperpsq)$ and $\Dq(\z,\pperpsq)$ appearing in the denominator are the TMD PDF for the unpolarized quark $q$ and the TMD FF describing the fragmentation of the unpolarized quark to the unpolarized hadron $h$, respectively. A possible dependence of the Collins asymmetry on $Q^2$ is neglected. The convolution operation involves an integration over the unobserved transverse momenta~\cite{Anselmino:2011ch}.


The Collins asymmetry in Eq.~(\ref{eq:AUT-coll}) was measured to be non-vanishing in SIDIS with a transversely proton target by HERMES~\cite{HERMES:2008mcr,HERMES:2020ifk} and by COMPASS~\cite{COMPASS:2014bze}. It has allowed for the extraction of transversity and the Collins FF by the global analyses of SIDIS and $e^+e^-$ data~\cite{Anselmino:2013vqa,Martin:2014wua,Kang_transv_evolution,Cammarota:2020qcw}. The Collins asymmetry has been extensively studied in the context of the string+${}^3P_0$ model~\cite{Kerbizi:2021M20} and is quantitatively reproduced by \StringSpinner ~\cite{Kerbizi:2023cde}.

Note that in the \Pythia simulations, the intrinsic transverse momentum $\kperp$ is included as part of the treatment of the nucleons remnant in the DIS collision, and it is referred to as the primordial-$k_{\T}$. It is generated by the Gaussian distribution $g(\kperpsq)=(2\pi\sigma_{\kperp}^2)^{-1}\times\exp[-\kperpsq/(2\sigma_{\kperp}^2)]$, where the parameter $\sigma_{\kperp}$ is chosen to mainly reproduce collider data. In this work we have set this parameter to zero by using the \Pythia setting \texttt{BeamRemnants:primordialKT = off}, effectively switching off the generation of the primordial-$k_{\T}$. This is equivalent to taking $\hq(x,\kperpsq)=\hq(x)\,\delta^{(2)}(\kperp)$ and $\fq(x,\kperpsq)=\fq(x)\,\delta^{(2)}(\kperp)$ and leads to the expression of the Collins asymmetry in the second line in Eq.~(\ref{eq:AUT-coll}), which depends on the collinear transversity and unpolarized PDFs. The effect of $\kperp$ on the Collins asymmetry has been studied in the context of the string+${}^3P_0$ model in Ref.~\cite{Kerbizi:2018qpp}, and shown to affect the Collins effect for the favored fragmentation $u^{\uparrow}\rightarrow \pi^+ +X$ at large $z$ and for all $\PT$ values. For this reason, in this work we temporarily exclude from the tuning of \StringSpinner the Collins asymmetries measured as a function of $\PT$.

\subsection{The dihadron asymmetry in SIDIS}
If two hadrons $h_1$ and $h_2$ with momenta $\Pone$ and $\Ptwo$ are observed in the same event in SIDIS, their angular distribution in the GNS is expected to be~\cite{Bianconi:1999cd,COMPASS:2014ysd}
\begin{equation}
\label{eq:dNhh-sidis}
     \frac{dN_{hh}}{d\x\,d\z\,d\Mhh\,d\phiRS} \propto 1+\Dnn(y)\,|\ST|\,\langle\sin\theta\AUThh\rangle(\x,\z,\Mhh)\,\sin\phiRS,
\end{equation}
where $z=z_1+z_2$ is the fractional energy of the hadron pair, $\Mhh=\sqrt{(\Pone+\Ptwo)^2}$ is the invariant mass and $\theta$ is the angle between the relative momentum of the pair and its total momentum in the rest frame of the pair. The angular modulation in Eq.~(\ref{eq:dNhh-sidis}) involves the azimuthal angle $\phiRS=\phiR-\phiSq=\phiR+\phiS-\pi$, where $\phiR$ is the azimuthal angle of the relative transverse momentum of the pair
\begin{equation}
\label{eq:RT}
\RT=\ztwo\pTone/z-\zone\pTtwo/z.
\end{equation}

The amplitude $\AUThh$ of the $\sin\phiRS$ modulation in Eq.~(\ref{eq:dNhh-sidis}) is referred to as the dihadron asymmetry and the corresponding partonic expression in QCD is~\cite{Bianconi:1999cd}
\begin{equation}
\label{eq:AUT-hh}
\AUThh(\x,\z,\Mhh)=\frac{\sum_q\,e_q^2\,\hq(\x)\,\Hangleq(\z,\Mhh)}{\sum_q\,e_q^2\,\fq(\x)\,\Dhhq(\z,\Mhh)}.
\end{equation}
It couples transversity to the IFF in collinear factorization, and does not depend on unobserved transverse momenta [cf.~with Eq.~(\ref{eq:AUT-coll})]. The function $\Dhhq$ in the denominator is the spin-summed FF that describes the fragmentation of an unpolarized quark to a pair of unpolarized hadrons. A possible dependence of the asymmetry on $Q^2$ is neglected. The dihadron asymmetry was used for the extraction of transversity and the IFF by the combined analysis of SIDIS and $e^+e^-$ data~\cite{Radici:2015mwa,Martin:2014wua,Cocuzza:2023oam}.


The IFF can arise from different mechanisms. One mechanism is the interference between quantum amplitudes associated with two competing channels for the production of the hadron pair, such as the direct production of the pair versus its production through a resonance decay~\cite{Collins:1994ax}, the production of the pair from the decays of two different resonances~\cite{Jaffe:1997hf} and, more generally, the production of the pair in different relative partial waves~\cite{Bacchetta:2002ux,Bacchetta:2006un}. Another mechanism is provided by the string+${}^3P_0$ model, where the dihadron production asymmetry is interpreted as a relative Collins effect of the pair~\cite{Artru:2010st}. Quantitative studies with the string+${}^3P_0$ model were performed using standalone MC simulations~\cite{Kerbizi:2018qpp,Kerbizi:2021M20} and \StringSpinner\cite{Kerbizi:2023cde}. In this work the dihadron asymmetry originates from the ${}^3P_0$ mechanism, which is same mechanism as for the Collins effect.

\subsection[The Collins asymmetries in $e^+e^-$]{The Collins asymmetries in $\boldsymbol{e^+e^-}$}\label{sec:Collins asymmetries e+e-}
To measure the Collins effect in inclusive two-hadron production in $e^+e^-$ annihilation, namely by the process $e^+e^-\rightarrow h_1\,h_2\,X$, with $h_1$ and $h_2$ belonging to different hemispheres, two methods have been introduced: the thrust axis method that leads to the asymmetry $\AOneTwo$ and the hadronic plane method that leads to the asymmetry $\Azero$. The methods analyze the final state hadrons in the center-of-mass frame of the $e^+e^-$ event and use different reference planes for the measurement of the relevant azimuthal angles that lead to different theoretical expressions for the $\AOneTwo$ and $\Azero$ asymmetries.

A quantity used by both methods is the thrust axis $\n$ that gives the best approximation of the $\q\qbar$ axis. The axis $\n$ is defined as the normalized vector that maximizes the event variable $T=\sum_i\,|\P_i\cdot\n|/\sum_i\,|\P_i|$, with $i$ running over the final state hadrons and $\P_i$ being the momentum of the hadron $h_i$ in the center-of-mass frame. The variable $T$ is referred to as the thrust. In the experimental analyses considered in this work, two-jet like events are selected by requiring $\Tval>0.8$ \cite{Belle:2008fdv,BaBar:2013jdt}.
To select back-to-back hadrons $h_1$ and $h_2$ in the same event, the thrust axis $\n$ is used to require $(\P_1\cdot \n)\,(\P_2\cdot \n)<0$. Additionally the selection $\QT<3.5\,\GeV/c$ is applied, to reduce the association of hadrons to the wrong hemisphere, where $\QT$ is the magnitude of the photon's transverse momentum evaluated in the rest frame of the $h_1\,h_2$ pair~\cite{Boer:1997mf,Belle:2008fdv}.

 \subsubsection[The $\AOneTwo$ asymmetry]{The $\boldsymbol{\AOneTwo}$ asymmetry}\label{sec: A12 theory}
In the thrust-axis method, the plane containing the momentum $\pmin$ of the $e^-$ beam and the thrust axis $\n$ is used to measure in the \CMS{} the azimuthal angles $\phi_1$ and $\phi_2$ of the transverse (with respect to $\n$) momenta $\PTav$ and $\PTbv$ of the hadrons $h_1$ and $h_2$, respectively.

The $\AOneTwo$ asymmetry is then measured from the distribution of the azimuthal angle $\phiH = \phi_1+\phi_2$, which is expected to be~\cite{Boer:2008fr,Anselmino:2015sxa,DAlesio:2021dcx}
\begin{eqnarray}\label{eq:dN}
N_{12}(\phiH;z_1,z_2,\PTa,\PTb)\propto 1+\frac{\langle\sin^2\theta\rangle}{\langle 1+\cos^2\theta\rangle}\,A_{12}(z_1,z_2,\PTa,\PTb)\,\cos\phiH.
\end{eqnarray}
Here $z_i=2\,E_i/\sqrt{s}$, with $i=1,2$, is the fractional energy of $h_i$, while $E_i$ is the energy of $h_i$. $\theta$ is the angle between $\pmin$ and $\n$.

The partonic expression of $\AOneTwo$ in QCD reads~\cite{Boer:2008fr,Anselmino:2015sxa,DAlesio:2021dcx}
\begin{eqnarray}\label{eq:A12}
\AOneTwo(z_1,z_2,\PTa,\PTb) = \frac{\sum_{q,\qbar}\,e_q^2\,\frac{\PTa}{z_1\MOne}\HOne(z_1,\PTa)\,\frac{\PTb}{z_2\MTwo}\HTwo(z_2,\PTb)}{\sum_{q\qbar}\,e_q^2\,\DOne(z_1,\PTa)\, \DTwo(z_2,\PTb)}.
\end{eqnarray}
The asymmetry depends on the fractional energies $z_1$, $z_2$ and on the transverse momenta $\PTa$ and $\PTb$, while we have neglected the possible dependence on the hard scale $Q^2=s$. As can be seen from the numerator in Eq.~(\ref{eq:A12}), the asymmetry involves the product of the two Collins FFs $\HOne(z_1,\PTa)$ and $\HTwo(z_2,\PTb)$ describing the fragmentations of transversely polarized $q$ and $\qbar$, respectively. The summation over the flavors and antiflavors expresses the fact that each hadron can be produced either in the fragmentation of $q$ or of $\qbar$. The denominator in Eq.~(\ref{eq:A12}) is given by the product of the spin-averaged FFs $\DOne(z_1,\PTa)$ and $\DTwo(z_2,\PTb)$, which describe the fragmentations of the unpolarized $\q$ and $\qbar$. 

The asymmetry $\AOneTwo$ is not directly measured in experimental analyses. To eliminate systematic effects originated by false asymmetries, the angular distribution in Eq.~(\ref{eq:dN}) is used to construct the normalized yields $R_{12}(\phiH)=N_{12}(\phiH)/\langle N_{12}\rangle$ in a chosen kinematic bin, where $\langle N_{12}\rangle$ is the average yield in that bin. The ratios $R_{12}^U$, $R_{12}^L$ and $R_{12}^C$ are evaluated using unlike-sign (U) and like-sign (L) pairs, while (C) use any pair of charged hadrons.
Finally the ratios
\begin{eqnarray}\label{eq:A12UL}
R_{12}^{\rm{UL(UC)}}=\frac{R_{12}^{\rm{U}}}{R_{12}^{\rm{L(C)}}}\simeq 1+\frac{\langle \sin^2\theta\rangle}{\langle 1+\cos^2\theta\rangle}\,\AOneTwoULC\,\cos\phiH,\,\,\,\,\,\,\,\,\,
\end{eqnarray}
are used to measure the amplitudes $\AOneTwoULC\simeq A_{12}^{\rm{U}}-A_{12}^{\rm{L(C)}}$~\footnote{Note that the factor $\langle\sin^2\theta\rangle/\langle1+\cos^2\theta\rangle$ is not included in the definition of the asymmetry, at variance with experimental analyses~ \cite{Belle:2019nve,Belle:2008fdv,BaBar:2013jdt,BaBar:2015mcn}.}. The measured asymmetry is thus sensitive to the difference between the Collins asymmetry in Eq.~(\ref{eq:A12}) for unlike sign hadrons ($\AOneTwo^{\rm{U}}$) and the asymmetry for like sign ($\AOneTwo^{\rm{L}}$) or charged ($\AOneTwo^{\rm{C}}$) hadrons.

\subsubsection[The $\Azero$ asymmetry]{The $\boldsymbol{\Azero}$ asymmetry}\label{sec:A0 theory}
The procedure for the evaluation of the asymmetry $\Azero$ is similar to that of $\AOneTwo$ and it uses the plane containing the momentum $\pmin$ of the $e^-$ beam and the momentum $\P_2$ of $h_2$. The relevant angle measured with respect to this plane is the azimuthal angle $\phi_0$ of the transverse momentum (with respect to $\P_2$) $\PTzero$ of $h_1$.

The angular distribution of the $h_1h_2$ pair is expected to be~\cite{Boer:1997mf,Boer:2008fr}
\begin{eqnarray}
\label{eq:N0}
N_{0}(\phi_0;z_1,z_2,\PTzero)\propto 1+\frac{\langle\sin^2\theta_2\rangle}{\langle 1+\cos^2\theta_2\rangle}\,A_{0}(z_1,z_2,\PTzero)\,\cos 2\phi_0,
\end{eqnarray}
where $\theta_2$ is the angle between $\pmin$ and $\P_2$. The partonic expression of asymmetry $A_0$ is \cite{Boer:1997mf,Boer:2008fr}
\begin{equation}\label{eq:A0}
  \Azero(z_1,z_2,\PTzero) = \frac{\sum_{q,\qbar}\,e_q^2\,\mathcal{C}\left[w_0\,\HOne\,\HTwo\right]}{\sum_{q,\qbar}\,e_q^2\,\mathcal{C}\left[\DOne\, \DTwo\right]},
\end{equation}
which depends on $z_1$, $z_2$, $\PTzero$ and $\QT$~\cite{Boer:1997mf}. The latter dependence is not explicitly shown.
At variance with the $\AOneTwo$ asymmetry in Eq.~(\ref{eq:A12}), $\Azero$ is given in terms of the convolution of FFs over the unobserved transverse momenta~\cite{Boer:1997mf,Boer:2008fr}.

To measure the asymmetry $\Azero$, the ratio $R_0^{\rm{UL(UC)}}$ between the normalized yields $R_0^{\rm{U}}=N_0^{\rm{U}}/\langle N_0^{\rm{U}}\rangle$ for unlike sign hadrons and $R_0^{\rm{L(C)}}=N_0^{\rm{L(C)}}/\langle N_0^{\rm{L(C)}}\rangle$ for like sign (L) or charged (C) hadrons is constructed. The ratio $R_0^{\rm{UL(UC)}}$ reads [cf.\ with Eq.~(\ref{eq:A0})]
\begin{eqnarray}\label{eq:A0UL}
\nonumber R_{0}^{\rm{UL(UC)}}=\frac{R_{0}^{\rm{U}}}{R_{0}^{\rm{L(C)}}}\simeq 1+\frac{\langle\sin^2\theta_2\rangle}{\langle 1+\cos^2\theta_2\rangle}\,\AzeroULC\,\cos 2\phi_0,
\end{eqnarray}
The measured asymmetry $\AzeroULC\simeq \AzeroU-\Azero^{\rm{L(C)}}$ is thus given by the difference between the Collins asymmetries for unlike charged ($\Azero^{\rm{U}}$) and like charged ($\Azero^{\rm{L}}$) or charged ($\Azero^{\rm{C}}$) back-to-back hadrons~\footnote{Note that, as for $\AOneTwoULC$, the factor $\langle\sin^2\theta_2\rangle/\langle 1+\cos^2\theta_2\rangle$ is not included in the definition of the $\AzeroULC$ asymmetry.}.

\subsection[The Artru--Collins asymmetry in $e^+e^-$]{The Artru--Collins asymmetry in $\boldsymbol{e^+e^-}$}
The Artru--Collins asymmetry is measured in the inclusive reaction $e^+e^-\rightarrow (hh)_1\,(hh)_2\,+X$, where the two pairs of hadrons $(hh)_1$ and $(hh)_2$ are produced in opposite hemispheres. As for the Collins asymmetry $\AOneTwo$, a plane is constructed using the thrust axis $\n$ and $\pmin$. Two angles are measured with respect to this plane, namely the azimuthal angles $\phi_{R_1}$ and $\phi_{R_2}$ of the relative transverse momenta $\textbf{R}_{1,\T}$ and  $\textbf{R}_{2,\T}$ [see Eq.~(\ref{eq:RT})] of the pairs $(hh)_1$ and $(hh)_2$, respectively.

The angular distribution of the back-to-back pairs is expected to be~\cite{Artru:1995zu}
\begin{eqnarray}
\label{eq:N2hee}
   N_{2h}^{e^+e^-}(\phiROneTwo;z_1,z_2,\MhhOne,\MhhTwo)\propto 1+\frac{\langle \sin^2\theta\rangle}{\langle 1+\cos^2\theta\rangle}\, \Ahhee(z_1,z_2,\MhhOne,\MhhTwo)\,\cos\phiROneTwo,
\end{eqnarray}
where $z_i$ and $M_i$ are the fractional energy and the invariant mass, respectively, of the pair $i=1,2$. The angular distribution is characterized by a $\cos\phiROneTwo$ modulation, where $\phiROneTwo=\phiROne+\phiRTwo$ correlates the azimuthal angle of the relative transverse momenta of the pairs.

The amplitude $\Ahhee$ in Eq.~(\ref{eq:N2hee}) is the Artru--Collins asymmetry, whose partonic expression in QCD is~\cite{Artru:1995zu,Boer:2003ya,Matevosyan:2018icf}
\begin{equation}
\label{eq:Ahhee}
\Ahhee(z_1,z_2,\MhhOne,\MhhTwo)=\frac{\sum_{q,\qbar}\,e_q^2\,\HhhOne(z_1,\MhhOne)\,\HhhTwo(z_2,\MhhTwo)}{\sum_{q,\qbar}\,e_q\,\DhhOne(z_1,\MhhOne)\,\DhhTwo(z_2,\MhhTwo)}.
\end{equation}
The asymmetry is thus sensitive to the product of the IFFs for the fragmentations of the quark and the antiquark. The denominator instead couples the two unpolarized FFs $\DhhOne$ and $\DhhTwo$. The sum over the active quark flavors in Eq.~(\ref{eq:Ahhee}) reflects the fact that each pair can be associated either to the quark or to the antiquark fragmentations.

The only available measurement of the Artru--Collins asymmetry has been provided by the BELLE experiment for oppositely charged pion pairs~\cite{Belle:2011cur}. The IFF entering the Artru--Collins asymmetry in Eq.~(\ref{eq:Ahhee}) is the same as the IFF appearing in the dihadron asymmetry measured in SIDIS [cf.~Eq.~(\ref{eq:AUT-hh})]. The Artru--Collins asymmetry has been used together with the dihadron asymmetry in SIDIS to extract both the transversity PDF and the IFF~\cite{Radici:2015mwa,Martin:2014wua,Cocuzza:2023oam}.

\section{Tuning of \StringSpinner}\label{sec:tuning}
\subsection{Procedure}\label{sec:procedure}
For the sake of simplifying the description of the work, let us consider the parameters of the string+${}^3P_0$ model as the components of the vector 
\begin{equation}
    \pVec=(\Re(\mu),\, \Im(\mu),\, |\GL/\GT|,\, \thetaLT).
\end{equation}
Also, let us indicate by $\O_b$ a generic observable evaluated at the kinematic bin labeled by $b$, e.g. the Collins asymmetry $\AzeroUL$  measured by BELLE in a given $z_1\times z_2$ bin. We indicate by $\OD$ the measured observable in data, and with $\OMC$ the corresponding observable evaluated with the MC simulations.

\noindent
The procedure used for the tuning of \StringSpinner consists of the following steps:
\begin{itemize}\setlength\itemsep{0em}
    \item [a.] random sampling of the parameter vector $\pVec$, leading to the different parameter configurations described by the vectors $\pVec_1,\dots,\pVec_{\Ngen}$,
    \item[b.] for each $\pVec_i$, with $i=1,\dots,\Ngen$, run \Pythia with \StringSpinner in the kinematic configurations of the BELLE, BABAR, COMPASS and HERMES experiments, producing the corresponding MC samples
    \item[c.] for each MC sample evaluate the relevant observables $\OMC_1, \OMC_2,\dots$
    \item[d.] use the \Professor \texttt{2.5.8} package to
    \begin{itemize}\setlength\itemsep{0em}
        \item[-] parametrize $\OMC_b(\pVec)$ as a function of the parameter vector $\pVec$ for each bin $b$
        \item[-] perform the minimization of the $\chi^2$ variable,
        \begin{equation}\label{eq:X2}
            \chi^2(\pVec)=\sum_{\O,b}\,w_{\O,b}\,\frac{[\OMC_b(\pVec)-\OD_b]^2}{\sigma_{\OMC_b}^2+\sigma_{\OD_b}^2},
        \end{equation}
        and obtain the vector of tuned parameters $\pVecTune$, here referred also as the ``tune''.
    \end{itemize}
\end{itemize}

\noindent
In step~a), the sample $\lbrace \pVec_1,\dots,\pVec_{\Ngen}\rbrace$ of the parameter vector is obtained by generating each parameter of the string+${}^3P_0$ model via uniform sampling in the respective interval given in Tab.~\ref{tab:limits}. Note that $\Re(\mu)$, $\Im(\mu)$ and $|\GL/\GT|$ do not have theoretical upper limits and the values shown in Tab.~\ref{tab:limits} are suggested by the previous studies~\cite{Kerbizi:2018qpp,Kerbizi:2021M20}.

In step~b), we generated $\Ngen=100$ parameter samples and thus MC runs. For each run, $30\times10^6$ events were generated irrespective of the kinematic configuration; this was found to be a reasonable compromise between MC running time and the statistical stability required for accurate interpolation of the observables. The total amount of generated ($e^+e^-$ and DIS) events was $9\times 10^9$. For the generation we used \Pythia 8.309. We have checked that the results do not change if \StringSpinner is used together with the more recent \Pythia 8.317, provided that the same \Pythia parameters are used~\footnote{Note that the default value of the \Pythia parameter \texttt{StringFragmentation:stopMass}, which regulates the termination of the string fragmentation process, was 1.0 in the version 8.309. It was changed to 0.8 in later versions of \Pythia, and in particular in \Pythia 8.317. We checked that this change has a small effect on the Collins asymmetries $\AOneTwo$ in $e^+e^-$ for $z_1>0.8$ and $z_2>0.8$.}.

\begin{table}[bt]
\centering
\begin{tabular}{lrr}
\toprule
Parameter & Min & Max \\
\midrule
$\Re(\mu) \quad[\GeV/c^2]$   & $0$ & $1$ \\
$\Im(\mu) \quad[\GeV/c^2]$   & $0$& $1$\\
$|\GL/\GT|$ & $0$ & $5$ \\
$\thetaLT \quad[\mathrm{rad}]$  & $-\pi$ & $\pi$\\
\bottomrule
\end{tabular}
\caption{The limits of the parameter space used in the tuning.} \label{tab:limits}
\end{table}

To analyze the MC samples in step~c) we used the same analysis programs employed in previous studies of the \StringSpinner results~\cite{Kerbizi:2023cde,Kerbizi:2024vpd}. This output was converted to the data format readable by \Professor by using the \Yoda package~\cite{Buckley:2023xqh}.

In the calculation of the $\chi^2$ in Eq.~(\ref{eq:X2}) in step~d), the summation runs over the bin $b$ of a given observable $\O$, and over the considered observables. The data points that enter Eq.~(\ref{eq:X2}) are taken with equal weights, i.e.~$w_{\O,b}=1$ (see Tab.~\ref{tab:data}). For the parametrization of an observable $\OMC$ at the given bin $b$ as a function of the parameter vector $\pVec$ we use a polynomial of degree 4. With this polynomial and four free parameters to be tuned, \Professor requires a minimum of $70$ runs; the $\Ngen=100$ runs performed in this work hence give a degree of overconstraint to the interpolation fit, stabilising it against outlier sample points with the resulting tune being an analytic least-squares optimum.

\begin{figure}[b]
\centering
\qquad
\includegraphics[width=.50\textwidth]{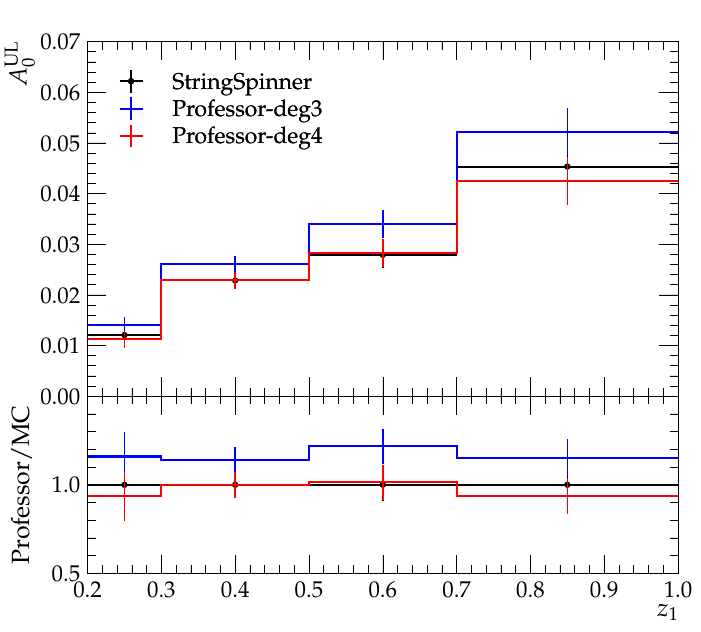}
\caption{The Collins asymmetry $\AzeroUL$ for pions as a function of $z_1$ for $0.3<z_2<0.4$ in the BELLE kinematics. The black points show the simulated asymmetries for a given parameter setting of \StringSpinner. The blue (red) lines show the asymmetries parametrized by \Professor using a degree $3$ ($4$) polynomial. \label{fig:parametrization}}
\end{figure}

\subsection{Parametrization of the asymmetries}
For the description of the dependence of the $\Azero$ asymmetries in $e^+e^-$ as a function of $\pVec$, we found that polynomials of degree 3, used by default by \Professor, are not sufficient. The simplest polynomial that correctly reproduces the $\Azero$ asymmetries  has degree 4. This can be seen in Fig.~\ref{fig:parametrization}, where the $\AzeroUL$ asymmetry for pions evaluated as a function of $z_1$ in the interval $0.3<z_2<0.4$ in the kinematic configuration of the BELLE experiment is shown as a representative example. The points show the asymmetries obtained by \StringSpinner for the first generated parameter vector $\pVec_1$. The blue (red) lines show instead the corresponding parametrization of the asymmetries provided by \Professor using a degree-3(4) polynomial. As can be seen, a degree-3 polynomial fails to reproduce the $\AzeroUL$ asymmetry, while a degree-4 polynomial is enough to correctly reproduce the asymmetry.

For the description of the parameter dependence of the Collins asymmetries in SIDIS the use of degree-3 polynomials is enough. However, to describe both $e^+e^-$ and DIS observables on an equal footing, we use degree-4 polynomials for both cases.

\subsection{The considered data}\label{sec:data}
The data considered for the tuning of \StringSpinner are summarized in Tab.~\ref{tab:data}. From the $e^+e^-$ data, we use the Collins asymmetries $\AzeroUL$ and $\AzeroUC$ measured in $e^+e^-$ for charged pions by BELLE~\cite{Belle:2008fdv} and for charged pions and kaons by BABAR~\cite{BaBar:2013jdt,BaBar:2015mcn}. The BELLE asymmetries~\cite{Belle:2008fdv} and the BABAR asymmetries in Ref.~\cite{BaBar:2015mcn} are given as a function of the fractional energy $z_1$ and in bins of the fractional energy $z_2$. The BABAR asymmetries in Ref.~\cite{BaBar:2013jdt} are instead evaluated as a function of the transverse momentum $\PTzero$. We have removed 4 points from the BABAR data set, shown by the gray points in Fig.~\ref{fig:babar-2015-A0-pik-kk}, which can not be reproduced by the model.
The number of $e^+e^-$ data points entering the tuning is therefore~142.

\begin{table}
\centering 
\begin{tabular}{llrllr@{}c!{\quad}r@{}c}
\toprule 
Experiment & Asymmetry & Ref. & Hadrons & Variables & Points & & $\chiTune$ & \\
\midrule 
BABAR & $\Azero$ & \cite{BaBar:2013jdt} & $\pi\pi$ & $\PTzero$ & 18 & & 21.0 & \\ %
& $\Azero$ & \cite{BaBar:2015mcn} & $\pi\pi$ & $z$ & 32 & & 35.6 & \\ %
& $\Azero$ & \cite{BaBar:2015mcn} & $\pi K$ & $z$ & 30 & & 15.4 & \\ %
& $\Azero$ & \cite{BaBar:2015mcn} & $KK$ & $z$ & 30 & & 40.5 & \\ 
\addlinespace 
BELLE & $\Azero$ & \cite{Belle:2008fdv} & $\pi\pi$ & $z$ & 32 & & 31.5 & \\ 
\addlinespace 
COMPASS & $\AUT$ & \cite{COMPASS:2014bze} & $\pi$ & $z$ & 16 &* & 17.9 &*\\ %
& $\AUT$ & \cite{COMPASS:2014bze} & $K$ & $x,\,z$ & 45&* & 39.5 &*\\
\addlinespace 
HERMES & $\AUT$ & \cite{HERMES:2010mmo} & $\pi$ & $x,\,z$ & 42&* & 78.5&*\\ %
& $\AUT$ & \cite{HERMES:2010mmo} & $K$ & $x,\,z$ & 28&* & 33.2&*\\
\midrule 
Total tune & & & & & 142 & & 144.0 & \\
With SIDIS  & & & & & 273&* & 313.1&* \\
\bottomrule 
\end{tabular} \caption{ Summary of the data on the Collins asymmetries $\Azero$ in $e^+e^-$ and $\AUT$ in SIDIS considered in the tuning of \StringSpinner. The data indicated by an asterisk are not included in the baseline tune.} 
\label{tab:data} \end{table}

Concerning the SIDIS data, we use the Collins asymmetries measured for pions and kaons by COMPASS~\cite{COMPASS:2014bze} and by HERMES~\cite{HERMES:2010mmo}. Only the asymmetries measured as a function of $x$ and $z$ are used in the evaluation of the $\chi^2$ in Eq.~(\ref{eq:X2}). As described in Sec.~\ref{sec:collins-sidis}, the shape of the Collins asymmetry as a function of $\PT$ for favoured fragmentation is sensitive to the value of the primordial transverse momentum $\kperp$~\cite{Kerbizi:2018qpp}. For this reason, the Collins asymmetries measured as a function of $\PT$ have been excluded from the tuning procedure in this work. Also excluded are the Collins asymmetries for charged pions measured as a function of $x$ by COMPASS~\cite{COMPASS:2014bze}, which were used for the extraction of the same transversity PDFs~\cite{Martin:2014wua} employed by \StringSpinner. The total number of considered SIDIS data points is 131.

\subsection{Tune results}\label{sec:tune}
We have explored two options for the tuning. The first option takes into account only the $e^+e^-$ data in Tab.~\ref{tab:data}. It is indicated in the following by ``baseline'' tune and it is our final tune. The second option includes in addition the SIDIS data in Tab.~\ref{tab:data}, and is referred to in the following as the ``extended'' tune. The latter option is our first attempt for a joint description of transverse-spin effects in both $e^+e^-$ and SIDIS data. Let us reiterate that currently \StringSpinner does not include the effects of parton showers, and employs $x$-dependent transversity PDFs. The effects of evolution with the hard scale of the collision are therefore neglected in this work.

For each tuning option, the minimization procedure of the $\chi^2$ in Eq.~(\ref{eq:X2}) yields two minima, namely a global and a local minimum. The resulting parameter values are summarized in Tab.~\ref{tab:parameters}. For the baseline tuning option, the $\chi^2$ minimization leads to the parameter vectors $\pVecTune=(0.30, 0.38, 0.53, -0.05)$ and $\pVecB=(0.24, 0.38, 1.11, 2.57)$. The vector $\pVecTune$ gives $\chiTune/\NDF\simeq 1.04$ and is our tune, while the vector $\pVecB$ gives $\chi^2_{\rm loc.}/\NDF\simeq 1.32$ and stems from a local minimum. The number of degrees of freedom is $\NDF=138$. The quality of the description of the data by $\pVecTune$ is rather good, as can also be deduced from the breakdown of the contributions to the chi-square of the considered $\Azero$ asymmetries. Also shown in Tab.~\ref{tab:data} are the corresponding $\chi^2$ values evaluated by using the measured Collins asymmetries in SIDIS (indicated by the asterisk) and the corresponding asymmetries simulated with \StringSpinner using $\pVecTune$. As can be seen, a satisfactory description of the SIDIS data is achieved even though only the $e^+e^-$ data are included in the tuning.

Concerning the values of the string+${}^3P_0$ parameters, the tuned value $|\GL/\GT|=0.53$ leads to $\fL\simeq 0.12$. This means that to reproduce the $\Azero$ asymmetries measured in $e^+e^-$ annihilation the VMs are required to be produced with a linear polarization transverse to the string axis. Also, given the small value found for $\thetaLT$, the interferences between the longitudinal and the transverse polarization states of the VMs with respect to the string axis are negligible.
This is at variance with the parameter values stemming from the local minimum at $\pVecB$, which points to the production of VMs with nearly an equal admixture of longitudinal and transverse spin states with respect to the string axis ($\fL\simeq 0.38$) and non-vanishing interferences among them ($\thetaLT=2.57$). Note that this value of $\fL$ is similar to the alignment parameters measured for $\rho$ mesons at LEP~\cite{DELPHI:1997ruo,OPAL:1999hxs}. Note also that the two minima are located at similar values of $\mu$, with a slight difference for $\Re(\mu)$. 

\begin{table}
\centering
\begin{tabular}{llrrr}
\toprule 
Parameter& Name in generator & $\pVecTune$  & $\pVecB$ & $\pVecC$\\
\midrule 
$\Re(\mu) \quad[\GeV/c^2]$ & \blue{\texttt{StringSpinner:ReMu}} & 0.30 & 0.24 & 0.27\\
$\Im(\mu) \quad[\GeV/c^2]$ & \blue{\texttt{StringSpinner:ImMu}} & 0.38 & 0.38 & 0.60\\
$|\GL/\GT|$ & \blue{\texttt{StringSpinner:GLGT}}           & 0.53 & 1.11 & 0.42\\
$\thetaLT \quad[\mathrm{rad}]$ & \blue{\texttt{StringSpinner:thetaLT}}         & -0.05& 2.57 & 0.45\\
\bottomrule 
\end{tabular}
\caption{Summary of the tuning results for the free parameters of the string+${}^3P_0$ model. Also shown are the parameter names in \StringSpinner. The parameter vector $\pVecTune$ is our final tune. The description of the vectors $\pVecB$ and $\pVecC$ is given in the text.
\label{tab:parameters}}
\end{table}

The extended tuning option, which includes both the $e^+e^-$ and the SIDIS data in Tab.~\ref{tab:data}, leads also to two minima. The global minimum is reached by the parameter vector $\pVecC=(0.27,0.60,0.42,0.45)$, also shown in Tab.~\ref{tab:parameters} in the rightmost column. It gives $\chiC/\NDF\simeq 1.16$ with $\NDF=269$, which means that a good description of both the considered Collins asymmetries in $e^+e^-$ and in SIDIS is obtained. The local minimum is instead reached by the vector $\pVecB^{\,'}=(0.24,0.40,1.09,2.49)$ and it gives a reduced chi-square of about 1.29. The local minimum found by performing the tuning using both $e^+e^-$ and SIDIS data is thus nearly the same as that found using only the $e^+e^-$ data, as can be deduced by comparing $\pVecB^{\,'}$ with $\pVecB$. For this reason, $\pVecB^{\,'}$ is not reported in Tab.~\ref{tab:parameters}.

Finally, the values of the parameters of the string+${}^3P_0$ model given by $\pVecTune$, $\pVecB$ and $\pVecC$ differ as compared with the corresponding values obtained by a ``by-eye" tuning procedure in Ref.~\cite{Kerbizi:2024vpd}. The parameter vector used in the latter case was $\pVec_{``by-eye"}=(0.42, 0.76, 0.52, -0.65)$. In the VM sector, the parameter $|\GL/\GT|$ is similar to the tune value found in this work while $\thetaLT$ is different. Such difference is compensated by the different values of complex mass $\mu$ between the two sets, namely by the different values of the parameters in the ${}^3P_0$ sector of the model.

\subsection{Study of the tuning stability and parameter uncertainties}
\paragraph{The replica method.}
To study the uncertainties associated with the tuned parameters as well as the correlations between the parameters we have employed the replica method, which consists of two parts.

Firstly, we build sets of pseudo-data for all the measured Collins asymmetries in Tab.~\ref{tab:data}. A set of pseudo-data is referred to as a replica. To produce a replica, for every measured data point $\OD_b$ (i.e., the asymmetries $\Azero$ and $\AUT$) we generate a pseudo-data point $\ODrep_b$ according to a Gaussian distribution with mean value $\OD_b$ and with standard deviation given by the uncertainty $\sigma_{\OD_b}$. For this uncertainty estimation, $N_R=200$ replica datasets were created.

Secondly, for each replica $r=1,\dots,N_R$ we repeat the minimization procedure of d) in Sec.~\ref{sec:procedure} by minimizing the chi-square function
\begin{equation}\label{eq:X2-rep}\tilde{\chi}^2(\pVec)=\sum_{\Orep,b}\,w_{\O,b}\,\frac{[\OMC_b(\pVec)-\ODrep_b]^2}{\sigma_{\OMC_b}^2+\sigma_{\OD_b}^2},
\end{equation}
which yields the tuned vector of parameters $\pVecTuneRep$ ($\vec{p}_{\rm ext,r}$) for the baseline (extended) tune. Note that the only difference between the chi-square functions in Eq.~(\ref{eq:X2}) and Eq.~(\ref{eq:X2-rep}) is the substitution $\OD\rightarrow \ODrep$. The minima of the two functions are related by $\langle \tilde{\chi}^2_{\rm{min}}\rangle\simeq \chi^2_{\rm{min}}+\NDF$, where the average value is taken by summing over all replicas, and $\NDF$ is the number of degrees of freedom. The values of the parameters of the string+${}^3P_0$ model obtained from the tuning performed for each replica are then stored and analyzed.

\begin{figure}[tbh]
\centering
\qquad
\includegraphics[width=.90\textwidth]{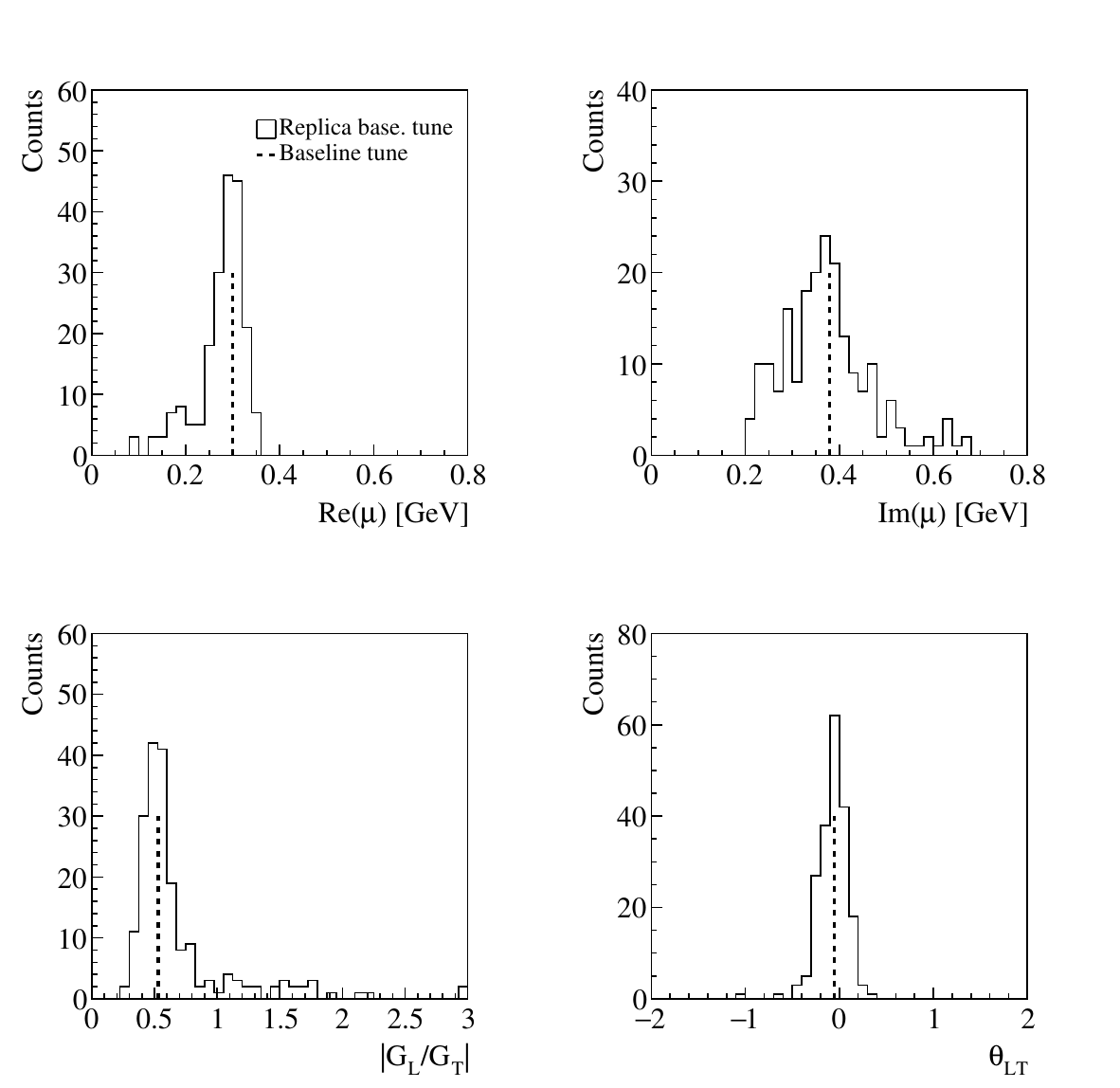}
\caption{Distributions of the parameters $\Re(\mu)$, $\Im(\mu)$, $|\GL/\GT|$ and $\thetaLT$ obtained with the replica method withe baseline tune. The dotted vertical line shows the corresponding tune value as given by $\pVecTune$ in Tab. ~\ref{tab:parameters}. \label{fig:param-distributions}}
\end{figure}

\paragraph{Results from the replica method.}
The distributions of $\Re(\mu)$ (top left), $\Im(\mu)$ (top right), $|\GL/\GT|$ (bottom left) and $\thetaLT$ (bottom right) as obtained from the replica method using only the $e^+e^-$ data are shown in Fig.~\ref{fig:param-distributions}. Also shown for each distribution is the value of the corresponding tuned parameter as given in Tab.~\ref{tab:parameters} (dotted line). The average values of $\Im(\mu)$ and $\thetaLT$ are the same as in Tab.~\ref{tab:parameters}. The average values $\Re(\mu)=0.27\,\GeV/c^2$ and $|\GL/\GT|=0.69$ are slightly shifted with respect to Tab.~\ref{tab:parameters}, due to the slightly skewed distributions. In particular, the distribution of $|\GL/\GT|$ shows a tail for $|\GL/\GT|>1$, meaning that some of the replica are consistent with the production of VMs with longitudinal polarization. These replica also lead to $\Re(\mu)\lesssim 0.2\,\GeV/c^2$ and are responsible for the slightly skewed distribution of $\Re(\mu)$ in Fig.~\ref{fig:param-distributions}.

The uncertainties associated to the tuned parameters obtained from the standard deviations of the corresponding distributions in Fig.~\ref{fig:param-distributions} are $\sigma_{\Re(\mu)}\simeq 0.05\,\GeV/c^2$, $\sigma_{\Im(\mu)}\simeq 0.09\,\GeV/c^2$, $\sigma_{|\GL/\GT|}\simeq 0.43$ and $\sigma_{\thetaLT}\simeq 0.16$. 

\begin{figure}[tbh]
\centering
\qquad
\includegraphics[width=.90\textwidth]{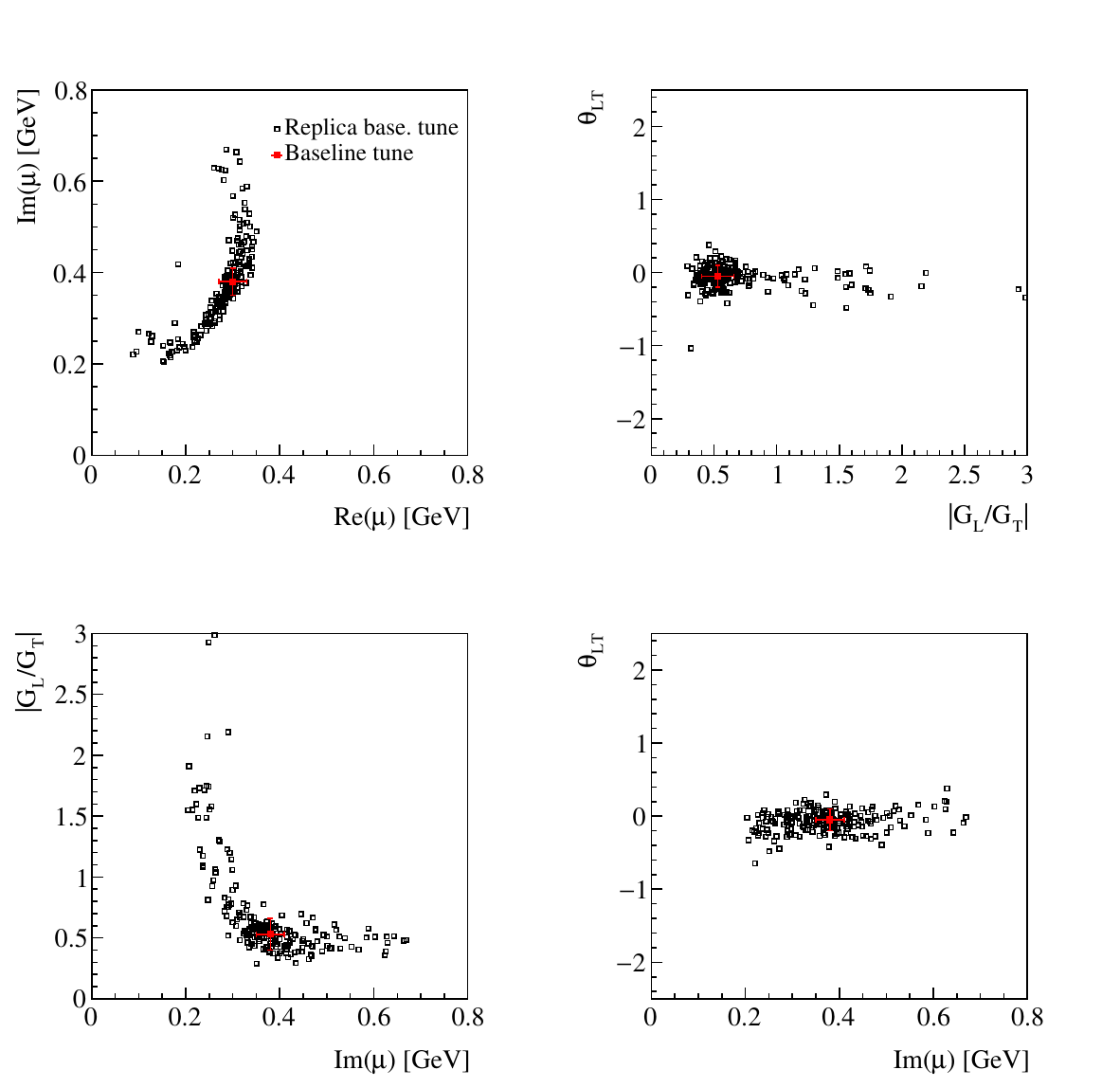}
\caption{Scatter plots between $\Im(\mu)$ and $\Re(\mu)$ (top left panel), $\thetaLT$ and $|\GL/\GT|$ (top right panel), $|\GL/\GT|$ and $\Im(\mu)$ (bottom left), and $\thetaLT$ and $\Im(\mu)$ (bottom right plot). The open points show the parameter values obtained for every replica whereas the full points show the corresponding values of the baseline tune in Tab.~\ref{tab:parameters} with the associated uncertainties. \label{fig:param-scatter}}
\end{figure}

\begin{figure}[htb]
\centering
\includegraphics[width=.6\textwidth]{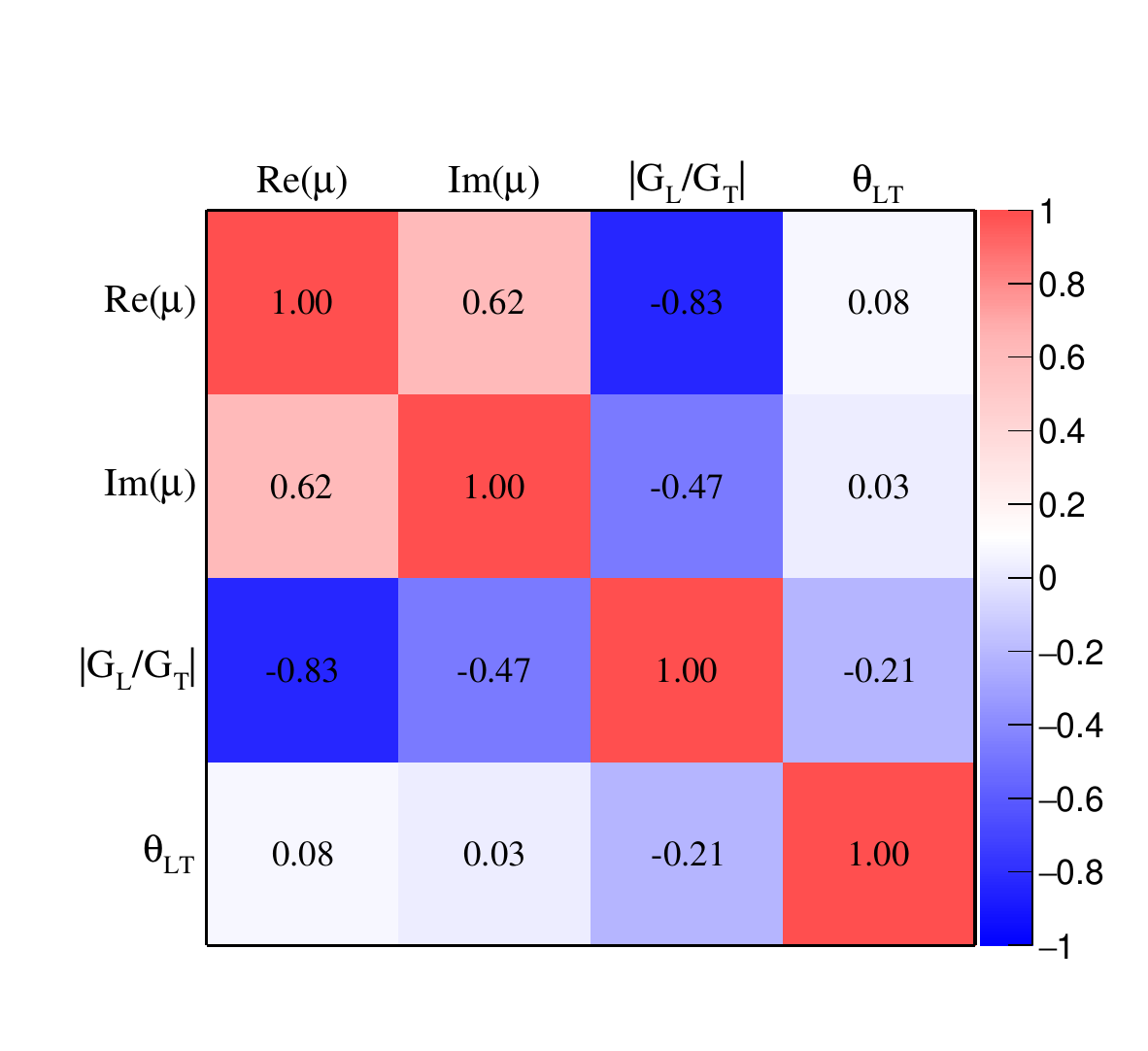}
\caption{The correlation matrix associated to the tuned parameters of the string+${}^3P_0$ model as obtained with the replica method.} \label{fig:correlations}
\end{figure}

The correlations between the tuned parameters can be evaluated from the pair-wise scatter plots. Examples of scatter plots between pairs of parameters are given in Fig.~\ref{fig:param-scatter}. In each panel, the open points represent parameter values obtained from the replica method whereas the closed points show the corresponding values of the tune in Tab.~\ref{tab:parameters}. As can be seen from the top and the bottom left panels, the parameter $\Im(\mu)$ is correlated with $\Re(\mu)$ and with $|\GL/\GT|$, respectively. The correlations between the VM polarization parameters $|\GL/\GT|$ and $\thetaLT$ (top right panel) as well as between $\Im(\mu)$ and $\thetaLT$ are instead negligible. The correlation matrix resulting from the replica method is represented in Fig.~\ref{fig:correlations}. We find that $|\GL/\GT|$ and $\thetaLT$ are weakly correlated, unlike $\Re(\mu)$ and $\Im(\mu)$. Also, a strong anti-correlation between $\Re(\mu)$ and $|\GL/\GT|$ is found.

The observed correlations among the parameters of the string+${}^3P_0$ model are expected, and they reflect the fact that only transverse spin effects (the Collins asymmetries) have been considered in this tuning. The Collins asymmetries for the final state hadrons originate indeed by the spin-$\kt$ correlation induced by the ${}^3P_0$ mechanism. In particular, according to Eq.~(\ref{eq:wh}), the strength of the Collins effect is governed by the amplitude
\begin{equation}
\hat{a}_{h}(\rm{k}'_{\rm T})=c_{\it h}\,\frac{2\Im(\mu)\,\rm{k}'_{\rm T}}{|\mu|^2+\kptkpt}.
\end{equation}
For the hadron $h$ produced in the splitting $q\rightarrow h+q'$ of the fragmenting quark $q$ (the first-rank hadron) it is $\pt=-\kpt$. The amplitude $\hat{a}_h(p_{\rm T})$ is thus the Collins analyzing power for the first-rank hadron. It correlates the parameters $\Re(\mu)$, $\Im(\mu)$ and, for VMs, also $|\GL/\GT|$ via the combination $\fL=|\GL/\GT|/(2+|\GL/\GT|^2)$. Furthermore, the parameters $|\GL/\GT|$ and $\thetaLT$, which describe the polarization states of the produced VMs, contribute to the Collins effect of the final state hadrons via the strong decays of the VMs, as studied in detail in Ref.~\cite{Kerbizi:2021M20}.

The Collins asymmetries of the final-state hadrons are therefore the result of the combined contributions of the Collins effect stemming directly from string fragmentation and the feed-down from the VMs decays. The correlation matrix in Fig.~\ref{fig:correlations} suggests that the $e^+e^-$ Collins asymmetries alone are not enough to disentangle the two sources of the Collins effect. We have checked that this conclusion is true also by studying the correlations between the parameters of the string+${}^3P_0$ model around the local minimum $\pVecB$ and the minimum $\pVecC$ obtained by the extended tune to $e^+e^-$ and SIDIS data. To reduce the correlation between the parameters of the string+${}^3P_0$ model, further distinct datasets will need to be included in the tuning of \StringSpinner. Examples are the beam-spin asymmetries in SIDIS~\cite{Hayward:2021psm}, which are sensitive to longitudinal spin effects and hence to the combination $\Im(\mu^2)=2\,\Re(\mu)\,\Im(\mu)$, and the alignment parameters of VMs~\cite{DELPHI:1997ruo,OPAL:1997vmw,OPAL:1999hxs}, which are sensitive to the VM polarization parameters $|\GL/\GT|$ and $\thetaLT$.

\begin{figure}[htb]
\centering
\includegraphics[width=0.9\textwidth]{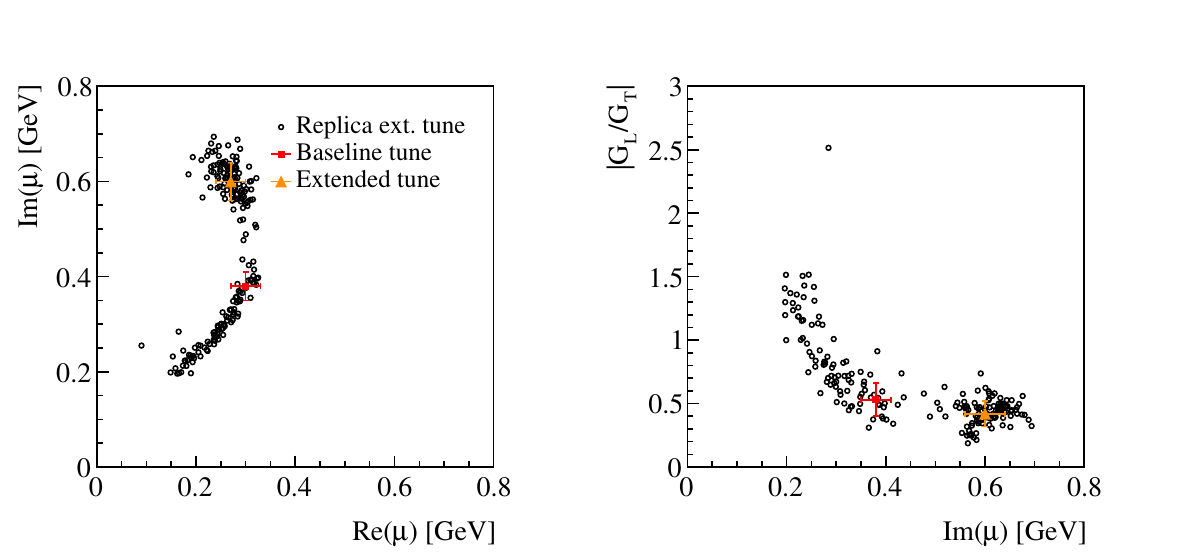}
\caption{Scatter plots between $\Im(\mu)$ and $\Re(\mu)$ (right panel) and between $|\GL/\GT|$ and $\Im(\mu)$ (left panel). The open points show the parameter values obtained applying the replica method to the extended tune. Also shown are the parameters obtained from the baseline tune (full squares) and the extended tune (full triangles), taken from Tab.~\ref{tab:parameters}.} \label{fig:param-scatter-global}
\end{figure}

We have applied the replica method also to the case of the extended tune. Fig.~\ref{fig:param-scatter-global} shows representative scatter-plots between the parameters $\Im(\mu)$ and $\Re(\mu)$ (left panel) and between $|\GL/\GT|$ and $\Im(\mu)$ (right panel), the open points representing the replica fits. As can be seen, the replica method applied to the extended tune leads to distributions of the parameters that are similar to those obtained with only $e^+e^-$ data in Fig.~\ref{fig:param-scatter} but separated in two islands. One island surrounds $\pVecC$ (full triangles), namely the global minimum obtained by the extended tune in Tab.~\ref{tab:parameters}. The other island is concentrated around the value of the tuned parameters obtained with the baseline tune (full squares). We find that, by removing the Collins asymmetries measured by HERMES as a function of $x$ and $z$ for $\pi^+$ from the global tune, the two distinct islands in Fig.~\ref{fig:param-scatter-global} collapse in the connected parameter regions in Fig.~\ref{fig:param-scatter}. A possible explanation for this result could be the fact that only $x$-dependent parameterizations of the transversity PDFs are currently employed in \StringSpinner [see Eq.~(\ref{eq:SqT})].

\section{Comparison of the \StringSpinner results with data}\label{sec:comparison-data}
In the following sections, we use the baseline tune reported in Tab.~\ref{tab:parameters} to study the \StringSpinner description of the transverse spin effects measured in $e^+e^-$ and SIDIS. The comparisons between simulated and measured Collins and Artru-Collins asymmetries in $e^+e^-$ are presented in Secs.~\ref{sec:comparison collins e+e-} and \ref{sec:comparison artru-collins}, respectively, while the comparisons with the Collins and the dihadron asymmetries in SIDIS are discussed in Sec.~\ref{sec:comparison SIDIS}.

\subsection{Collins asymmetries in $e^+e^-$}\label{sec:comparison collins e+e-}
\begin{figure}[htbp]
\centering
\includegraphics[width=.47\textwidth]{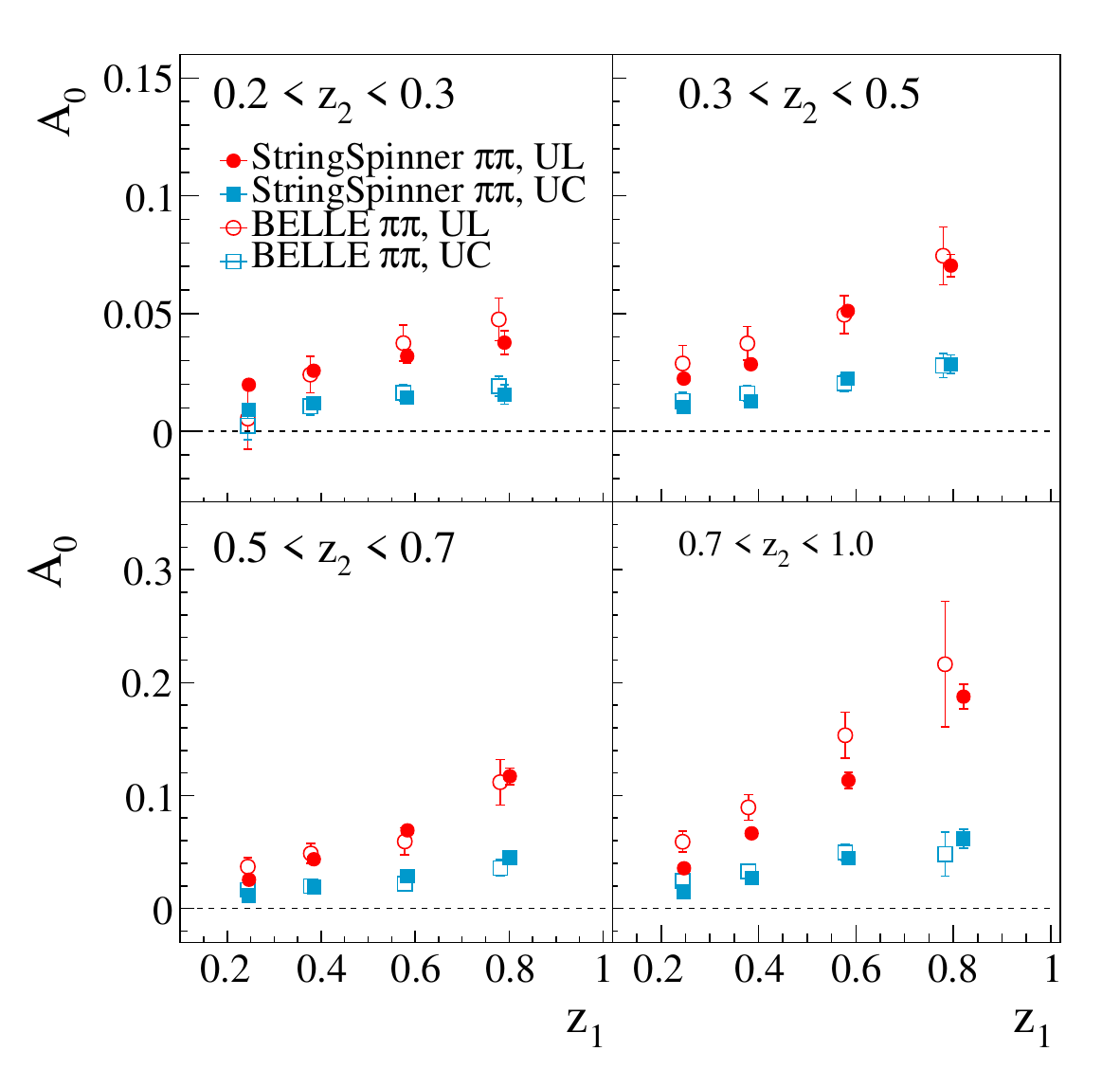}
\qquad
\includegraphics[width=.47\textwidth]{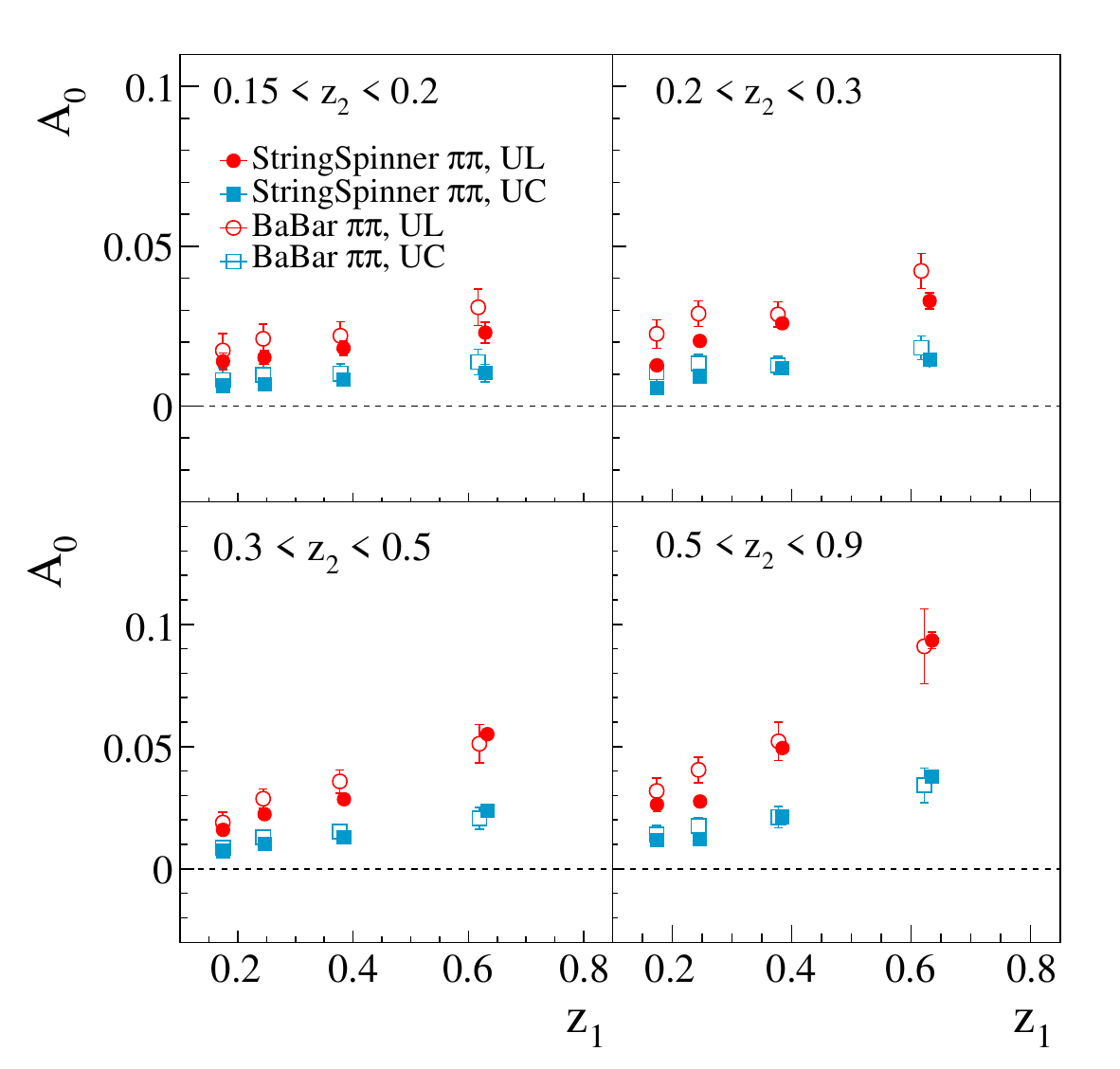}
\caption{Comparison between the simulated Collins asymmetries $\Azero$ (full points) obtained with the tuned parameters and the asymmetries measured by the BELLE~\cite{Belle:2008fdv} (left panel) and BABAR~\cite{BaBar:2015mcn} (right panel) experiments for charged pions as a function of the fractional energy. \label{fig:belle-2008}}
\end{figure}

In Fig.~\ref{fig:belle-2008} we compare the \StringSpinner results (open points) with the Collins asymmetries $\Azero$ measured by BELLE~\cite{Belle:2008fdv} (left panel) and BABAR~\cite{BaBar:2015mcn} (right panel) for back-to-back pion pairs as a function of the fractional energy. As can be seen, the size and the trends of both types of Collins asymmetries are reproduced by the simulations. An exception is the $\AzeroUL$ asymmetry in the last $z_2$ interval for the BELLE data, which in simulations is somewhat lower than in the data. The reduced $\chi^2$ values for the BELLE and BABAR data can be obtained from Tab.~\ref{tab:data} and are $0.98$ and $1.11$, respectively.

\begin{figure}[htbp]
\centering
\includegraphics[width=.47\textwidth]{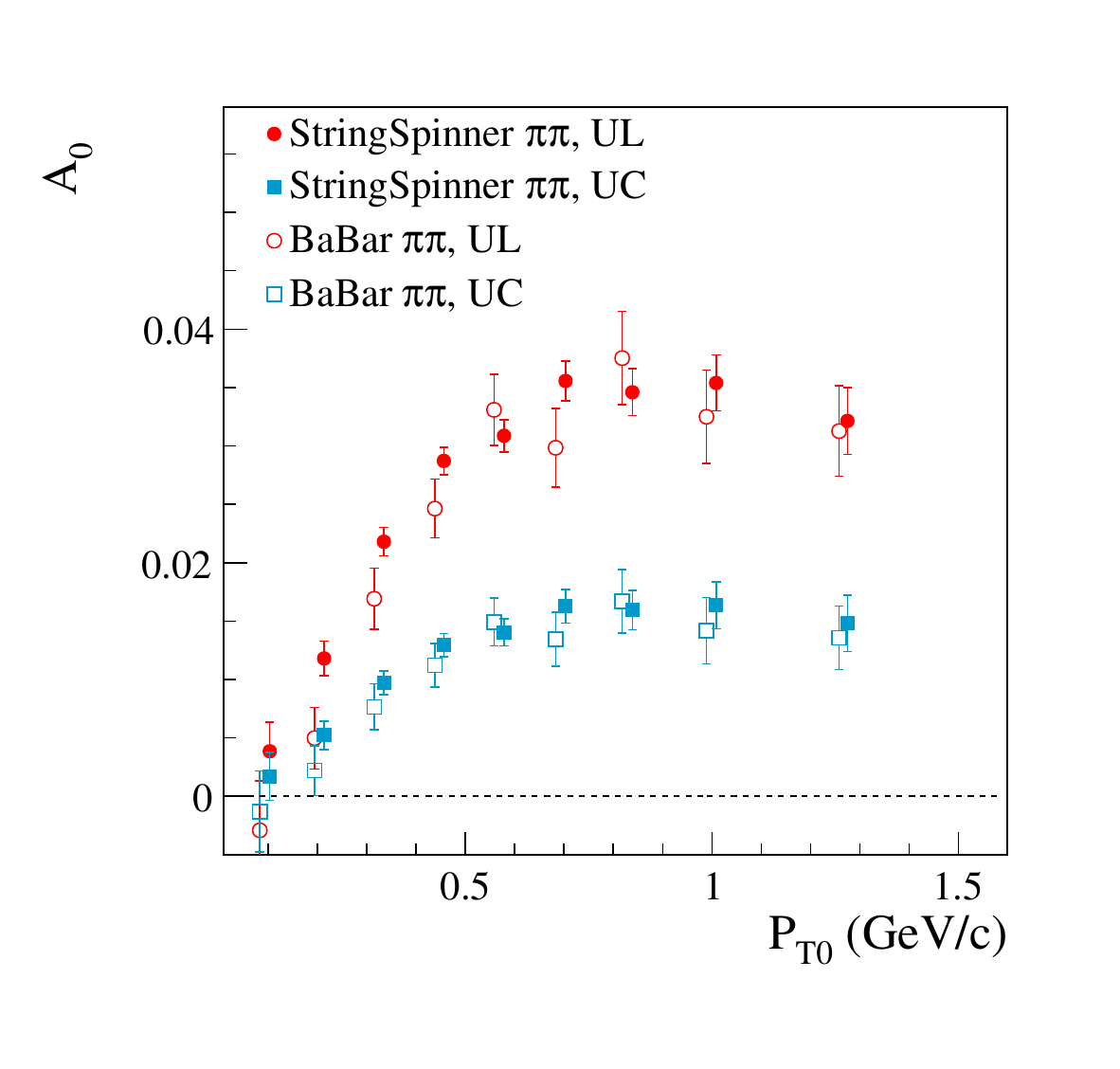}
\qquad
\caption{Comparison between the simulated Collins asymmetries (full points) $\Azero$ obtained with the tuned parameters and the asymmetries measured by the BABAR experiment ~\cite{BaBar:2013jdt} (open points) for back-to-back pions as a function of $\PTzero$. \label{fig:babar-2014}}
\end{figure}

In Fig.~\ref{fig:babar-2014} we compare the simulations results with the $\Azero$ asymmetry measured by BABAR~\cite{BaBar:2013jdt} for pions as a function of the transverse momentum $\PTzero$. Like the data, \StringSpinner obtains a rising asymmetry with transverse momentum followed by a plateau for $\PTzero\gtrsim\,0.7\,(\GeV/c)$. The quality of the fit is rather good, as can be seen from the corresponding reduced $\chi^2$ value of $1.17$ in Tab.~\ref{tab:data}. 

\begin{figure}[htbp]
\centering
\includegraphics[width=.47\textwidth]{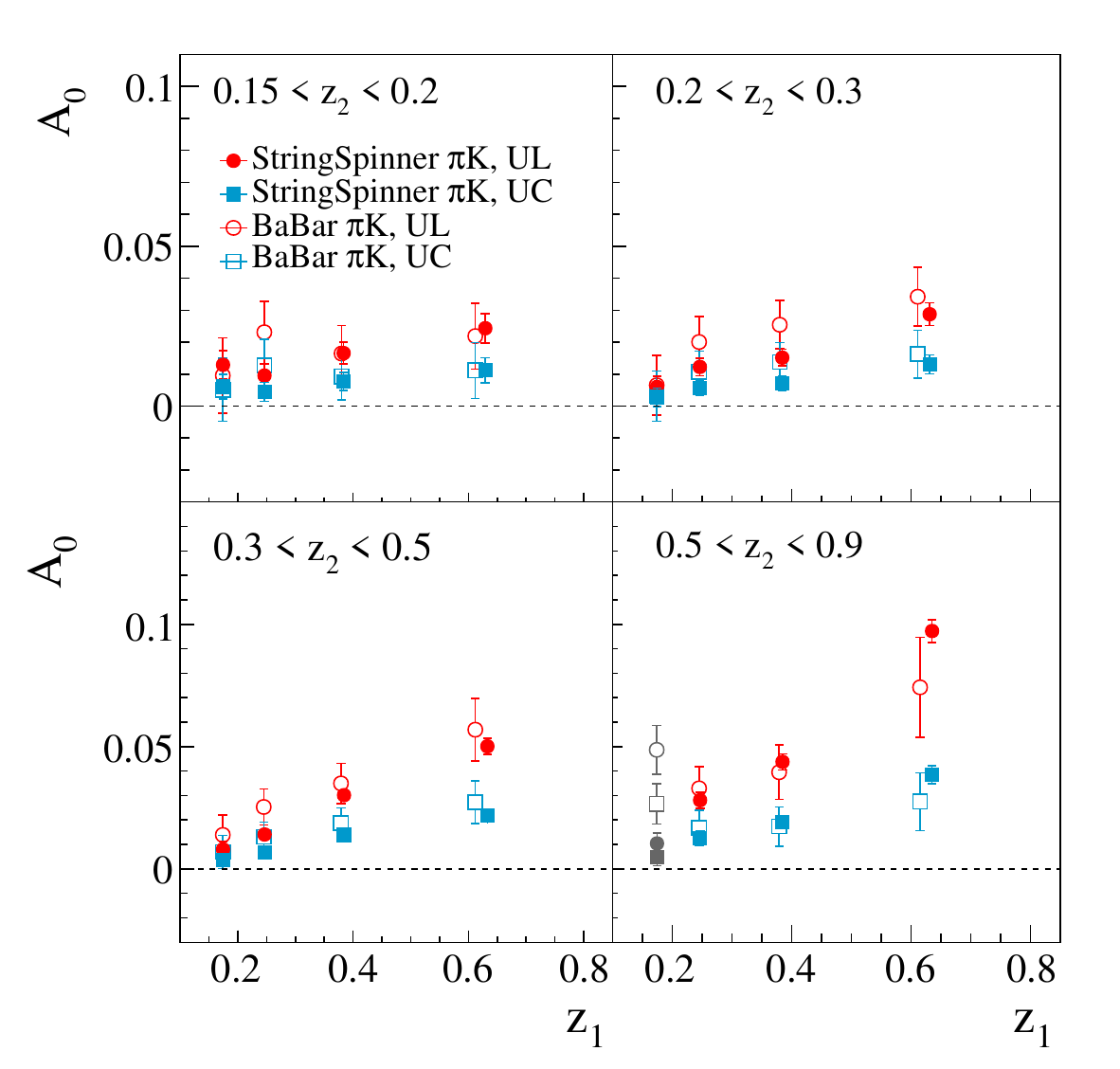}
\qquad
\includegraphics[width=.47\textwidth]{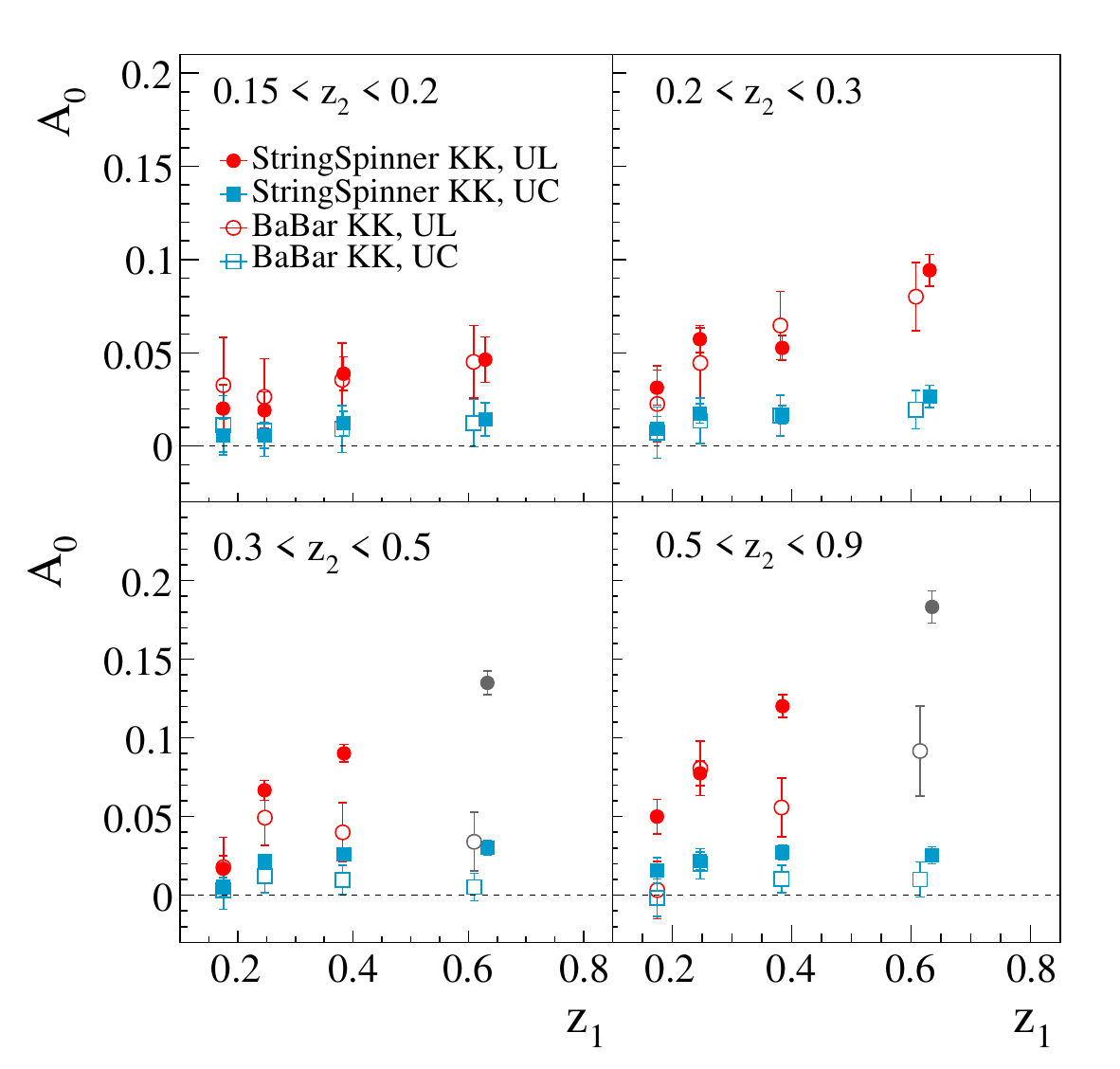}
\caption{Comparison between the simulated Collins asymmetries (full points) $\Azero$ obtained with the tuned parameters and the asymmetries measured by the BABAR experiment ~\cite{BaBar:2015mcn} (open points) for back-to-back pions and kaons (left panel) and kaons (right panel) as a function of the fractional energy. The points shown in gray have been excluded from the tuning. \label{fig:babar-2015-A0-pik-kk}}
\end{figure}

The simulations are also consistent with measurements of the Collins asymmetries in $e^+e^-$ for mixed pairs of pions and kaons as well as for kaons, as shown in Fig.~\ref{fig:babar-2015-A0-pik-kk}. The left (right) plot shows the comparison between the \StringSpinner results for the $\Azero$ asymmetry for $\pi K$ ($KK$) as a function of the fractional energy of the hadrons. An exception is the $\Azero$ asymmetry for kaons for $z_{1,2}\gtrsim 0.4$, which in simulations is somewhat larger than in the data.
Note that the gray points in Fig.~\ref{fig:babar-2015-A0-pik-kk} have not been considered in the evaluation of the $\chi^2$ in Eq.~(\ref{eq:X2}). These points can not be reproduced by the current model and contribute only to the increase of the total $\chi^2$ in Tab.~\ref{tab:data}. Looking at Tab.~\ref{tab:data}, the reduced $\chi^2$ values for the $\Azero$ asymmetries for $\pi K$ and KK pairs are $0.51$ and $1.35$, respectively.

We have also compared the simulation results with the Collins asymmetries $\AOneTwo$ measured by BELLE and BABAR, using the \StringSpinner package with the baseline tune in Tab.~\ref{tab:parameters}. These comparison plots are found in Appendix~\ref{app:e+e-}.

\subsection{Artru--Collins asymmetries}\label{sec:comparison artru-collins}
Using the baseline tuning in Tab.~\ref{tab:parameters}, we have evaluated the prediction of \StringSpinner for the Artru--Collins asymmetries following the analysis procedure of the BELLE experiment~\cite{Belle:2011cur}. We calculate the distributions of the azimuthal angle $\phiROneTwo$ for back-to-back $\pi^+\pi^-$ pairs in the \CMS{} of the $e^+e^-$ annihilation event as a function of $\MhhOne$ and in bins of $\MhhTwo$, or as a function of $z_1$ and in bins of $z_2$. In each kinematic bin, the Artru--Collins asymmetry $\Ahhee$ is extracted by a fit to the $\phiROneTwo$ distribution using Eq.~(\ref{eq:N2hee}). Note that the angular factor $\langle\sin^2\theta\rangle/\langle 1+\cos^2\theta\rangle$ is not included in our definition of the asymmetry. Moreover, we consider only the contribution of $u$, $d$ and $s$ quarks by dividing the $\Ahhee$ asymmetries released by BELLE by the factor $(1-f_c)$, where $f_c$ is the fraction of events initiated by $c$ quarks in the considered kinematic bins released by the experiment~\cite{Belle:2011cur}. In agreement with the BELLE analysis we have considered a vanishing Artru--Collins asymmetry for $\pi^+\pi^-$ pairs produced in $c$-initiated annihilation events.

\begin{figure}[htbp]
\centering
\includegraphics[width=.80\textwidth]{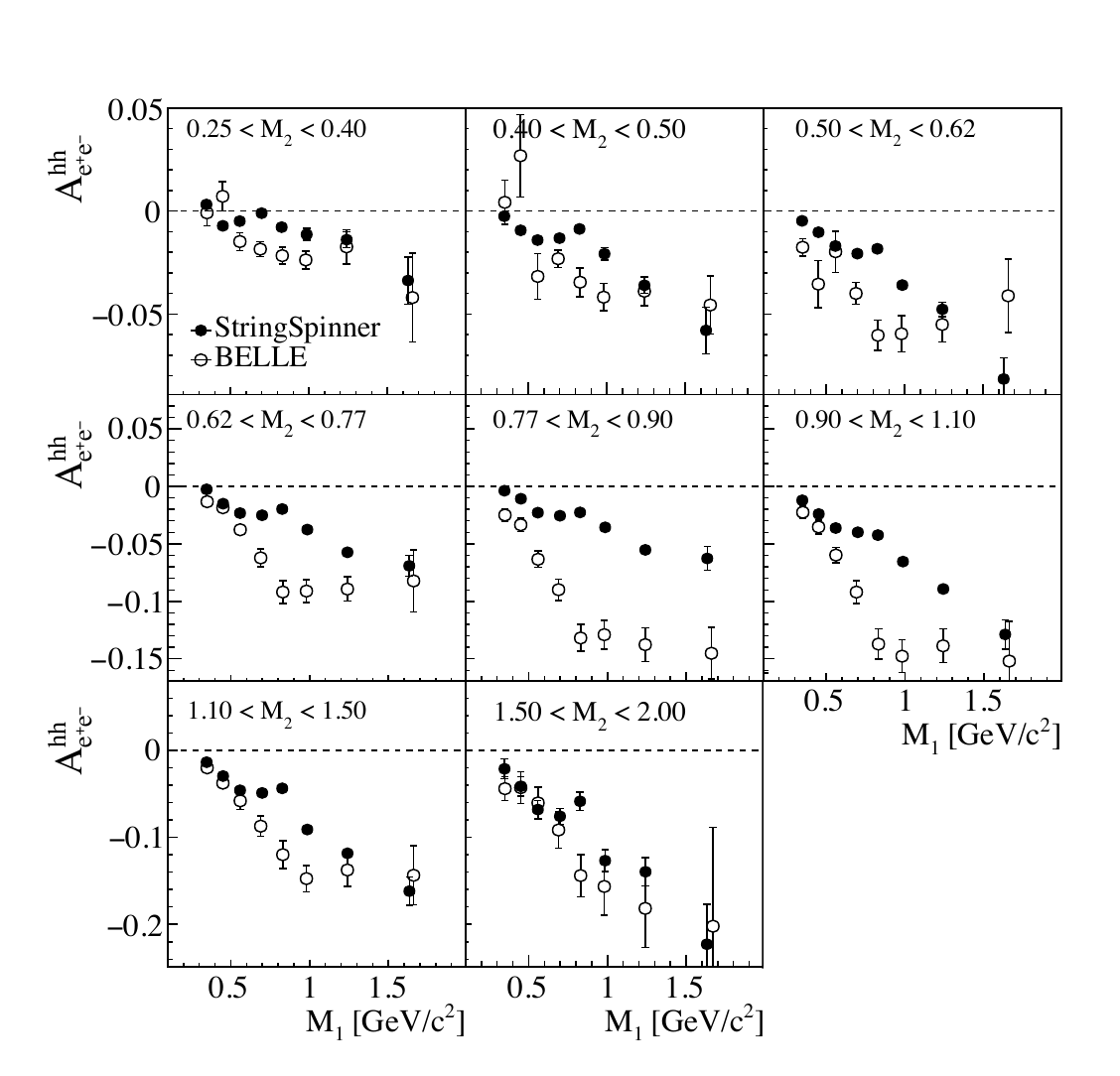}
\qquad
\caption{Comparison between the Artru--Collins asymmetries predicted by \StringSpinner (full points) and measured by BELLE~\cite{Belle:2011cur} for back-to-back $\pi^+\pi^-$ pairs as a function of the invariant masses of the pairs. \label{fig:belle-2011-Ahhee-M}}
\end{figure}

The Artru--Collins asymmetry predicted by \StringSpinner as a function of $\MhhOne$ and in bins of $\MhhTwo$ is compared to the BELLE data in Fig.~\ref{fig:belle-2011-Ahhee-M}. The generator describes the sign and the magnitude of the asymmetry for $\MhhOne< 0.62\,\GeV/c^2$ and $\MhhOne>1.10\,\GeV/c^2$, namely below and above the $\rho^0$ invariant-mass region, except for the interval $0.77\,\GeV/c^2<\MhhTwo<0.90\,\GeV/c^2$, where it is lower than the data. When the invariant masses of both pairs are in the vicinity of the $\rho^0$-mass region (see the middle row in Fig.~\ref{fig:belle-2011-Ahhee-M}), an enhancement of the asymmetry is seen in the data, but not in the simulations. A possible interpretation for this striking feature could be the interference between two competing channels for the production of $\pi^+\pi^-$ pairs: the coherent production of the pair by the decay $\rho^0\rightarrow \pi^+\pi^-$ and the incoherent production of the pair directly in string fragmentation by two successive string breakings. The interference between these two fragmentation channels was proposed as a possible mechanism for a non-vanishing IFF $H_1^{\sphericalangle}$ in Ref.~\cite{Jaffe:1997hf}, and it was explored in the context of the modeling of dihadron FFs in Ref.~\cite{Bacchetta:2006un}.

In the current string+${}^3P_0$ model, the dihadron-production asymmetry, and hence the $H_1^{\sphericalangle}$ function, is driven solely by the ${}^3P_0$ mechanism. The interference between competing string-fragmentation channels is not included in the model. The difference between the \StringSpinner prediction for the Artru--Collins asymmetry and the data points in Fig.~\ref{fig:belle-2011-Ahhee-M} for both $\MhhOne$ and $\MhhTwo$ close to the $\rho^0$ invariant-mass region can be considered as an indication of the size of the interference effects that are not included in the current string+${}^3P_0$ model. The difference depends on the particular kinematic interval and it can be as large as a factor of four in the interval $0.77\,\GeV/c^2<\MhhTwo<0.90\,\GeV/c^2$. 

\begin{figure}[htb]
\centering
\includegraphics[width=.80\textwidth]{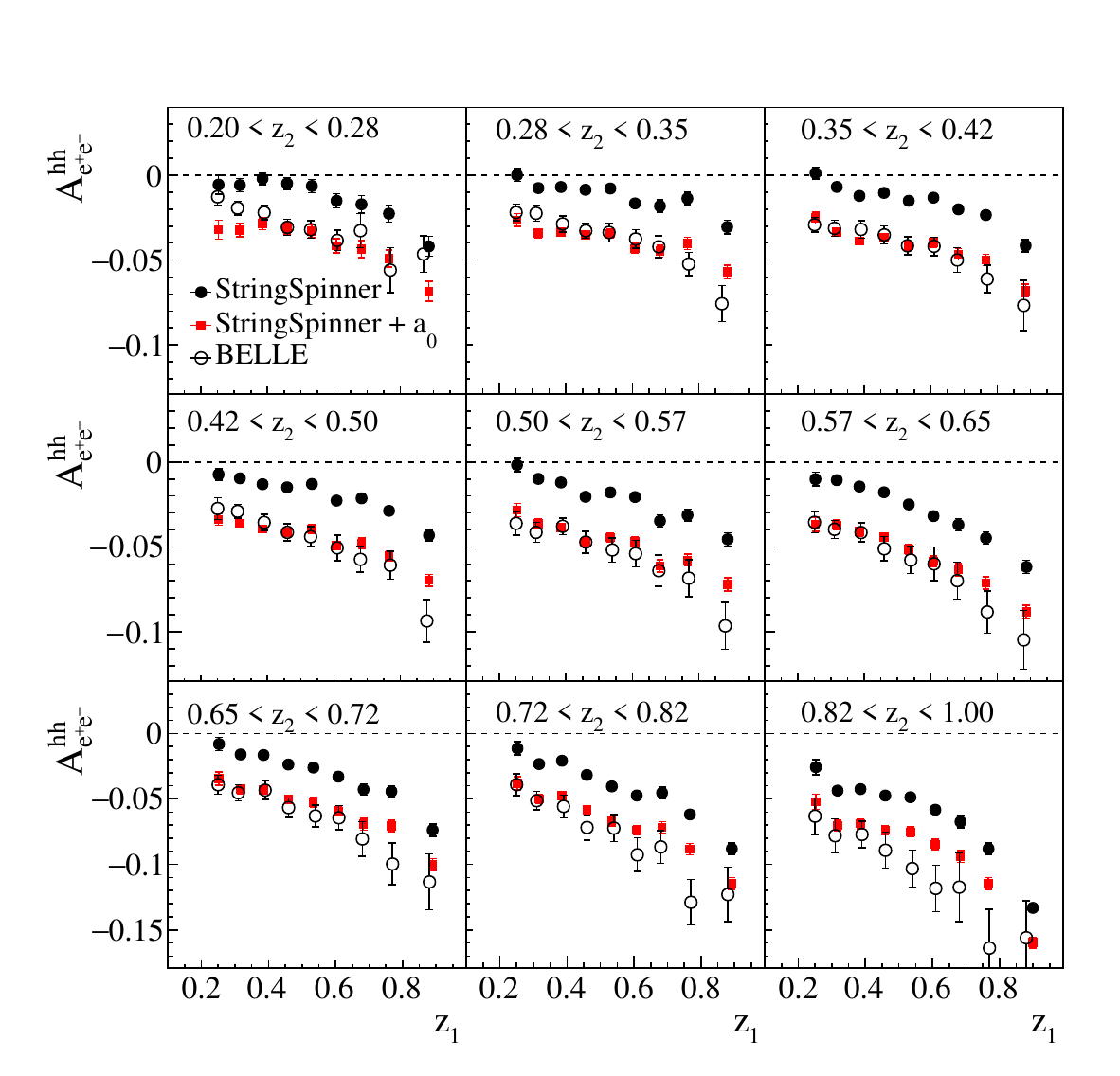}
\qquad
\caption{Comparison between the Artru--Collins asymmetries predicted by \StringSpinner without (full circles) and with the offset $a_0$ (squares), and the asymmetries measured by BELLE~\cite{Belle:2011cur} (open circles) for back-to-back $\pi^+\pi^-$ pairs as a function of the fractional energies of the pairs.  \label{fig:belle-2011-Ahhee-z}}
\end{figure}

It is also interesting to study the Artru--Collins asymmetry as a function of the fractional energy. The comparison between the simulated Artru--Collins asymmetries (closed circles) and the corresponding asymmetries measured by BELLE (open circles) is shown in Fig.~\ref{fig:belle-2011-Ahhee-z} as a function of $z_1$ and in bins of $z_2$. The \StringSpinner results show a rising trend (in absolute value) as a function of fractional energy like the data. The simulated asymmetries are however systematically lower than the data in all $z_1$ and $z_2$ intervals. This comes from the differences as a function of invariant mass seen in Fig.~\ref{fig:belle-2011-Ahhee-M} in the $\rho^0$ mass region.

The model of dihadron FFs developed in Ref.~\cite{Bacchetta:2006un} predicts a nearly constant dihadron asymmetry as a function of $z$, generated by the interference between the amplitude for the incoherent production of $\pi^+\pi^-$ pairs and the amplitude for the production of the pairs from the $\rho^0$-meson decays. To a first approximation, we can assume that the interference effects in the string+${}^3P_0$ model would also lead to a nearly constant contribution $a_0$ to the Artru--Collins asymmetry in Fig.~\ref{fig:belle-2011-Ahhee-z}. Using the simulated and the measured asymmetries in Fig.~\ref{fig:belle-2011-Ahhee-z}, a chi-square minimization procedure gives $a_0=(-2.65\pm 0.07)\,\%$ with $\chi^2\simeq 107$ and $80$ degrees of freedom. The simulated asymmetries, after applying the offset $a_0$, are shown by the squares in Fig.~\ref{fig:belle-2011-Ahhee-z}. It is tempting to interpret $a_0$ as the contribution of interference effects to the Artru--Collins asymmetries, when evaluated as a function of the fractional energy. The expression of the Artru--Collins asymmetry in Eq.~(\ref{eq:Ahhee}) leads to the rough estimate $|\Delta H_{1}^{\sphericalangle}|/D_1\simeq \sqrt{|a_0|} \simeq 0.16$ for the ratio between the contribution of interference effects $|\Delta H_1^{\sphericalangle}|$ to the FF $H_{1}^{\sphericalangle}$ and the unpolarized dihadron FF $D_1$. The introduction of interference effects in the string+${}^3P_0$ model will be considered for future work.

\begin{figure}[b]
\centering
\includegraphics[width=.8\textwidth]{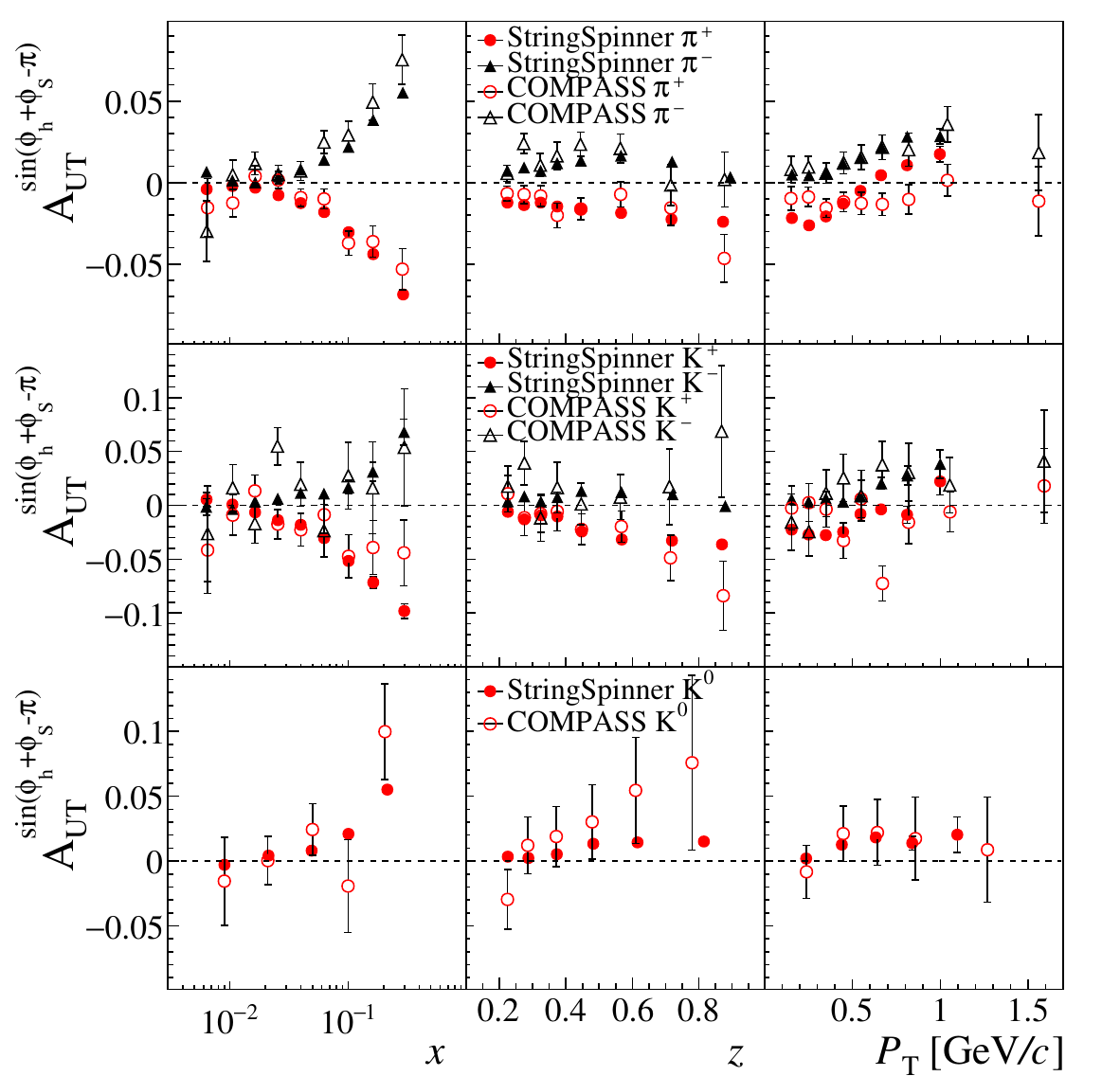}
\caption{Comparison between the simulated Collins asymmetries (full points) using the tuned \StringSpinner package and the asymmetries measured by the COMPASS experiment~\cite{COMPASS:2014bze} (open points). \label{fig:collins-sim-compass}}
\end{figure}

\begin{figure}[htbp]
\centering
\includegraphics[width=.8\textwidth]{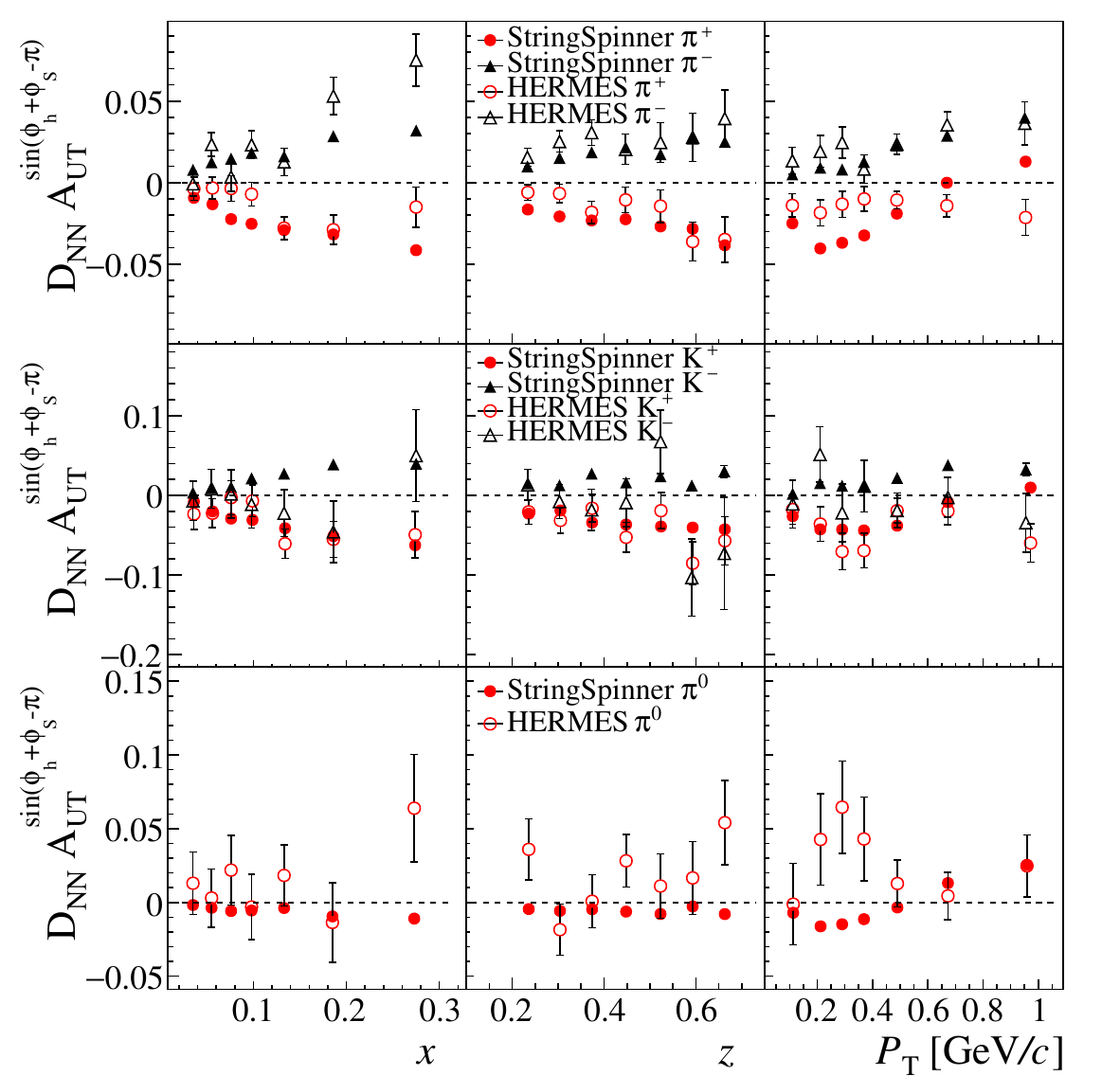}
\caption{Comparison between the simulated Collins asymmetries (full points) using the tuned \StringSpinner package and the asymmetries measured by the HERMES experiment~\cite{HERMES:2010mmo} (open points). \label{fig:collins-sim-hermes}}
\end{figure}

\subsection{Transverse spin asymmetries in SIDIS}\label{sec:comparison SIDIS}
\subsubsection{Collins asymmetries}
The Collins asymmetries obtained with \StringSpinner using the baseline tune in Tab.~\ref{tab:parameters} are shown in Figs.~\ref{fig:collins-sim-compass} and~\ref{fig:collins-sim-hermes}, together with the corresponding asymmetries measured by COMPASS~\cite{COMPASS:2014bze} and HERMES~\cite{HERMES:2010mmo}, respectively, for pions and kaons. The asymmetries are shown as a function of $\x$, the fractional energy $\z$, and the transverse momentum $\PT$ of the observed hadron. Note that the HERMES asymmetries include also the depolarization factor $\Dnn$, unlike the COMPASS asymmetries. The simulations generally reproduce the sizes and signs of the measured asymmetries within uncertainties. Interestingly, the model reproduces a Collins asymmetry for $K^+$ larger than that for $\pi^+$ at large $x$ and for $\z\gtrsim 0.4$. It is due to the lower feed down contribution in the kaon sample. \StringSpinner also produces a small and positive Collins asymmetry for $K^-$. It is consistent within uncertainties with both COMPASS and HERMES data, although in the latter case the data points are systematically negative.

In the neutral-meson sector, \StringSpinner predicts a large Collins effect for $K^0$, which seems to be indicated also by the COMPASS data despite the large uncertainties. The simulated Collins asymmetry for $\pi^0$ is instead slightly negative, whereas the HERMES data are systematically positive and with large uncertainties.

\begin{figure}[tb]
\centering
\includegraphics[width=.8\textwidth]{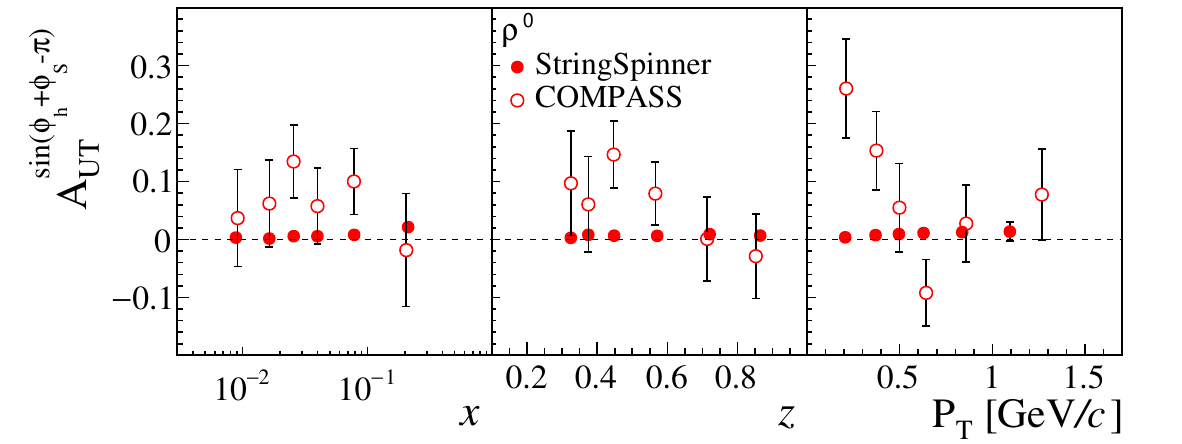} 
\qquad
\caption{Comparison between the simulated Collins asymmetries for $\rho^0$ mesons (full points) using the tuned \StringSpinner package and the asymmetries measured by the COMPASS experiment~\cite{Alexeev:2022wgr} (open points). \label{fig:compass-rho0}}
\end{figure}

In Fig.~\ref{fig:compass-rho0} is shown the comparison between the Collins asymmetry for $\rho^0$ mesons obtained with \StringSpinner and the corresponding asymmetry measured by COMPASS~\cite{Alexeev:2022wgr}, which is the only measurement available. The model produces a small and positive asymmetry, consistent with the fact that in the simulations the VMs are transversely polarized. Despite the large uncertainties, the COMPASS data also indicate a positive asymmetry for the $\rho^0$ mesons but with larger average value than the \StringSpinner result.

\subsubsection{Dihadron asymmetries}
\begin{figure}[htb]
\centering
\includegraphics[width=.8\textwidth]{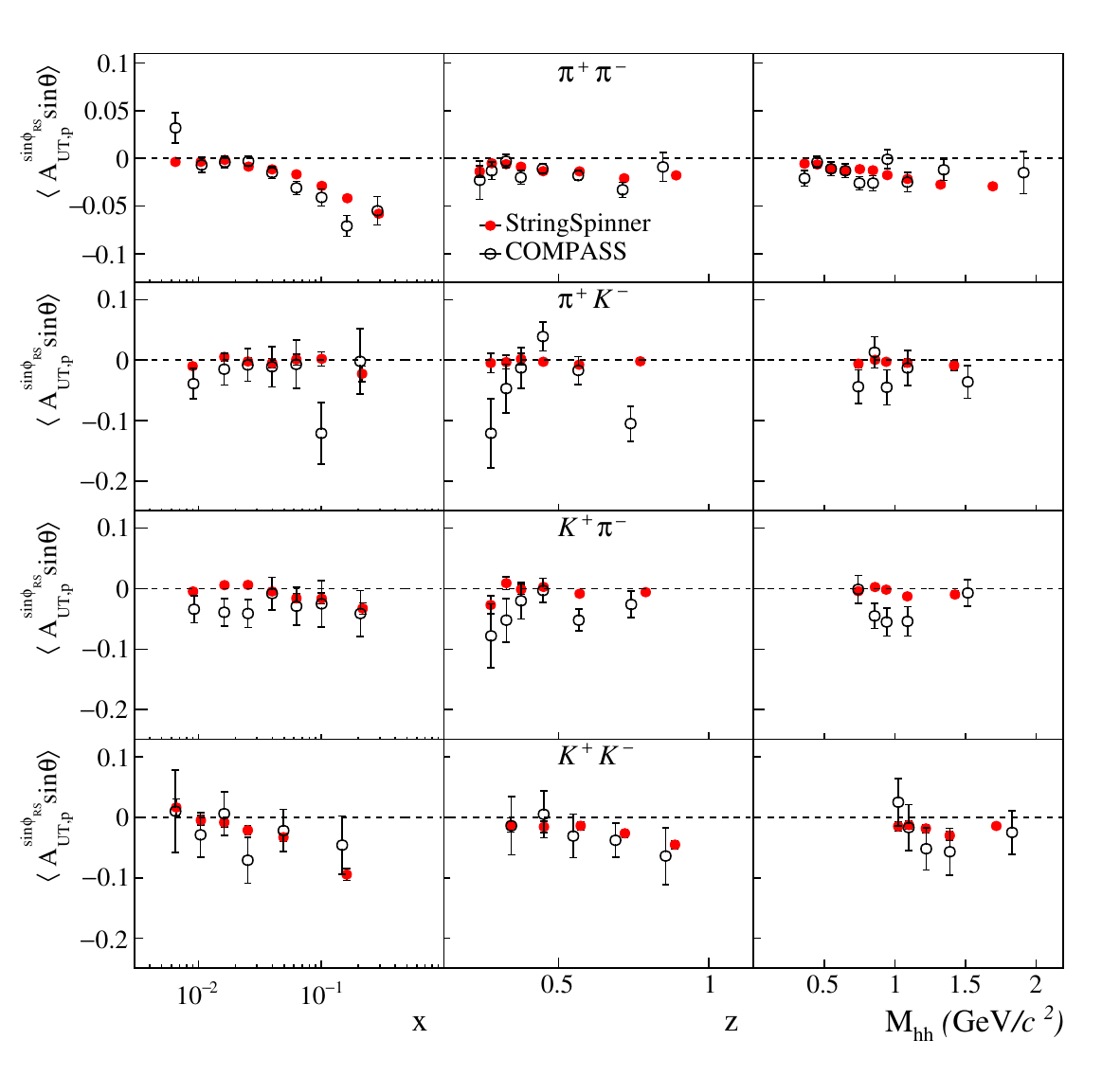}
\qquad
\caption{Comparison between the simulated dihadron asymmetries (full points) using the tuned \StringSpinner package and the asymmetries measured by the COMPASS experiment~\cite{COMPASS:2014bze} (open points).\label{fig:compass-2h-sim}}
\end{figure}

In Fig.~\ref{fig:compass-2h-sim} we compare the dihadron asymmetries for oppositely charged pion pairs, kaon pairs and mixed pairs simulated with \StringSpinner (closed points) using the baseline tune and the COMPASS results~\cite{COMPASS:2023cgk} (open points) obtained in SIDIS with a transversely polarized proton target. The asymmetries are given as functions of $\x$, the fractional energy $\z$, and the invariant mass $\Mhh$. The description of the data is satisfactory for all hadron combinations. Note, in particular, that the simulated dihadron asymmetry for $K^+K^-$ pairs is larger in absolute value than the corresponding asymmetry for $\pi^+\pi^-$ pairs, e.g. for large $\x$ and $\z$. It is due to the lower contribution of feed-down kaons to the final-state kaon sample, which dilute the dihadron asymmetry.

\begin{figure}[htb]
\centering
\includegraphics[width=.8\textwidth]{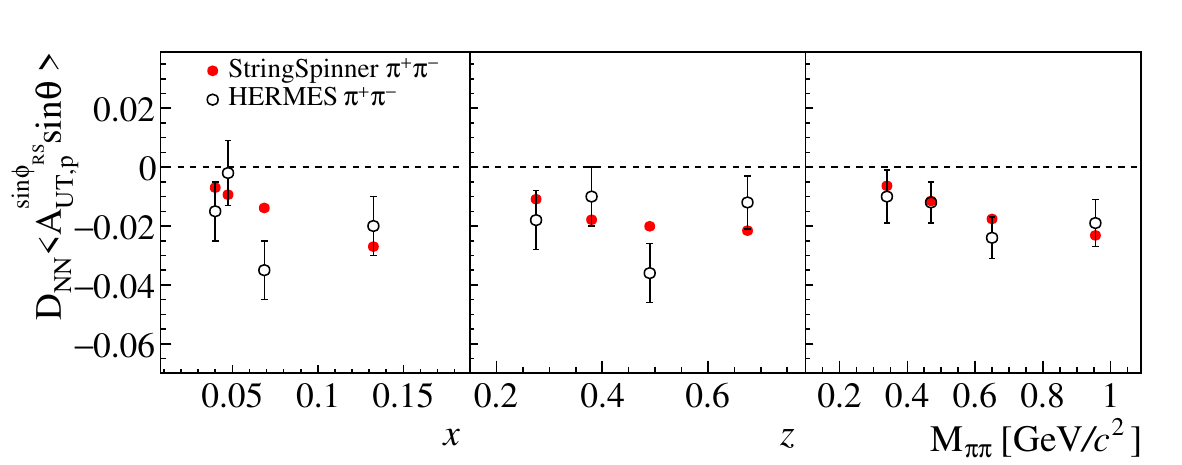}
\qquad
\caption{Comparison between the simulated dihadron asymmetries (full points) using the tuned \StringSpinner package and the asymmetries measured by the HERMES experiment~\cite{HERMES:2008mcr} (open points). \label{fig:hermes-2h-sim}}
\end{figure}

\StringSpinner also reproduces the dihadron asymmetry measured by HERMES~\cite{HERMES:2008mcr} for $\pi^+\pi^-$ pairs and shown in Fig.~\ref{fig:hermes-2h-sim} as a function of $\x$, $\z$ and $\Mhh$. As for the Collins asymmetries, also the dihadron asymmetries published by HERMES are not rescaled by the depolarization factor $\Dnn$.

\section{Conclusions}\label{sec:conclusions}
We have performed the first systematic tuning of the four free parameters of the string+${}^3P_0$ model of polarized hadronization with meson production, which is implemented in the \StringSpinner package. \StringSpinner was used together with the \Pythiav generator to evaluate the model results for transverse-spin dependent observables such as the Collins asymmetries in $e^+e^-$ and in SIDIS.

\noindent The \StringSpinner output was tuned to Collins asymmetries data using the \Professor package by exploring two options:
\begin{itemize}
    \item The baseline tuning option considers only the $\Azero$ asymmetries for pions and kaons measured in $e^+e^-$ by BELLE and BABAR. 
    \item The extended tuning option includes in addition a selection of the Collins asymmetries for pions and kaons measured in SIDIS by HERMES and COMPASS, and it represents our first attempt at a joint tuning of \StringSpinner to both $e^+e^-$ and SIDIS data.
\end{itemize}

Both tuning options lead to reasonable reduced-$\chi^2$ values, indicating consistency between the model predictions and the considered data. The measured Collins asymmetries, however, contain the combined result of the contributions from mesons directly produced in string fragmentation and in feed-down; hence, different combinations of the parameters responsible for the ${}^3P_0$ mechanism ($\Re(\mu)$ and $\Im(\mu)$) and for the spin effects for the production and decays of vector mesons ($|\GL/\GT|$ and $\thetaLT$) can lead to the same observed Collins effect. This fact is reflected in local minima found for each tuning option in the $\chi^2$-optimisation procedure, and on the correlations among the parameters as shown by the replica method. Use of the replica method has also identified tensions in the description of the Collins asymmetries in SIDIS by the current \StringSpinner package, possibly due to the fact that only $x$-dependent parametrizations of the transversity PDFs are implemented in the package.

Taking the baseline tune as our final tune, we studied the \StringSpinner description of the Collins asymmetries measured in $e^+e^-$ and in SIDIS, and of the dihadron asymmetries measured in SIDIS. With only four parameters for the spin effects, we have achieved a satisfactory reproduction of these observables for final-state pions and kaons.

Using the tuned \StringSpinner package, we have also compared, for the first time, the predicted Artru--Collins asymmetries for back-to-back, oppositely charged pion pairs in $e^+e^-$ with the corresponding BELLE data. The string+${}^3P_0$ model describes the measured Artru--Collins asymmetries as functions of the invariant masses of the pion pairs, with the exception of the region around the $\rho^0$ mass. In this region, the measured asymmetry is larger in absolute value than the simulations, indicating possible interferences between the amplitudes for fragmentation of quarks to $\pi^+\pi^-$ pairs directly produced in string fragmentation and the amplitude for the production of the pairs via the decay $\rho^0\rightarrow \pi^+\pi^-$~\cite{Jaffe:1997hf,Bacchetta:2006un}. 
This is also reflected in the simulated Artru--Collins asymmetry as a function of the fractional energy $z$, which is systematically lower than the data. Assuming the contribution of the interference effects to manifest as a constant asymmetry as a function of $z$ and using a $\chi^2$ minimization procedure we obtain the rough estimate $|\Delta H_1^{\sphericalangle}|/D_1\simeq 0.16$ for the contribution $|\Delta H_1^{\sphericalangle}|$ of interference effects to the IFF $H_1^{\sphericalangle}$. These findings motivate a deeper study of the interference effects in the string+${}^3P_0$ model, which will be considered in future work.

The tuned \StringSpinner package can be used for a more reliable interpretation of available data on spin-dependent observables in hadronization and for the planning of new studies at current and future experiments. Moreover, the tuning framework developed in this paper can be extended to perform a joint fit of both the transversity PDFs and of the string+${}^3P_0$ parameters using $e^+e^-$ and SIDIS asymmetries, in analogy with the current QCD global analyses.

\acknowledgments
The authors are grateful to the MIAPbP institute for supporting their participation to the meeting ``Event generators at colliders and beyond colliders'', which made this work possible. The work of AK is done in the context of the project “SPINFRAG: Spin-dependent string fragmentation”, funded by the European Union under Marie Skłodowska-Curie Actions (MSCA), grant agreement ID 101107452.

\appendix
\section{Further comparisons with $e^+e^-$ data}\label{app:e+e-}
The tuned \StringSpinner package can be used to study the model predictions for the $\AOneTwo$ asymmetries, and to compare them with the available data. As described in Sec.~\ref{sec: A12 theory}, the Collins asymmetry $\AOneTwo$ is measured by making use of the thrust axis of the $e^+e^-$ event as an approximation of the $q\qbar$ relative momentum in the \CMS. This introduces a smearing in the measured angles
of the final state hadrons and in the measured asymmetries. Two options have been considered for the measurement of the $\AOneTwo$ asymmetry. One option is to evaluate a dilution factor for the mismatch between the thrust axis and the $q\qbar$ axis by using a MC generator and to correct the data. This is the case for the BELLE data in Ref.~\cite{Belle:2008fdv} and the BABAR data in Ref.~\cite{BaBar:2015mcn}. The other option is to not correct for the use of the thrust axis, which is the case for the BELLE data in Ref.~\cite{Belle:2019nve}. In the following we consider the comparison of the tuned \StringSpinner results with both sets of data using the baseline tune in Tab.~\ref{tab:parameters}. Note that, like for the $\Azero$ asymmetries, the selections $T>0.8$ and $\QT<3.5\,\GeV/c$ have been applied also for the evaluation of the $\AOneTwo$ asymmetries. In the BABAR analysis the cut $\alpha_{1,2}<\pi/4$ is also applied, where $\alpha_{1,2}$ is the opening angle of hadron $h_{1,2}$ with respect to the thrust axis $\n$.

\begin{figure}[hbtp]
\centering
\includegraphics[width=.47\textwidth]{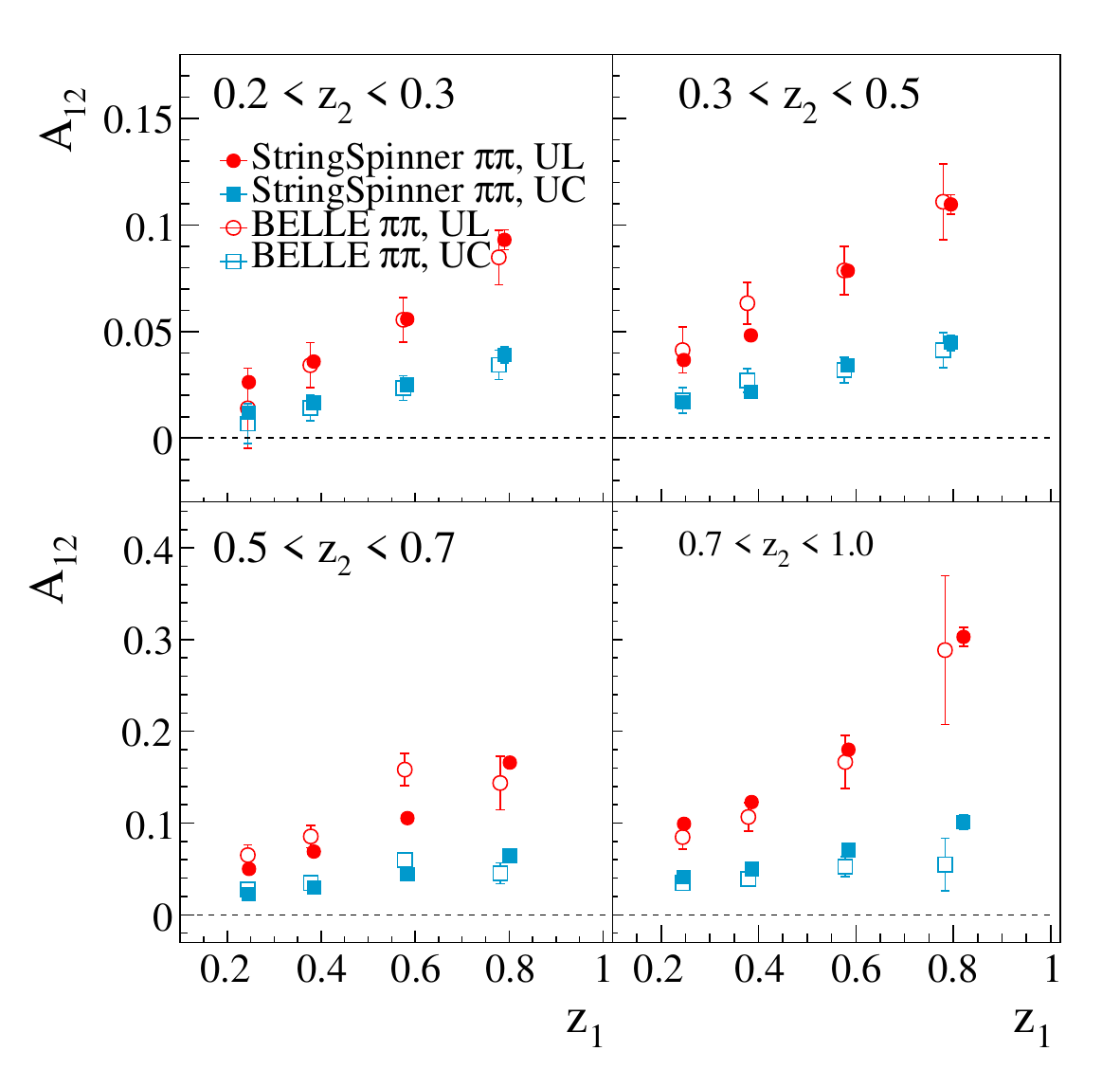}
\qquad
\includegraphics[width=.47\textwidth]{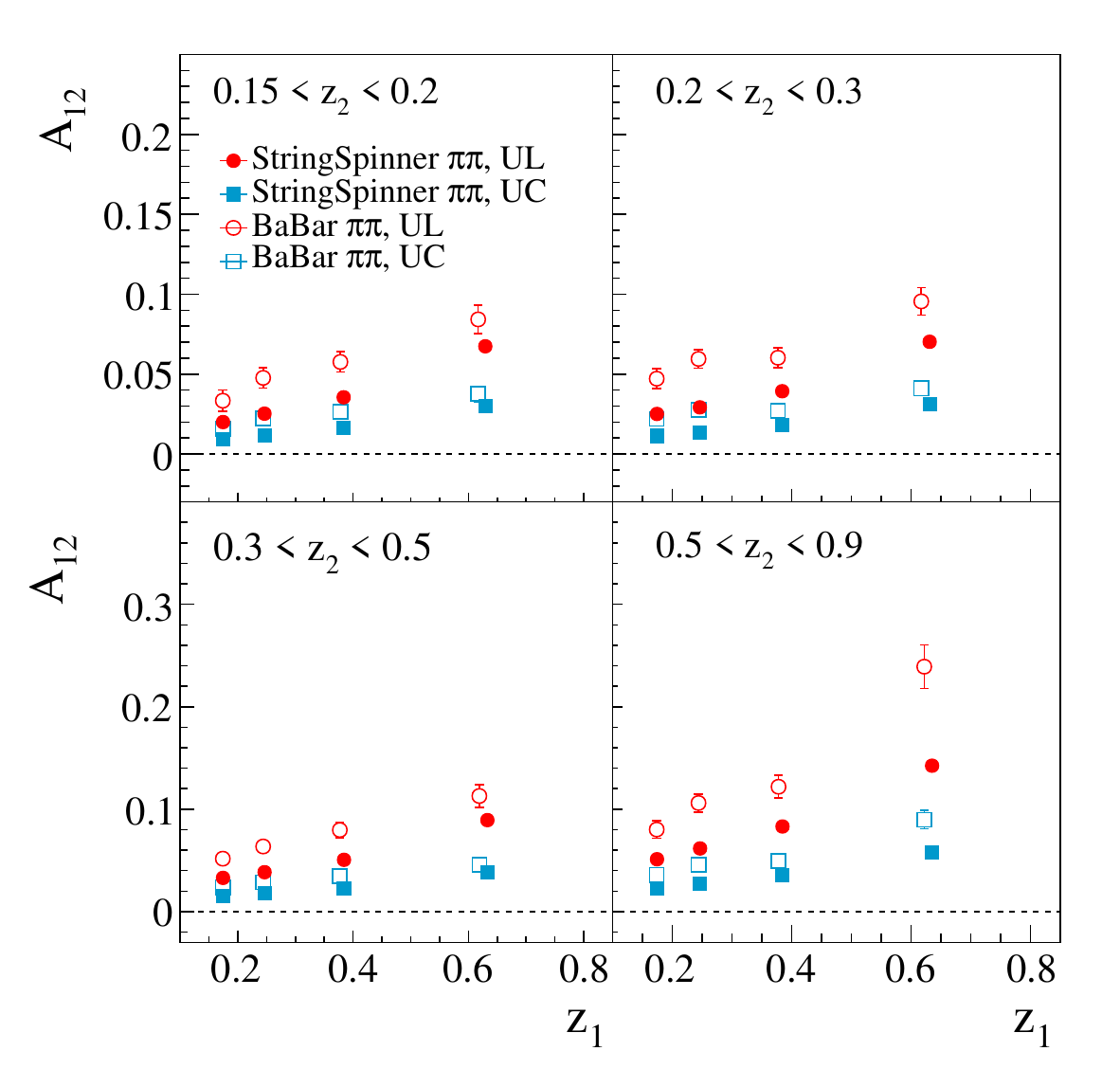}
\caption{Comparison between the simulated $\AOneTwo$ Collins asymmetries (full points) and the data (open points) for back-to-back pions as a function of the fractional energy measured by BELLE~\cite{Belle:2008fdv} (left panel) and BABAR~\cite{BaBar:2015mcn} (right panel). \label{fig:A12-belle-babar-PIPI}}
\end{figure}

\begin{figure}[hbtp]
\centering
\includegraphics[width=.47\textwidth]{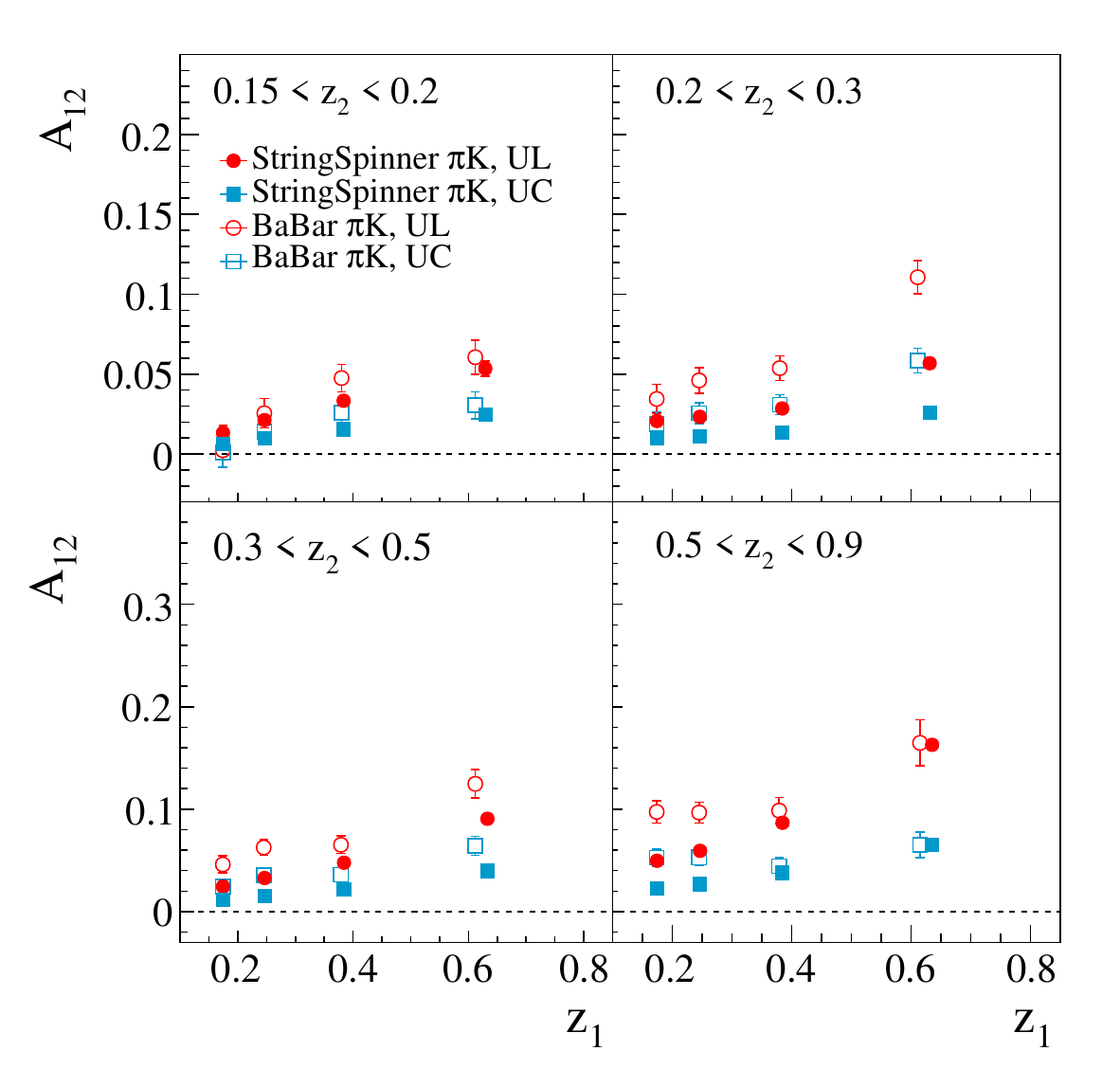}
\qquad
\includegraphics[width=.47\textwidth]{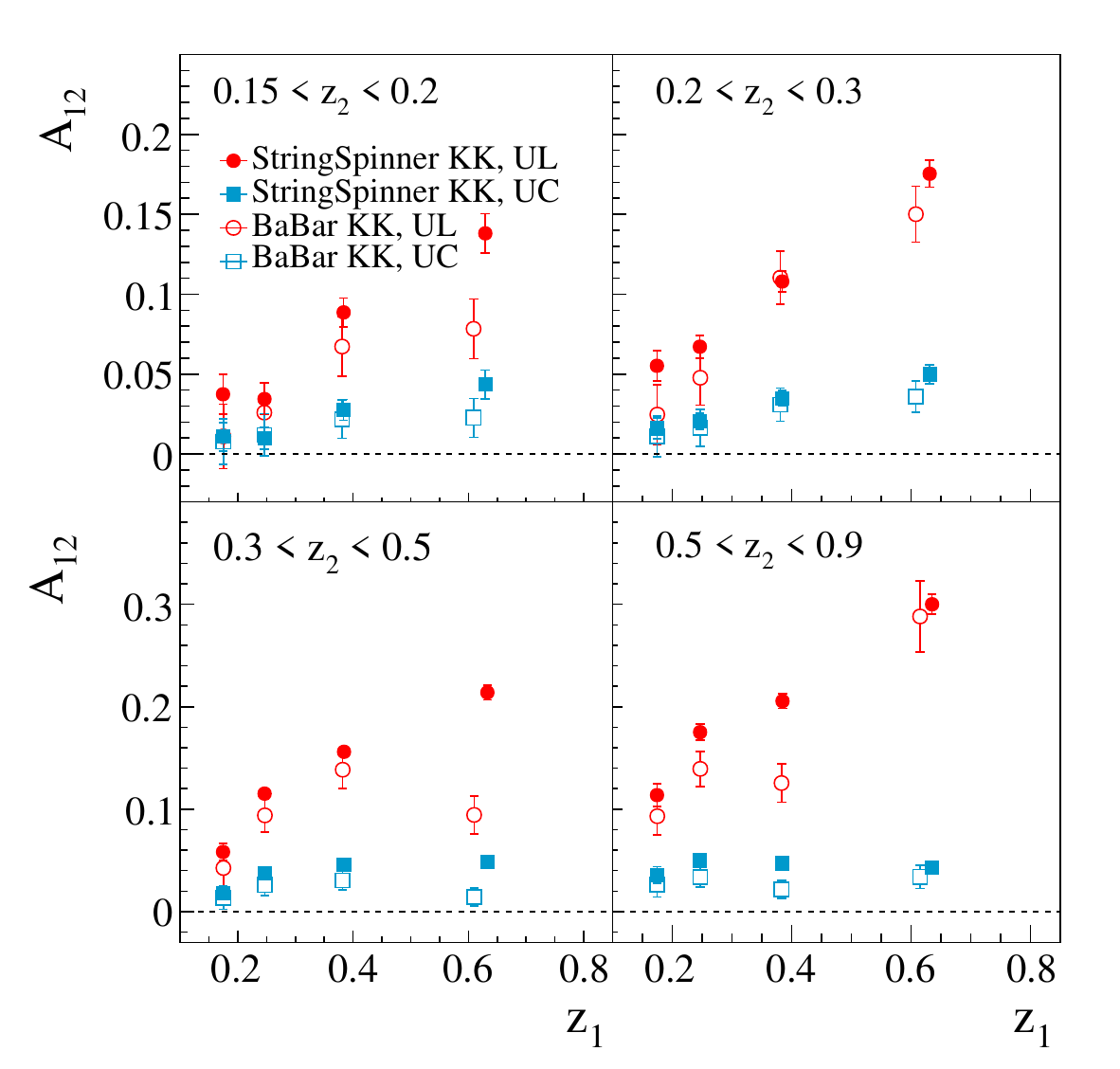}
\caption{Comparison between the simulated $\AOneTwo$ Collins asymmetries (full points) and the asymmetries measured by the BABAR experiment ~\cite{BaBar:2015mcn} (open points) for back-to-back $\pi K$ (left panel) and $KK$ (right panel) pairs as a function of the fractional energy. \label{fig:babar-2015-A12-pik-kk}}
\end{figure}

\subsection{$\AOneTwo$ asymmetry with thrust axis correction}
Being the experimental asymmetries corrected for the mismatch between the thrust axis $\n$ and the true $q\qbar$ axis, in the analysis of the events simulated with \StringSpinner we have used the true $q\qbar$ axis for the calculation of the azimuthal angles of the hadrons. The reconstruction of the thrust axis $\n$ and the thrust $T$ have been used only for the separation of the hadrons in the opposite hemispheres and to apply to selection $T>0.8$ (see Sec.~\ref{sec:Collins asymmetries e+e-}).

The simulated asymmetries (full points) $\AOneTwoUL$ (circles) and $\AOneTwoUC$ (rectangles) for back-to-back charged pions obtained are shown in Fig.~\ref{fig:A12-belle-babar-PIPI} as a function of $z_1$ and in bins of $z_2$. They are compared with the corresponding measured asymmetries (open points) by BELLE~\cite{Belle:2008fdv} (left panel) and BABAR~\cite{BaBar:2015mcn} (right panel). As can be seen, the tuned \StringSpinner reproduces the size and the trend of the BELLE data, while it is systematically lower than the BABAR data. Note that the BELLE and the BABAR data differ in the common $z_1$ and $z_2$ intervals, despite the similar $\sqrt{s}$ and analysis selections applied by the two experiments (the selection $\alpha_{1,2}<\pi/4$ applied by BABAR rejects only $9\%$ of the simulated data). This observation was also made in Ref.~\cite{Kerbizi:2024vpd}. The discrepancy between the simulated $\AOneTwo$ asymmetry and the asymmetry measured by BABAR remains despite the tuning of \StringSpinner.

We have evaluated the \StringSpinner prediction on the $\AOneTwo$ asymmetry also for the mixed $\pi$K and for KK back-to-back pairs. The results for $\pi$K (KK) pairs are shown by the full points in the left (right) panel in Fig.~\ref{fig:babar-2015-A12-pik-kk} in the same $z_1$ and $z_2$ intervals as in the BABAR analysis~\cite{BaBar:2015mcn}. The corresponding measurements by BABAR are shown by the open points. \StringSpinner reproduces the rising trend of the $\AOneTwo$ asymmetries for $\pi$K as a function of fractional energy, although it is lower than data in the two central $z_2$ intervals and for $z_1<0.3$ in the last $z_2$ interval. This is at variance with the $\Azero$ asymmetries in Fig.~\ref{fig:babar-2015-A0-pik-kk} (left plot). The $\AOneTwo$ asymmetries for kaon pairs are instead better reproduced, with the exception of few points.

\begin{figure}[tbp]
\centering
\includegraphics[width=.47\textwidth]{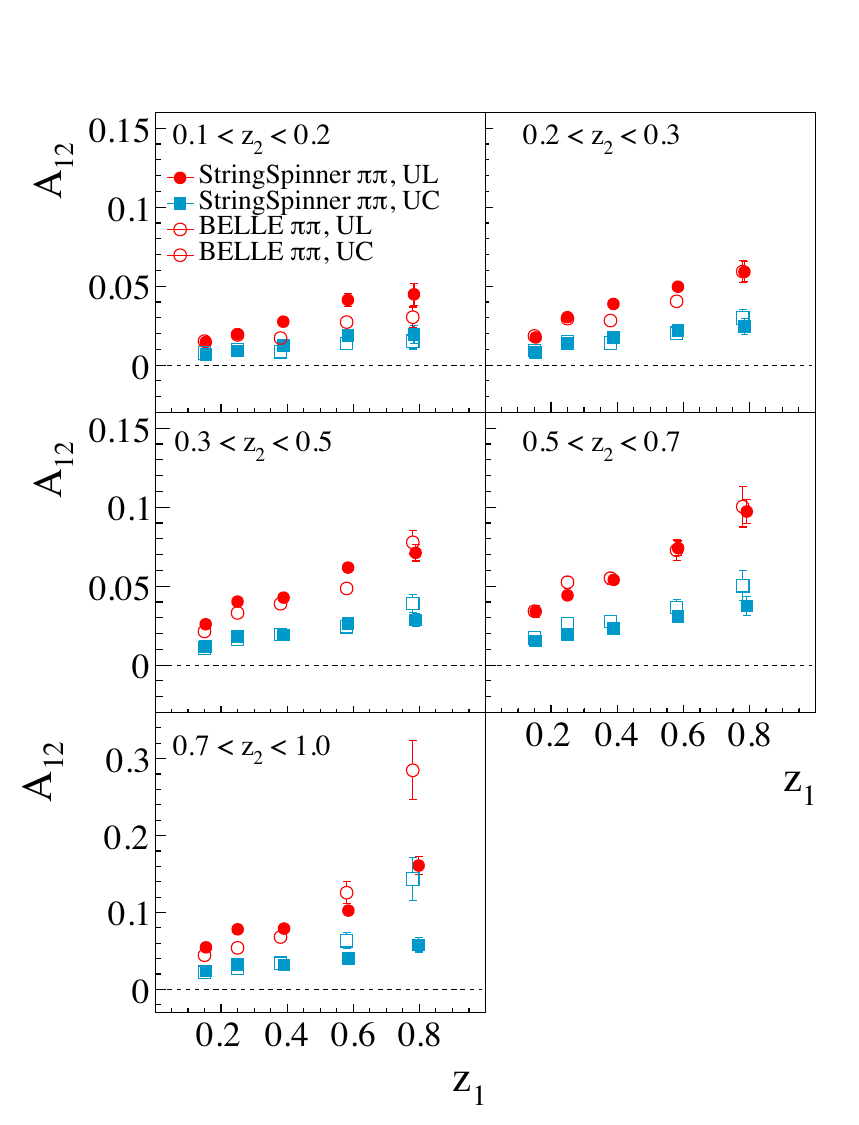}
\qquad
\includegraphics[width=.47\textwidth]{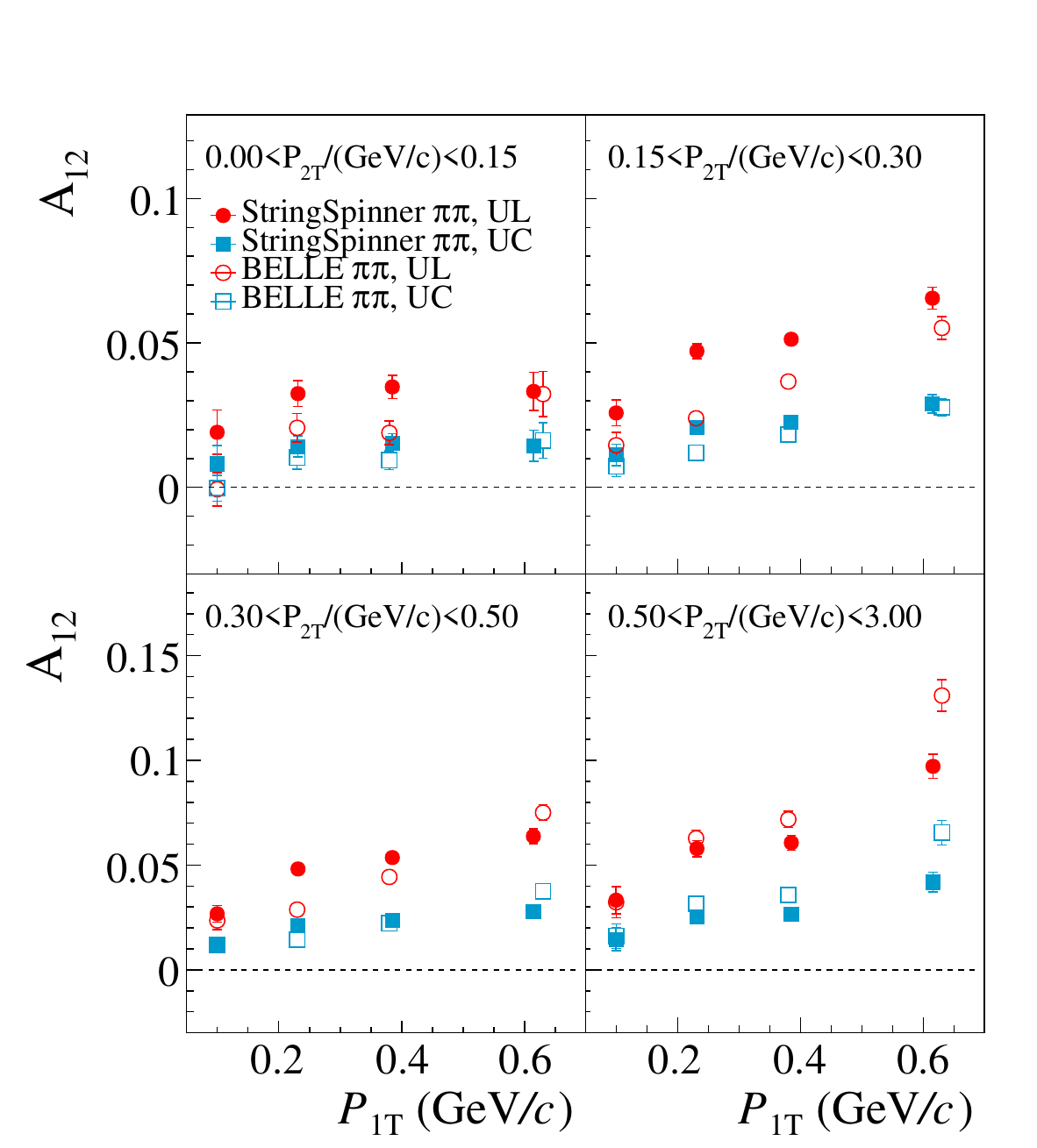}
\caption{Comparison between the simulated $\AOneTwo$ Collins asymmetries (full points) and the asymmetries measured by the BELLE experiment ~\cite{Belle:2019nve} (open points) for back-to-back pions as a function of fractional energy (left panel) and $\PT$ (right panel). \label{fig:belle-2019}}
\end{figure}

\subsection{$\AOneTwo$ asymmetry without thrust axis correction}
In this case the $\AOneTwoUL$ asymmetry is obtained using the thrust axis $\n$ for the evaluation of the azimuthal angles of the back-to-back hadrons $h_1$ and $h_2$, and it is not corrected for the smearing effect due to the misalignment between $\n$ and the $\q\qbar$ axis, as done for the BELLE results in \cite{Belle:2019nve}. The asymmetries are evaluated in the same $z$ and $\PT$ bins used by BELLE~\cite{Belle:2019nve}, and the same cuts $0.1<z_{1,2}<1.0$ and $\alpha_{1,2}<0.3\,\rm{rad}$. The \StringSpinner asymmetries for charged pions are shown by the full points in the left (right) panel in Fig.~\ref{fig:belle-2019} as a function of fractional energy (transverse momentum). The corresponding BELLE asymmetries are shown by the open points. When evaluating the asymmetry as a function of the transverse momentum, each hadron is required to have $z_{1,2}>0.2$. Note that the asymmetries published by BELLE~\cite{Belle:2019nve} are not corrected for the contribution of charm quark initiated $e^+e^-$ events. To obtain the Collins asymmetries in events initiated by $u$, $d$ or $s$ quarks, shown in Fig.~\ref{fig:belle-2019}, we multiply the asymmetry measured by BELLE by the factor $(1-f_c)^{-1}$, using the fraction $\fc$ of charm-initiated events given by BELLE and assuming a vanishing Collins asymmetry resulting from such events \cite{Belle:2019nve}. In the simulation, only the fragmentation of $u$, $d$ and $s$ quarks has been considered.

As can be seen in the left panel in Fig.~\ref{fig:belle-2019}, the measured $\AOneTwoUL$ and $\AOneTwoUC$ asymmetries as a function of fractional energy are generally reproduced by \StringSpinner. Exceptions are the few points for $z_1>0.3$ and $0.1<z_2<0.2$, and the point for $z_{1,2}>0.7$. Concerning the transverse momentum dependence of the $\AOneTwo$ asymmetry, shown in the right panel in Fig.~\ref{fig:belle-2019}, the \StringSpinner description of the $\AOneTwoUC$ asymmetry is generally better than that of the $\AOneTwoUL$ asymmetry. The simulated $\AOneTwoUL$ asymmetries are indeed larger than the data for $0.30\,\GeV/c<P_{\rm {1, 2 T}}<0.50 \,\GeV/c$.



\bibliographystyle{JHEP}
\bibliography{biblio.bib}

\end{document}